\documentclass[twocolumn,amsmath,trackchanges]{aastex702}

\usepackage[T1]{fontenc} 
\usepackage[utf8]{inputenc} 
\usepackage{amssymb}
\usepackage{placeins}
\usepackage{hyperref}
\usepackage{natbib}
\usepackage{lipsum}

\usepackage{subcaption}

\setcitestyle{notesep={;}}

\begin{document}

\title{Orbital Alignment Between Hot Jupiters and Their Cold Friends}

\author[0000-0001-9480-8526]{Juan I.\ Espinoza-Retamal}
\altaffiliation{51 Pegasi b Fellow}
\affiliation{Department of Astrophysical Sciences, Princeton University, 4 Ivy Lane, Princeton, NJ 08540, USA}
\email{jiespinozar@princeton.edu}

\author[0000-0001-9985-0643]{Caleb Lammers}
\affiliation{Department of Astrophysical Sciences, Princeton University, 4 Ivy Lane, Princeton, NJ 08540, USA}
\email{caleb.lammers@princeton.edu}

\author[0000-0002-4265-047X]{Joshua N.\ Winn}
\affiliation{Department of Astrophysical Sciences, Princeton University, 4 Ivy Lane, Princeton, NJ 08540, USA}
\email{jnwinn@princeton.edu}

\author[0000-0003-0412-9314]{Cristobal Petrovich}
\affiliation{Department of Astronomy, Indiana University, Bloomington, IN 47405, USA}
\email{cpetrovi@iu.edu}

\author[0009-0004-4221-9411]{Nicolas Rohou}
\affiliation{Department of Astrophysical Sciences, Princeton University, 4 Ivy Lane, Princeton, NJ 08540, USA}
\email{nr9348@princeton.edu}

\author[0000-0002-5181-0463]{Hareesh Bhaskar} 
\affiliation{Department of Astronomy, Indiana University, Bloomington, IN 47405, USA}
\email{bhareeshg@gmail.com}

\author[0000-0002-3725-3058]{Lauren M.\ Weiss}
\affiliation{Department of Physics and Astronomy, University of Notre Dame, Notre Dame, IN 46556, USA}
\email{lweiss4@nd.edu}

\author[0000-0003-0967-2893]{Erik A.\ Petigura}
\affiliation{Department of Physics \& Astronomy, University of California Los Angeles, Los Angeles, CA 90095, USA}
\email{petigura@astro.ucla.edu}

\author[0000-0002-0531-1073]{Howard Isaacson}
\affiliation{Department of Astronomy, University of California Berkeley, Berkeley, CA 94720, USA}
\email{hisaacson@berkeley.edu}

\author[0000-0003-3504-5316]{Benjamin J.\ Fulton}
\affiliation{NASA Exoplanet Science Institute/Caltech-IPAC, California Institute of Technology, Pasadena, CA 91125, USA}
\email{bjfulton@ipac.caltech.edu}

\author[0000-0001-8638-0320]{Andrew W.\ Howard}
\affiliation{Department of Astronomy, California Institute of Technology, Pasadena, CA 91125, USA}
\email{ahoward@caltech.edu}

\begin{abstract}

The angles between the orbital planes of hot Jupiters and their outer companions may provide clues to the origins of these short-period giant planets. We combine Gaia Data Release 4 epoch astrometry with archival and new radial velocities for 17 systems featuring transiting hot Jupiters and previously known outer companions. We thereby constrain the true masses and orbital inclinations
of the companions and place lower bounds on the
angles between the two orbital planes.
Using a hierarchical Bayesian model
that accounts for the unknown nodal angles and measurement
uncertainties, we find that the orbital planes tend to be
moderately inclined, rather than randomly oriented
or nearly coplanar.
The inferred von Mises--Fisher distribution closely resembles a Rayleigh distribution with a scale
parameter $\sigma=16.4^{+4.4}_{-3.2}\degr$, implying that
$47.7^{+15.4}_{-15.9}\%$ of the systems have
orbital planes separated by more than $20\degr$
and only $5.7^{+11.1}_{-4.5}\%$ by more than $40\degr$.
The significantly
misaligned systems have hot Jupiters
with periods of $\approx5$ days or shorter.
Comparisons with simulations of high-eccentricity
migration driven by secular planet-planet interactions
favor initially eccentric and moderately inclined
configurations, rather than nearly coplanar orbits or
initially circular, randomly oriented orbits
(the classical von Zeipel–Lidov–Kozai scenario), although the shortest-period hot Jupiters may lie closer to the latter.
Disk-driven migration followed by dynamical excitation of the outer companions is also compatible with the observed orbital
architectures.
\end{abstract}

\keywords{\uat{Hot Jupiters}{753} --- \uat{Space astrometry}{1541} --- \uat{Exoplanet migration}{2205}} 

\section{Introduction}\label{sec:introduction}

The origin of hot Jupiters (HJs) remains an open question in planet formation. Proposed pathways include formation near their present locations, inward migration through interactions with a protoplanetary disk, and high-eccentricity tidal migration, in which dynamical excitation is followed by tidal dissipation that shrinks and circularizes the orbit \citep[see, e.g.,][]{DawsonJohnson2018}. These mechanisms can all produce planets on short-period orbits, and are expected to
leave different signatures in the architectures of their planetary systems, including the presence of massive
outer companions and their orbital parameters.

Long-term radial-velocity (RV) surveys have revealed massive outer companions in many HJ systems \citep[e.g.,][]{Knutson2014,Bryan2016}. Continued monitoring has uncovered additional companions and refined the orbits of previously known planets \citep[e.g.,][]{Parc2026}. However, the mere presence of a companion does not establish that it was responsible for the migration of the HJ. Assessing its possible role requires knowledge of its mass, eccentricity,
and mutual inclination relative to the HJ orbit.

Several variants of the high-eccentricity migration
scenario, involving planet-planet scattering
\citep[e.g.,][]{RasioFord1996,Chatterjee2008,Nagasawa2008,BeaugeNesvorny2012},
secular chaos \citep[e.g.,][]{WuLithwick2011,Hamers2017,Teyssandier2019},
or von Zeipel-Lidov-Kozai (ZLK) oscillations
\citep[e.g.,][]{WuMurray2003,FabryckyTremaine2007,Naoz2011,PetrovichTremaine2016}.
But high-eccentricity migration can also
be triggered by a companion on a nearly
coplanar and eccentric orbit \citep{Petrovich2015}. 
Thus, high mutual inclinations are indicative of
past dynamical excitation,
whereas both disk-driven
migration and certain forms
of high-eccentricity migration can produce low or modest
mutual inclinations.
In this sense, mutual inclinations complement stellar obliquities as probes of inclination excitation \citep[e.g.,][]{Albrecht2022}. Interpreting both kinds of measurements together with the companion masses, eccentricities, and separations can help constrain the dynamical histories of HJ systems.

Most of the known HJs have been studied
with the transit and RV methods,
which have trouble determining mutual inclinations.
The astrometric method is superior for this task;
when combined with at least a few RVs,
astrometry can constrain all the orbital
parameters, including the three-dimensional orientation.
Analyses combining RVs with Hipparcos and Gaia astrometry have already constrained mutual
inclinations in systems containing transiting planets and outer giant companions \citep[e.g.,][]{XuanWyatt2020,Xiao2026}. The fourth data release of the Gaia mission \citep[DR4;][]{GaiaDR4}
expands the domain of these
measurements by providing time-series positional
data (``epoch astrometry'') for a vast number of stars, including essentially
all known HJ-hosting stars.

Measuring the mutual inclination between a pair
of planets requires knowledge of both of their
orbital orientations -- but in general, HJs
are undetectable with Gaia epoch astrometry, which
is most sensitive to companions with 0.5--3~au orbits
\citep{Perryman2014, LammersWinn2026, Segransan2026}.
This problem can be overcome by focusing
on transiting HJs, for which
the orbital inclination $i_{\rm HJ}$
is precisely constrained and always near $90^\circ$. 
When combined with an astrometric
measurement of an outer body's orbital inclination
$i_{\rm out}$,
one can compute
the minimum mutual inclination
$\Delta I = |i_{\rm HJ} - i_{\rm out}|$.
Although the mutual inclination itself cannot
be uniquely determined, an ensemble of
inclination measurements can be used
to constrain the underlying distribution of mutual inclinations \citep[e.g.,][]{Espinoza-Retamal2023}.

We identified a sample of transiting HJs for which
the available RV data provide evidence for an
outer companion that could plausibly be detected
using Gaia DR4 epoch astrometry.
We combined the astrometry with
archival and new RV observations to determine their orbital inclinations and true masses, derive lower bounds on the mutual inclinations of individual systems, and infer the underlying distribution of mutual inclinations of the sample. We used these results, together with the available stellar obliquity measurements, to investigate the architectures of HJ systems and the possible role of outer companions in their dynamical evolution.

This paper is structured as follows: Section~\ref{sec:sample} describes the sample selection, and Section~\ref{sec:data} presents the observations.
The modeling technique is detailed in Section~\ref{sec:methods}.
System-by-system results are given in Section~\ref{sec:results},
followed by a population-level analysis in Section~\ref{sec:distribution}.
We discuss the implications for the origins of HJs in Section~\ref{sec:discussion}.

\section{Sample Selection}\label{sec:sample}

We searched the NASA Exoplanet Archive \citep{Christiansen2025} for transiting HJs with known outer companions. For this study, we defined HJs as planets with masses greater than $0.3\,M_{\rm Jup}$ and orbital periods $P\leq20$ days. In our final sample, this period range includes HAT-P-17~b ($P\approx10.3$ days) and K2-232~b ($P\approx11.2$ days), which lie beyond the commonly used 10-day boundary. All other HJs in our final sample have orbital periods shorter than 10 days.

To select outer companions with potentially measurable astrometric signals, we required $\mathrm{SNR}_1>0.5$, where $\mathrm{SNR}_1$ is the ratio between the angular semimajor axis of the stellar reflex orbit, $\alpha_\star$, and the predicted along-scan uncertainty per Gaia field-of-view crossing, $\sigma_{\rm FoV}$ \citep{Perryman2014, LammersWinn2026}:
\begin{equation}
\mathrm{SNR}_1 = \frac{\alpha_\star}{\sigma_{\rm FoV}}.
\end{equation}
The astrometric amplitude is
\begin{equation}
\alpha_\star \approx \frac{M_p}{M_\star}\frac{a}{d},
\end{equation}
where $M_p$ and $M_\star$ are the masses of the outer companion and host star, respectively, $a$ is the semimajor axis of the planet, and $d$ is the distance to the system. We calculated $\alpha_\star$ from the published parameters of each system. When only a minimum mass was available from RV observations, we used that value instead of the true mass.
We estimated $\sigma_{\rm FoV}$ from the host star's $G$ magnitude using the approximation of \citet{LammersWinn2026}, which is based on the astrometric uncertainties described by \citet{Holl2023} and \citet{El-Badry2024}:
\begin{equation}
\sigma_{\rm FoV} = 54\,\mu\mathrm{as}\,\max\left[1,10^{0.2(G-14)}\right].
\end{equation}

This search of the NASA Exoplanet Archive yielded 12 HJ systems with outer companions potentially detectable using Gaia astrometry.
Applying the same selection criteria,
we identified five additional systems among those
recently reported by \citet{Parc2026}.
The resulting sample of 17 systems is described, one by one, in Section~\ref{sec:results}.

\section{Data}\label{sec:data}

\subsection{Gaia Astrometry}\label{sec:gaia_data}

We retrieved the epoch astrometry for each of the target stars from the Gaia DR4 archive \citep{GaiaDR4}. DR4 is based on 66 months of observations, from 2014 July 25 to 2020 January 20. For each measurement, the archive provides the time of observation, the along-scan position and its uncertainty, the orientation of the scan direction on the sky, and the along-scan parallax factor. We retained CCD measurements used in Gaia's astrometric solution, excluding Sky Mapper measurements and entries with missing or invalid values.
For each field-of-view crossing, we
performed up to five iterations of outlier rejection, discarding
measurements that differed by more than five times their reported uncertainties.
We then combined the remaining measurements into one inverse-variance-weighted mean per crossing, propagating the uncertainties assuming independent CCD errors. For the stars in our sample, the number of retained field-of-view crossings ranged from 54 to 114, with a median of 74. The median formal single-crossing uncertainty ranged from 26.3 to 57.4\,$\mu$as. These uncertainties were typically about $40\%$ smaller than the magnitude-based predictions adopted for sample selection.

\subsection{Radial Velocities}\label{sec:rv_data}

We compiled RV measurements for the selected systems from the literature and public archives, including CDS\footnote{Centre de Données astronomiques de Strasbourg: \url{https://cds.unistra.fr/}}, DACE\footnote{Data and Analysis Center for Exoplanets: \url{https://dace.unige.ch/}}, and the ESO archive\footnote{European Southern Observatory: \url{https://archive.eso.org/}}. We supplemented these data with recent HIRES and NEID observations obtained through ongoing programs monitoring the long-term RV evolution of stars with HJs. Appendix~\ref{app:rv_data} summarizes the number of adopted measurements for each system, instrument, and instrumental configuration. 

We excluded in-transit RV measurements affected by the Rossiter--McLaughlin (RM) effect. Where suitable, we retained one measurement from the out-of-transit baseline of an RM observing sequence. These measurements were particularly useful for constraining the long-term RV variation of K2-232 \citep[see][]{Ranshaw2026}. Instrument upgrades, interventions, and changes in data reduction can introduce offsets between RV time series. We therefore divided the measurements into the groups described in Appendix~\ref{app:rv_data} and modeled each group with a separate RV offset.

\section{Methodology}\label{sec:methods}

We jointly fitted the RV and Gaia astrometric data of each system using \texttt{romeo}\footnote{\url{https://github.com/jiespinozar/romeo}}, a Python code developed for this work. In this code, the
stellar reflex motion is modeled as a sum of Keplerian orbits,
neglecting mutual gravitational
perturbations among planets over the observational baseline.
The RV model includes contributions from all
known planets, but the astrometric model neglects
planets with a predicted $\mathrm{SNR}_1<0.1$, well below the expected detection threshold. In practice, this criterion excludes the astrometric signals of all HJs in our sample. Details and system-specific tests are given in Section~\ref{sec:results}.

For each system, we model the RVs as the sum of Keplerian signals from the known planets, with an independent offset $\gamma_j$ for each instrumental dataset, following the divisions described in Appendix~\ref{app:rv_data}. We also consider optional linear and quadratic RV trend terms, with coefficients $b_1$ and $b_2$, shared by all RV datasets within a system. 
The reference epoch for the RV trend terms
was chosen to be the median time of the RV observations
for each system.
This epoch is held fixed across the different models compared for each system. Throughout this work, $\omega_p$ denotes the argument of periastron of the stellar reflex orbit associated with planet $p$.

The astrometric model describes
Gaia's along-scan measurements \citep{Lindegren2012,DelisleSegransan2022}. If $x(t)$ and $y(t)$ are angular displacements toward the east and north, respectively, the predicted along-scan displacement is
\begin{equation}
\eta(t_k) = x(t_k)\sin\theta_k + y(t_k)\cos\theta_k + \varpi\Pi_k,
\label{eq:al_model}
\end{equation}
where $\theta_k$ is the scan angle measured from north through east, $\varpi$ is the parallax, and $\Pi_k$ is the along-scan parallax factor. The coordinates $x(t)$ and $y(t)$ include position offsets, proper motion, and the projected orbital motion, calculated using the Thiele--Innes representation. Models with additional astrometric acceleration include the terms $\tfrac{1}{2}a_{\alpha *}\tau^2$ and $\tfrac{1}{2}a_\delta\tau^2$ in the east and north coordinates, respectively, where $\tau$ is the time elapsed from the astrometric reference epoch J2017.5.

The RV and astrometric models share the orbital period, eccentricity, phase, and argument of periastron. The inclination $i$ and longitude of the ascending node $\Omega$ specify the orbital orientation, with $\Omega$ measured from north through east. For each companion, the semimajor axis of the stellar reflex orbit is related to the RV semiamplitude $K$ by
\begin{equation}
a_\star = \frac{KP\sqrt{1-e^2}}{2\pi\sin i},
\label{eq:reflex_amplitude}
\end{equation}
where $P$ is the orbital period. The corresponding angular semimajor axis is $\alpha_\star=\varpi(a_\star/\mathrm{au})$. We assumed 
that the companions contribute negligible light in the Gaia passband, and therefore that the photocenter
monitored by Gaia coincides
with the position of the host star.

We parameterize eccentricity and the argument of periastron using $\sqrt{e}\cos\omega$ and $\sqrt{e}\sin\omega$. Orbital phase is specified by $\phi=[M(t_{\rm ref})+\omega]\bmod 2\pi$, where $M$ is the mean anomaly and $t_{\rm ref}=\mathrm{J2017.5}$ is the same reference epoch used for the astrometric acceleration when included. For the astrometrically measured companions, we adopt a prior uniform in $\cos i$ over $[-1,1]$, corresponding to isotropic orientations, and uniform priors on $\Omega$ and $\phi$ over $[0,2\pi)$. For the transiting planets, we use independent photometric constraints on the orbital period, transit epoch, and inclination.

We assume independent Gaussian errors for the RV and astrometric measurements. We include a separate white-noise term (jitter) for each RV dataset and for the Gaia astrometry, added in quadrature to the reported measurement uncertainties. The additional noise terms are inferred jointly with the orbital parameters.

In general, for each system, we considered six models: no RV trend, a linear RV trend, or a quadratic RV trend, each with or without astrometric acceleration. 
Equal prior probabilities were assigned to the six models. 
We adopted Gaussian priors centered on zero with default standard deviations $\sigma_{b_1}=500\,\mathrm{m\,s^{-1}}/T$ and $\sigma_{b_2}=500\,\mathrm{m\,s^{-1}}/T^2$ for the RV trends, and $0.1\,\mathrm{mas\,yr^{-2}}$ independently for each astrometric acceleration component. Here, $T$ is the RV baseline in days.

To reduce the number of sampled parameters, \texttt{romeo} marginalizes over parameters that enter the model linearly \citep[e.g.,][]{Brandt2021}. These comprise the RV offsets, astrometric position offsets, proper motions, parallax, and, when included, RV trend and astrometric acceleration coefficients. Posterior distributions and Bayesian evidences ($\log{Z}$) are calculated using \texttt{dynesty}'s dynamic nested sampler \citep{Speagle2020} with 1000 live points, multi-ellipsoid bounding, and random-direction slice sampling. The runs are stopped when the change in $\log{Z}$ is less than 0.01. Uncertainties in the evidence differences are estimated by bootstrap resampling the nested-sampling strands. When multiple models adequately describe the observations and have $|\Delta\log Z|<2$, we adopt the model with the fewest free parameters.

The posterior medians and central 68\% credible intervals for the parameters of each system are reported in Appendix~\ref{app:posteriors}. Companion masses are derived from the mass function, orbital inclination, and independent stellar mass constraints. The minimum mutual inclination is defined as
\begin{equation}
\Delta I=\min\!\left(\left|i_{\rm out}-i_{\rm HJ}\right|,\left|i_{\rm out}+i_{\rm HJ}-\pi\right|\right),
\label{eq:minimum_mutual_inclination}
\end{equation}
to account for the transit degeneracy between $i_{\rm HJ}$ and $\pi-i_{\rm HJ}$. We propagate both inclination uncertainties using posterior samples.

\section{Results for Individual Systems}\label{sec:results}

\subsection{Benchmark systems}

The joint RV--astrometric modeling code was validated using data for three benchmark systems. For each system, we compared the inferred orbital parameters with previously published measurements.

\subsubsection{HAT-P-11}

HAT-P-11 is a K dwarf hosting the transiting Neptune-sized planet HAT-P-11~b \citep[$P_b\approx4.89$ days;][]{Bakos2010}. RM measurements revealed a large sky-projected stellar obliquity, $\lambda=103^{+26}_{-10}\degr$ \citep{Winn2010}. An outer giant companion, HAT-P-11~c, was subsequently discovered through RV observations, with $P_c\approx9$ years and $e_c\approx0.6$ \citep{Yee2018}. The planetary interpretation of the long-period RV signal was questioned by \citet{Basilicata2024}, who suggested an origin in the stellar magnetic activity cycle. Subsequent RV monitoring spanning two periastron passages, together with the Hipparcos--Gaia astrometric acceleration, strengthened the evidence for a planetary companion \citep{Yee2024}.

The orbital inclination of HAT-P-11~c has been constrained by combining Hipparcos--Gaia astrometry with RVs \citep{XuanWyatt2020,An2025}. In particular, \citet{An2025} obtained a mass of $M_c=2.68\pm0.41\,M_{\rm Jup}$ and a bimodal inclination posterior, with solutions at $i_c=33.1^{+7.3}_{-4.9}\degr$ and $i_c=145.8^{+5.1}_{-7.3}\degr$. More recently, \citet{Xiao2026} reported $i_c=138.5^{+6.0}_{-9.1}\degr$. These inclinations imply a minimum mutual inclination of order $50\degr$ between the outer companion and the inner transiting planet.
We used HAT-P-11 not only as a test case but also to see whether Gaia epoch astrometry can distinguish between the two previously reported orbital orientations.

Figure~\ref{fig:summary-HAT-P-11} shows the astrometric and RV data for HAT-P-11 together with the best fit. We modeled the RVs with contributions from planets b and c and included only planet c in the astrometric model. The adopted model has the highest evidence and includes neither an additional RV trend nor astrometric acceleration. We obtained $i_c=123.8^{+3.9}_{-4.4}\degr$, $M_c=1.98^{+0.12}_{-0.11}\,M_{\rm Jup}$, and $\Delta I=32.3^{+4.0}_{-4.5}\degr$, accounting for the measured inclination of planet b and its photometric ambiguity. Our solution places the outer orbit closer to edge-on and implies a smaller minimum mutual inclination than the earlier Hipparcos--Gaia analyses. The mass remains consistent within approximately $2\sigma$ with \citet{An2025}, and the inclination agrees within approximately $2\sigma$ with \citet{Xiao2026}. The adopted model strongly favors the $i_c>90\degr$ orientation over the previously reported low-inclination solution. A model including astrometric acceleration also remains a plausible alternative, with $\Delta\log Z=1.47$. 
After averaging over the models according to their
posterior probabilities, we find
only a $6\%$ probability that $i_c < 90\degr$.


\begingroup
\renewcommand{\figsetstart}{}
\renewcommand{\figsetnum}[1]{}
\renewcommand{\figsettitle}[1]{}
\makeatletter
\let\summaryOriginalGroupNumber\figsetgrpnum
\renewcommand{\figsetgrpnum}[1]{%
  \summaryOriginalGroupNumber{#1}%
  \phantomsection
  \def\@currentlabel{#1}%
}
\makeatother

\figsetstart
\figsetnum{1}
\figsettitle{Joint RV and astrometric fits}

\figsetgrpstart
\figsetgrpnum{1.1}
\label{fig:summary-HAT-P-11}
\figsetgrptitle{HAT-P-11}
\figsetplot{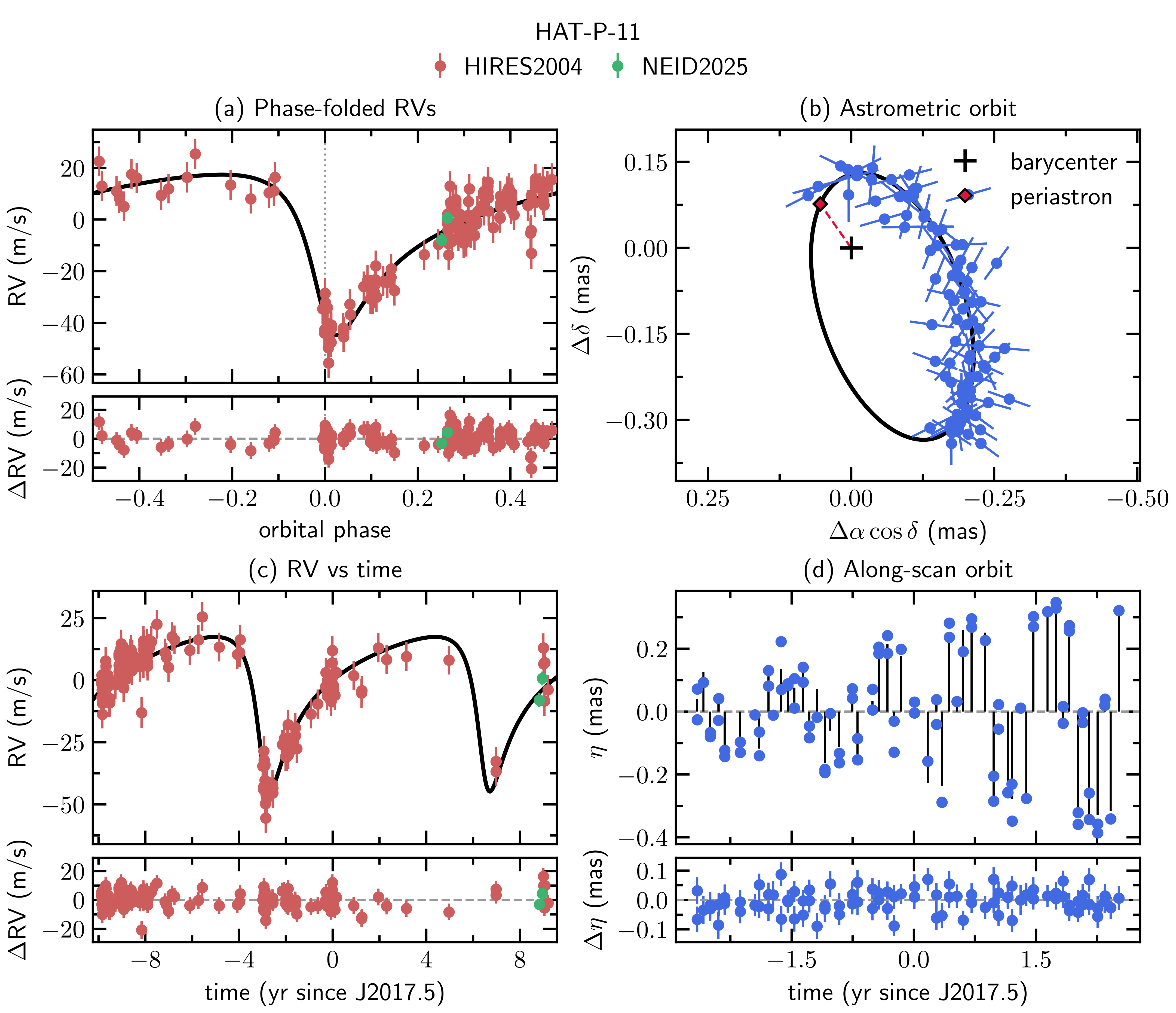}
\figsetgrpnote{Joint RV and astrometric fit for HAT-P-11. (a) Phase-folded RV orbit of the astrometric companion. Any long-term RV trend and contributions from other planets have been subtracted. Different colors denote different instruments. The adopted model is shown in black, with residuals below. Orbital phase zero corresponds to periastron. (b) Stellar reflex orbit projected onto the sky. The barycenter and periastron are marked by a black plus sign and a red diamond, respectively. (c) RV time series, retaining any long-term RV trend but subtracting the contributions from other planets. Residuals are shown below. (d) Along-scan astrometric orbit, with residuals below. Instrumental RV offsets have been removed, and error bars include the fitted jitter.}
\figsetgrpend

\figsetgrpstart
\figsetgrpnum{1.2}
\label{fig:summary-PiMen}
\figsetgrptitle{$\pi$~Men}
\figsetplot{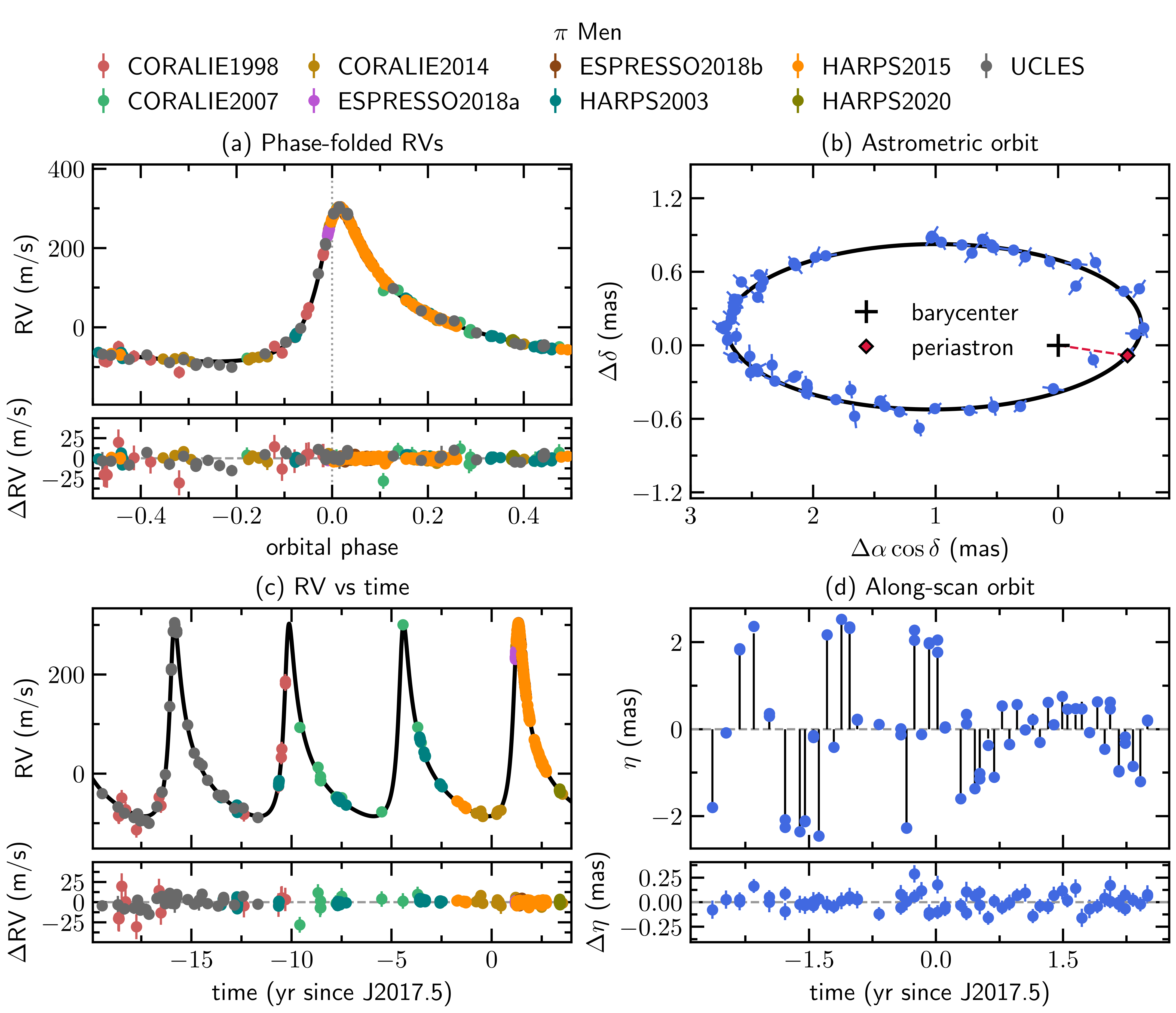}
\figsetgrpnote{Joint RV and astrometric fit for $\pi$~Men. (a) Phase-folded RV orbit of the astrometric companion. Any long-term RV trend and contributions from other planets have been subtracted. Different colors denote different instruments. The adopted model is shown in black, with residuals below. Orbital phase zero corresponds to periastron. (b) Stellar reflex orbit projected onto the sky. The barycenter and periastron are marked by a black plus sign and a red diamond, respectively. (c) RV time series, retaining any long-term RV trend but subtracting the contributions from other planets. Residuals are shown below. (d) Along-scan astrometric orbit, with residuals below. Instrumental RV offsets have been removed, and error bars include the fitted jitter.}
\figsetgrpend

\figsetgrpstart
\figsetgrpnum{1.3}
\label{fig:summary-Gaia-4}
\figsetgrptitle{Gaia-4}
\figsetplot{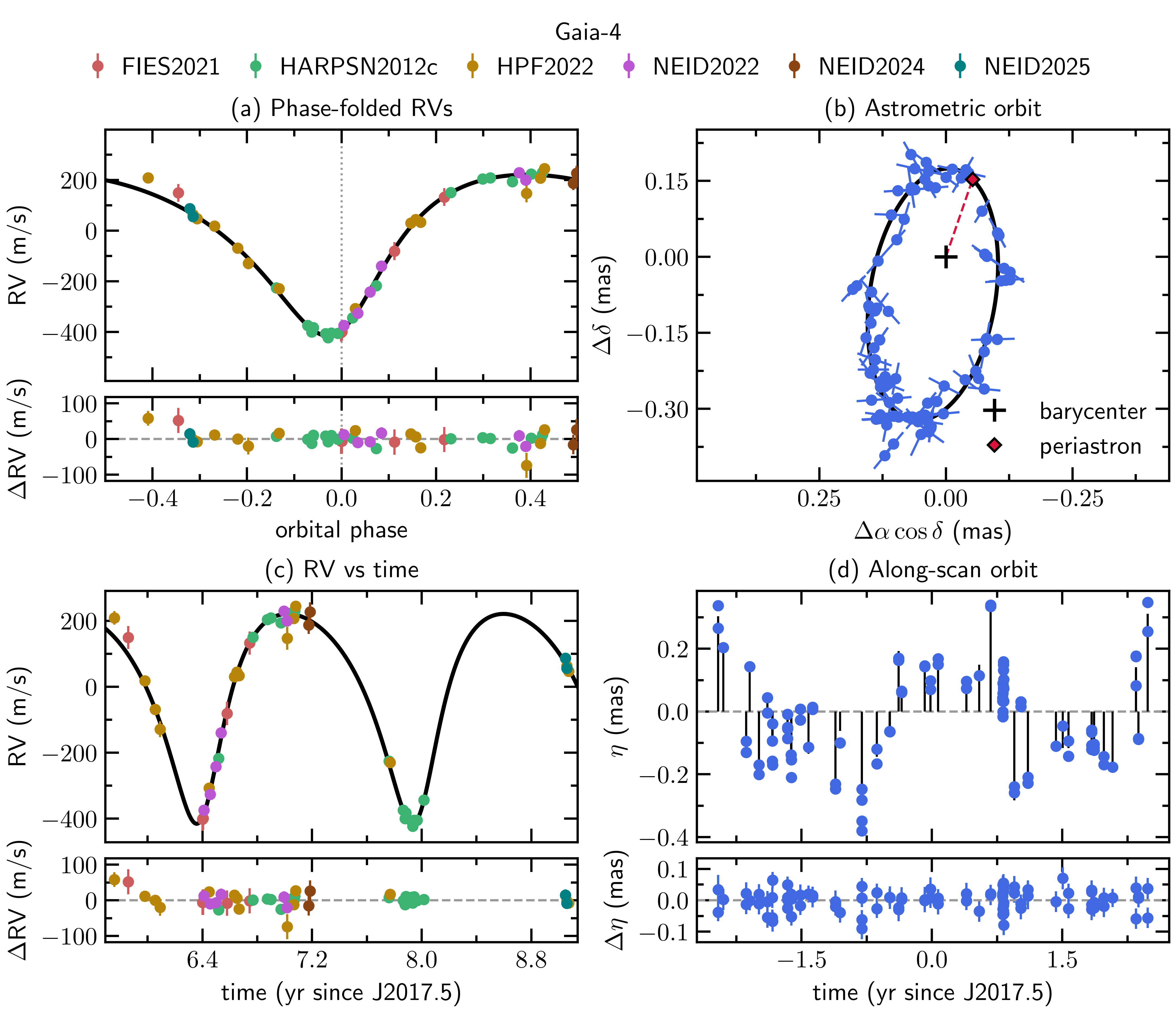}
\figsetgrpnote{Joint RV and astrometric fit for Gaia-4. (a) Phase-folded RV orbit of the astrometric companion. Any long-term RV trend and contributions from other planets have been subtracted. Different colors denote different instruments. The adopted model is shown in black, with residuals below. Orbital phase zero corresponds to periastron. (b) Stellar reflex orbit projected onto the sky. The barycenter and periastron are marked by a black plus sign and a red diamond, respectively. (c) RV time series, retaining any long-term RV trend but subtracting the contributions from other planets. Residuals are shown below. (d) Along-scan astrometric orbit, with residuals below. Instrumental RV offsets have been removed, and error bars include the fitted jitter.}
\figsetgrpend

\figsetgrpstart
\figsetgrpnum{1.4}
\label{fig:summary-CoRoT-20}
\figsetgrptitle{CoRoT-20}
\figsetplot{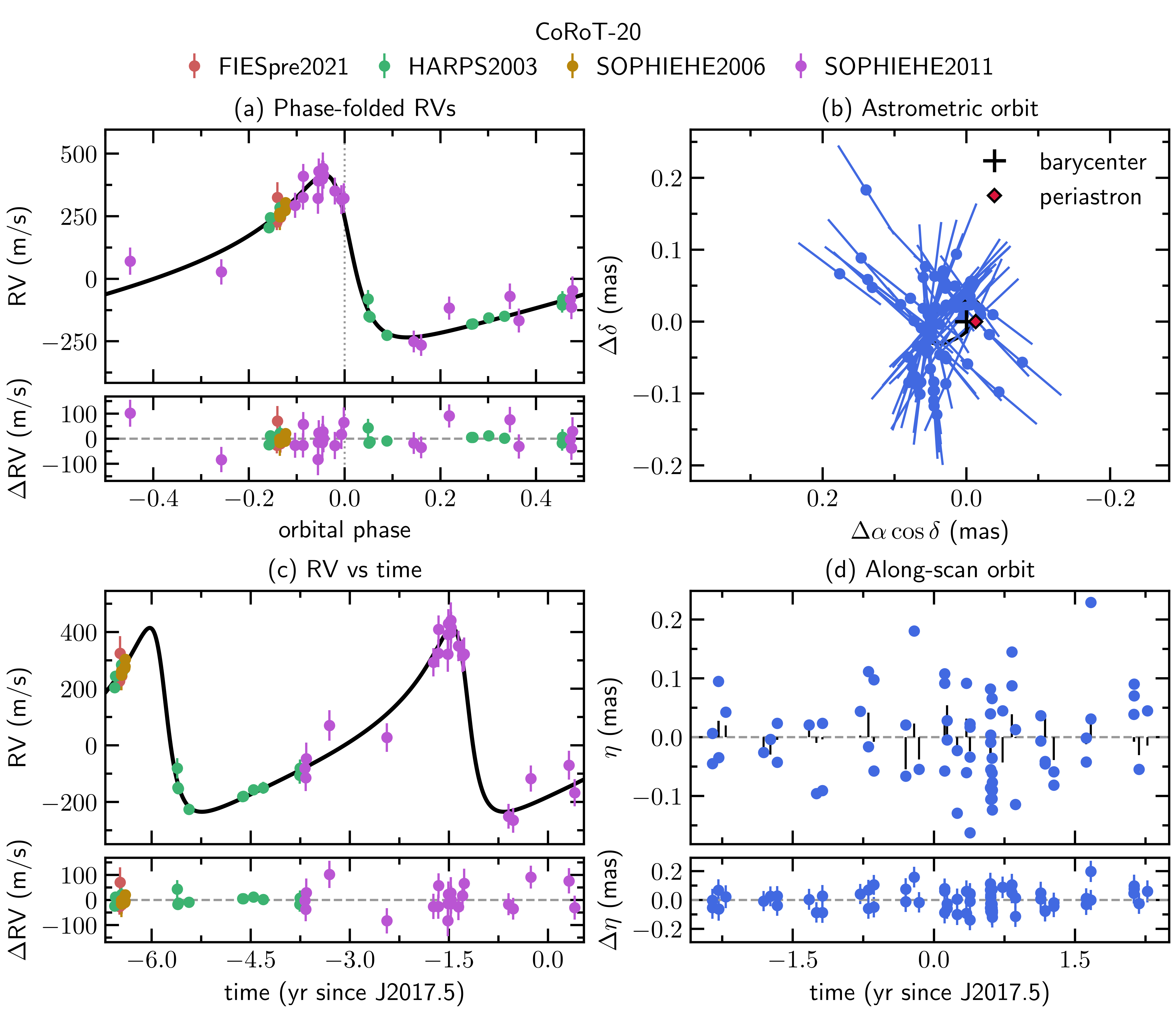}
\figsetgrpnote{Joint RV and astrometric fit for CoRoT-20. (a) Phase-folded RV orbit of the astrometric companion. Any long-term RV trend and contributions from other planets have been subtracted. Different colors denote different instruments. The adopted model is shown in black, with residuals below. Orbital phase zero corresponds to periastron. (b) Stellar reflex orbit projected onto the sky. The barycenter and periastron are marked by a black plus sign and a red diamond, respectively. (c) RV time series, retaining any long-term RV trend but subtracting the contributions from other planets. Residuals are shown below. (d) Along-scan astrometric orbit, with residuals below. Instrumental RV offsets have been removed, and error bars include the fitted jitter.}
\figsetgrpend

\figsetgrpstart
\figsetgrpnum{1.5}
\label{fig:summary-HAT-P-2}
\figsetgrptitle{HAT-P-2}
\figsetplot{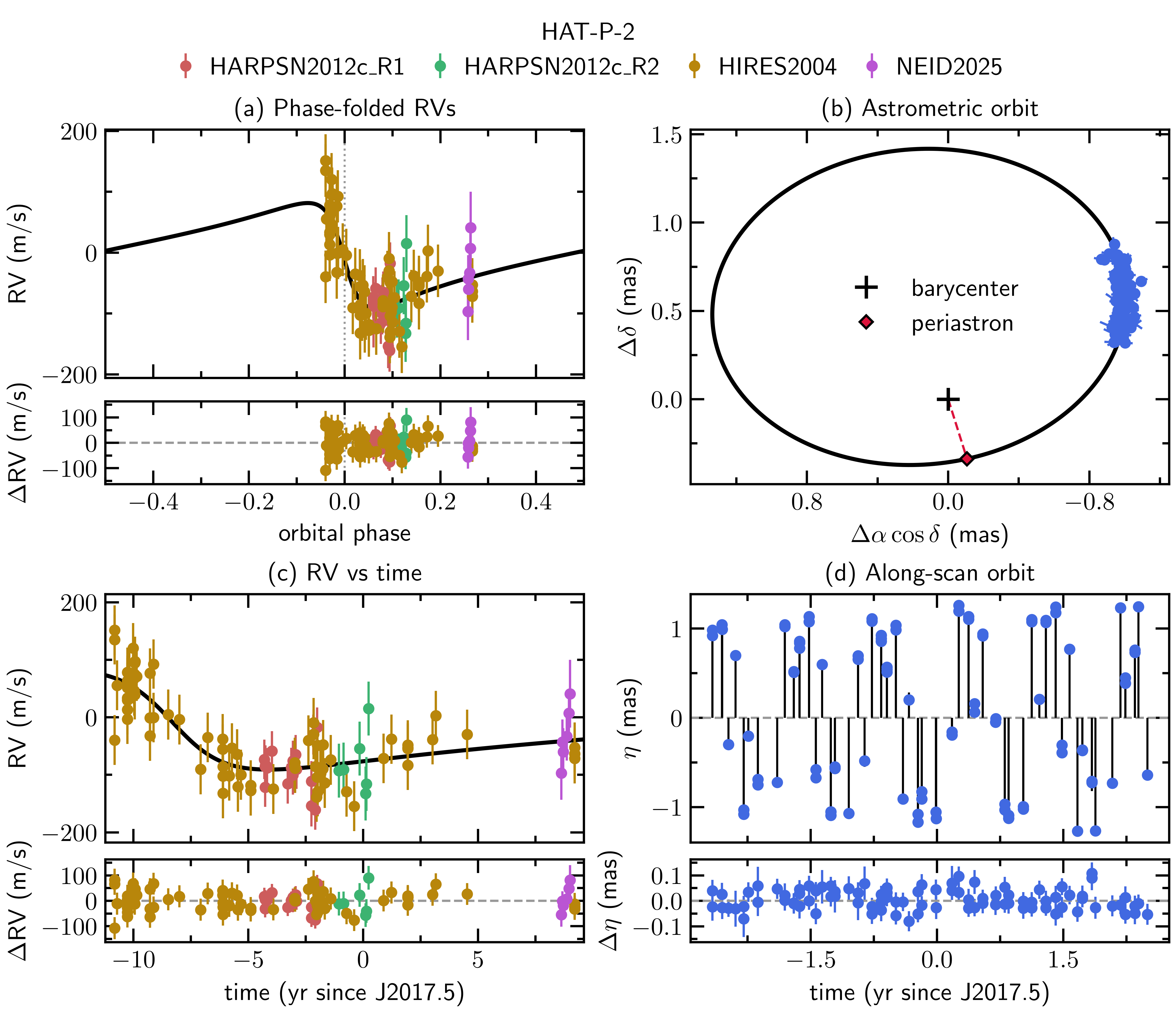}
\figsetgrpnote{Joint RV and astrometric fit for HAT-P-2. (a) Phase-folded RV orbit of the astrometric companion. Any long-term RV trend and contributions from other planets have been subtracted. Different colors denote different instruments. The adopted model is shown in black, with residuals below. Orbital phase zero corresponds to periastron. (b) Stellar reflex orbit projected onto the sky. The barycenter and periastron are marked by a black plus sign and a red diamond, respectively. (c) RV time series, retaining any long-term RV trend but subtracting the contributions from other planets. Residuals are shown below. (d) Along-scan astrometric orbit, with residuals below. Instrumental RV offsets have been removed, and error bars include the fitted jitter.}
\figsetgrpend

\figsetgrpstart
\figsetgrpnum{1.6}
\label{fig:summary-HAT-P-13}
\figsetgrptitle{HAT-P-13}
\figsetplot{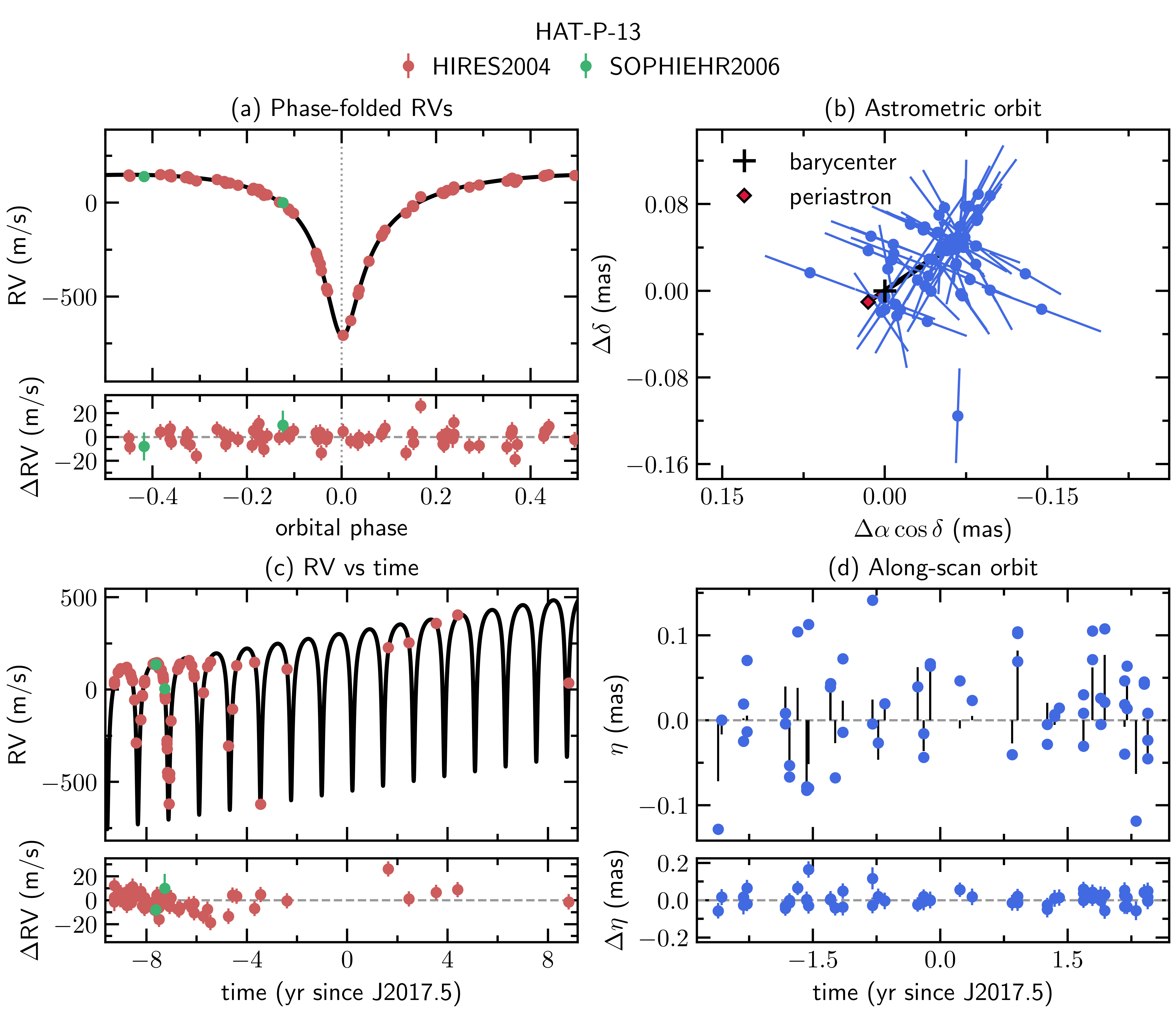}
\figsetgrpnote{Joint RV and astrometric fit for HAT-P-13. (a) Phase-folded RV orbit of the astrometric companion. Any long-term RV trend and contributions from other planets have been subtracted. Different colors denote different instruments. The adopted model is shown in black, with residuals below. Orbital phase zero corresponds to periastron. (b) Stellar reflex orbit projected onto the sky. The barycenter and periastron are marked by a black plus sign and a red diamond, respectively. (c) RV time series, retaining any long-term RV trend but subtracting the contributions from other planets. Residuals are shown below. (d) Along-scan astrometric orbit, with residuals below. Instrumental RV offsets have been removed, and error bars include the fitted jitter.}
\figsetgrpend

\figsetgrpstart
\figsetgrpnum{1.7}
\label{fig:summary-HAT-P-17}
\figsetgrptitle{HAT-P-17}
\figsetplot{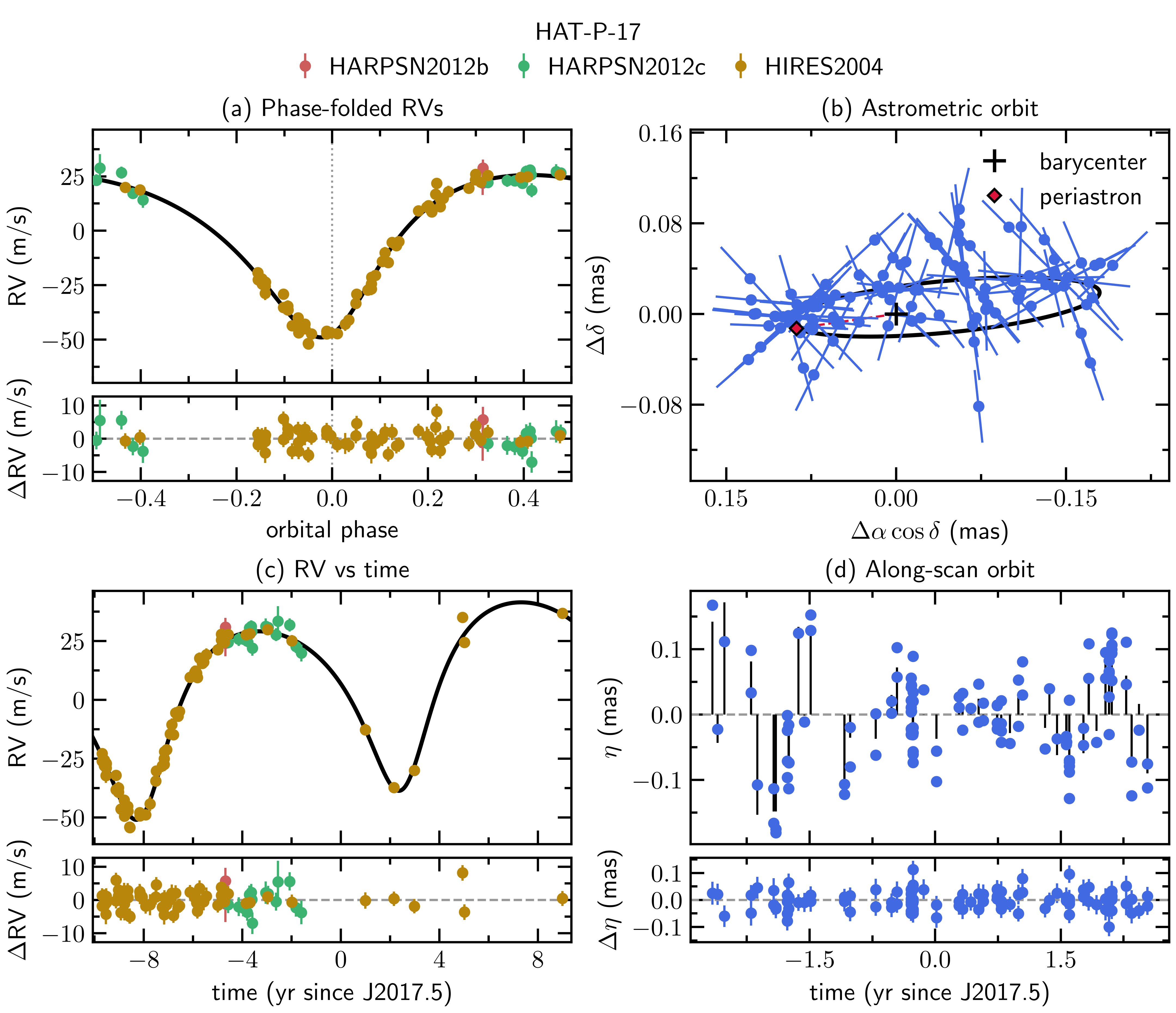}
\figsetgrpnote{Joint RV and astrometric fit for HAT-P-17. (a) Phase-folded RV orbit of the astrometric companion. Any long-term RV trend and contributions from other planets have been subtracted. Different colors denote different instruments. The adopted model is shown in black, with residuals below. Orbital phase zero corresponds to periastron. (b) Stellar reflex orbit projected onto the sky. The barycenter and periastron are marked by a black plus sign and a red diamond, respectively. (c) RV time series, retaining any long-term RV trend but subtracting the contributions from other planets. Residuals are shown below. (d) Along-scan astrometric orbit, with residuals below. Instrumental RV offsets have been removed, and error bars include the fitted jitter.}
\figsetgrpend

\figsetgrpstart
\figsetgrpnum{1.8}
\label{fig:summary-HATS-59}
\figsetgrptitle{HATS-59}
\figsetplot{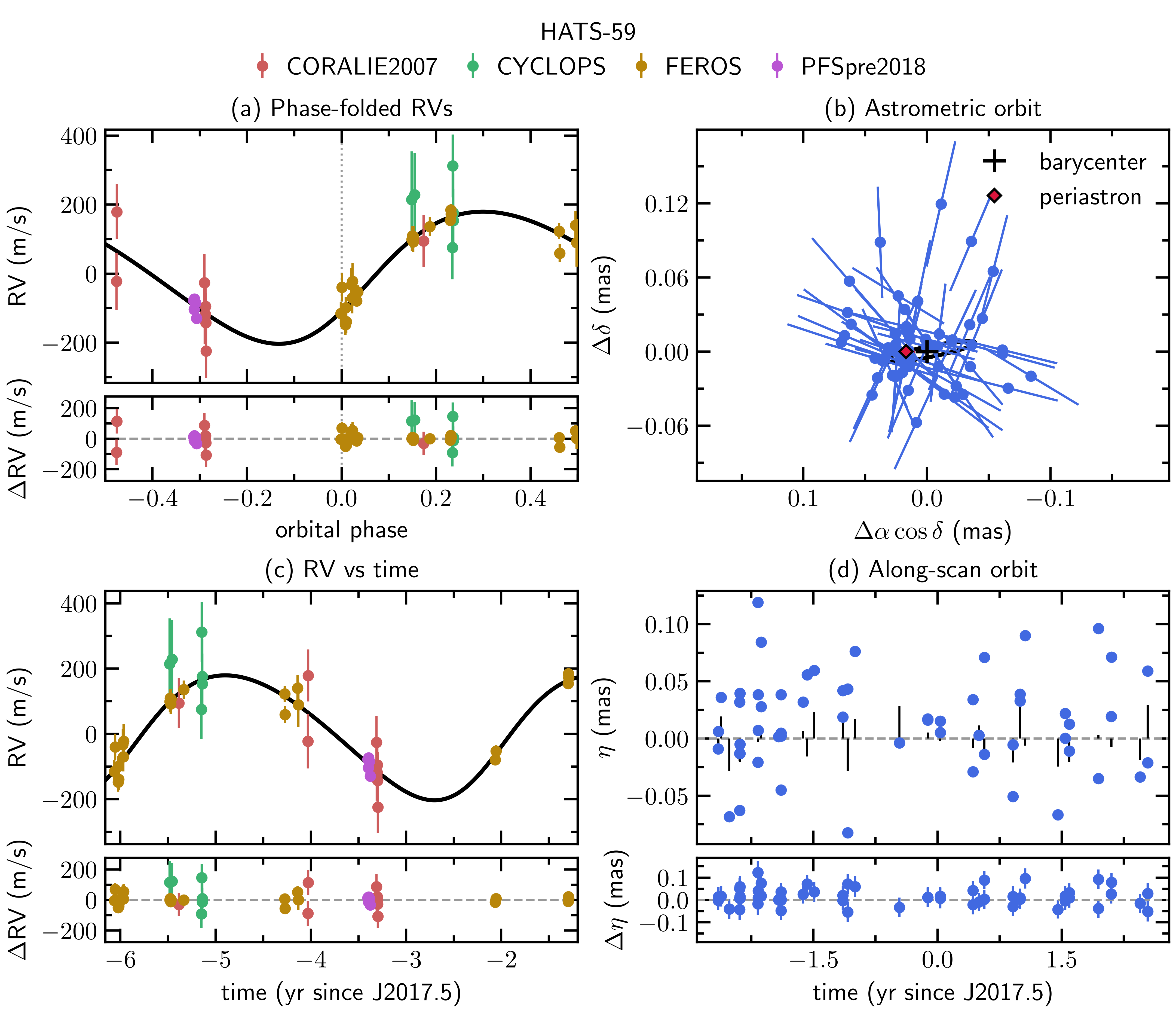}
\figsetgrpnote{Joint RV and astrometric fit for HATS-59. (a) Phase-folded RV orbit of the astrometric companion. Any long-term RV trend and contributions from other planets have been subtracted. Different colors denote different instruments. The adopted model is shown in black, with residuals below. Orbital phase zero corresponds to periastron. (b) Stellar reflex orbit projected onto the sky. The barycenter and periastron are marked by a black plus sign and a red diamond, respectively. (c) RV time series, retaining any long-term RV trend but subtracting the contributions from other planets. Residuals are shown below. (d) Along-scan astrometric orbit, with residuals below. Instrumental RV offsets have been removed, and error bars include the fitted jitter.}
\figsetgrpend

\figsetgrpstart
\figsetgrpnum{1.9}
\label{fig:summary-HD118203}
\figsetgrptitle{HD~118203}
\figsetplot{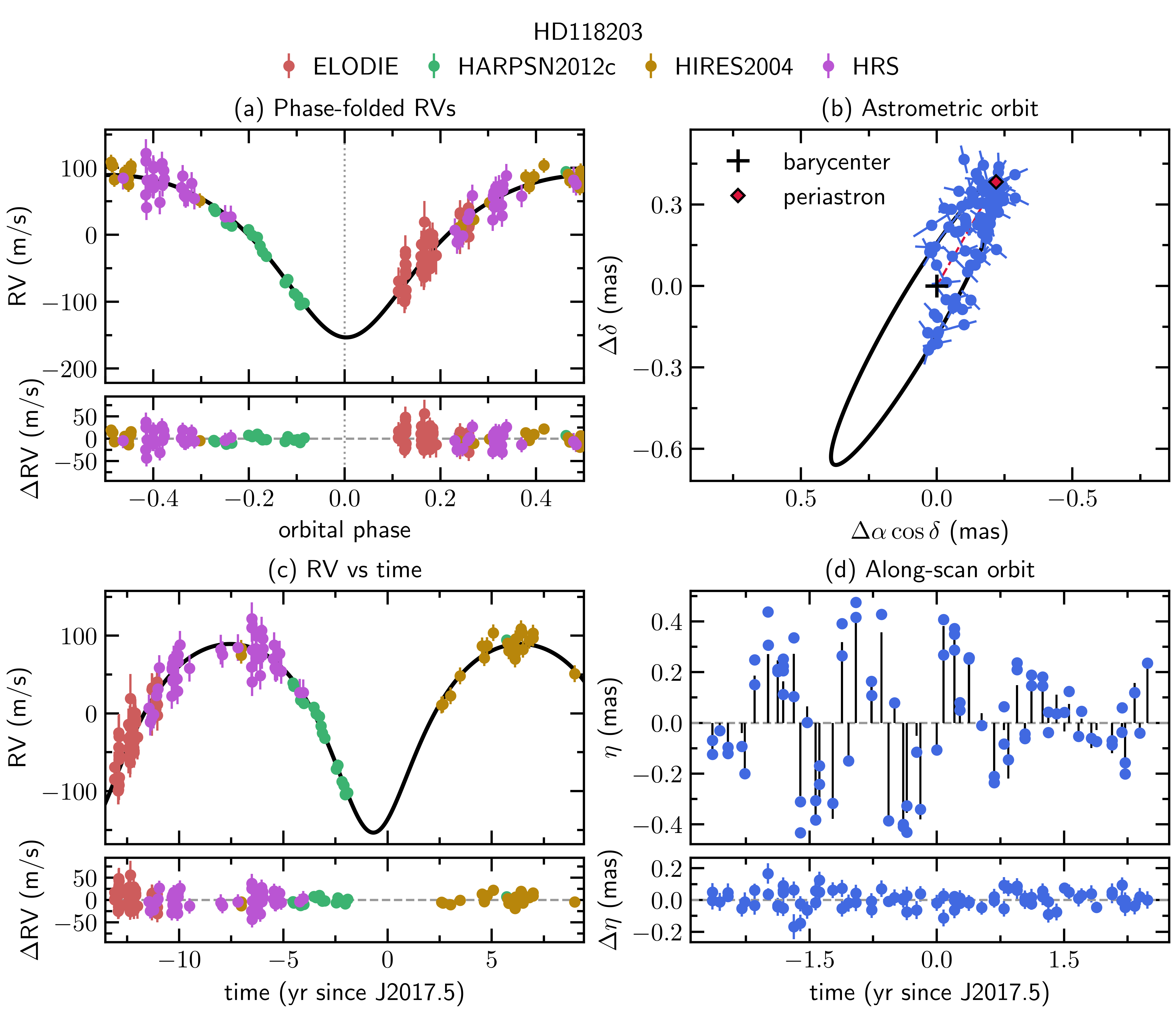}
\figsetgrpnote{Joint RV and astrometric fit for HD~118203. (a) Phase-folded RV orbit of the astrometric companion. Any long-term RV trend and contributions from other planets have been subtracted. Different colors denote different instruments. The adopted model is shown in black, with residuals below. Orbital phase zero corresponds to periastron. (b) Stellar reflex orbit projected onto the sky. The barycenter and periastron are marked by a black plus sign and a red diamond, respectively. (c) RV time series, retaining any long-term RV trend but subtracting the contributions from other planets. Residuals are shown below. (d) Along-scan astrometric orbit, with residuals below. Instrumental RV offsets have been removed, and error bars include the fitted jitter.}
\figsetgrpend

\figsetgrpstart
\figsetgrpnum{1.10}
\label{fig:summary-K2-232}
\figsetgrptitle{K2-232}
\figsetplot{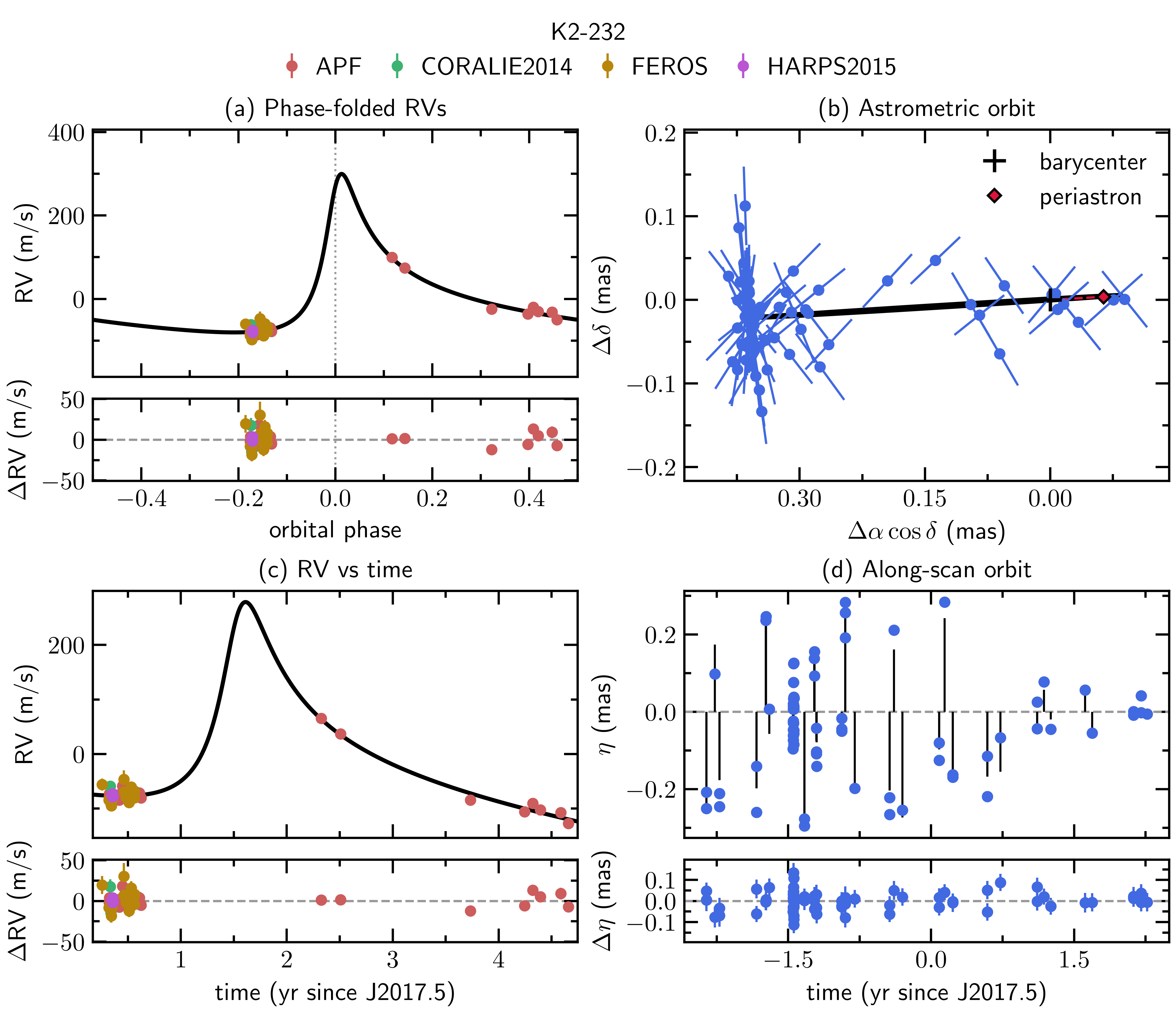}
\figsetgrpnote{Joint RV and astrometric fit for K2-232. (a) Phase-folded RV orbit of the astrometric companion. Any long-term RV trend and contributions from other planets have been subtracted. Different colors denote different instruments. The adopted model is shown in black, with residuals below. Orbital phase zero corresponds to periastron. (b) Stellar reflex orbit projected onto the sky. The barycenter and periastron are marked by a black plus sign and a red diamond, respectively. (c) RV time series, retaining any long-term RV trend but subtracting the contributions from other planets. Residuals are shown below. (d) Along-scan astrometric orbit, with residuals below. Instrumental RV offsets have been removed, and error bars include the fitted jitter.}
\figsetgrpend

\figsetgrpstart
\figsetgrpnum{1.11}
\label{fig:summary-KELT-6}
\figsetgrptitle{KELT-6}
\figsetplot{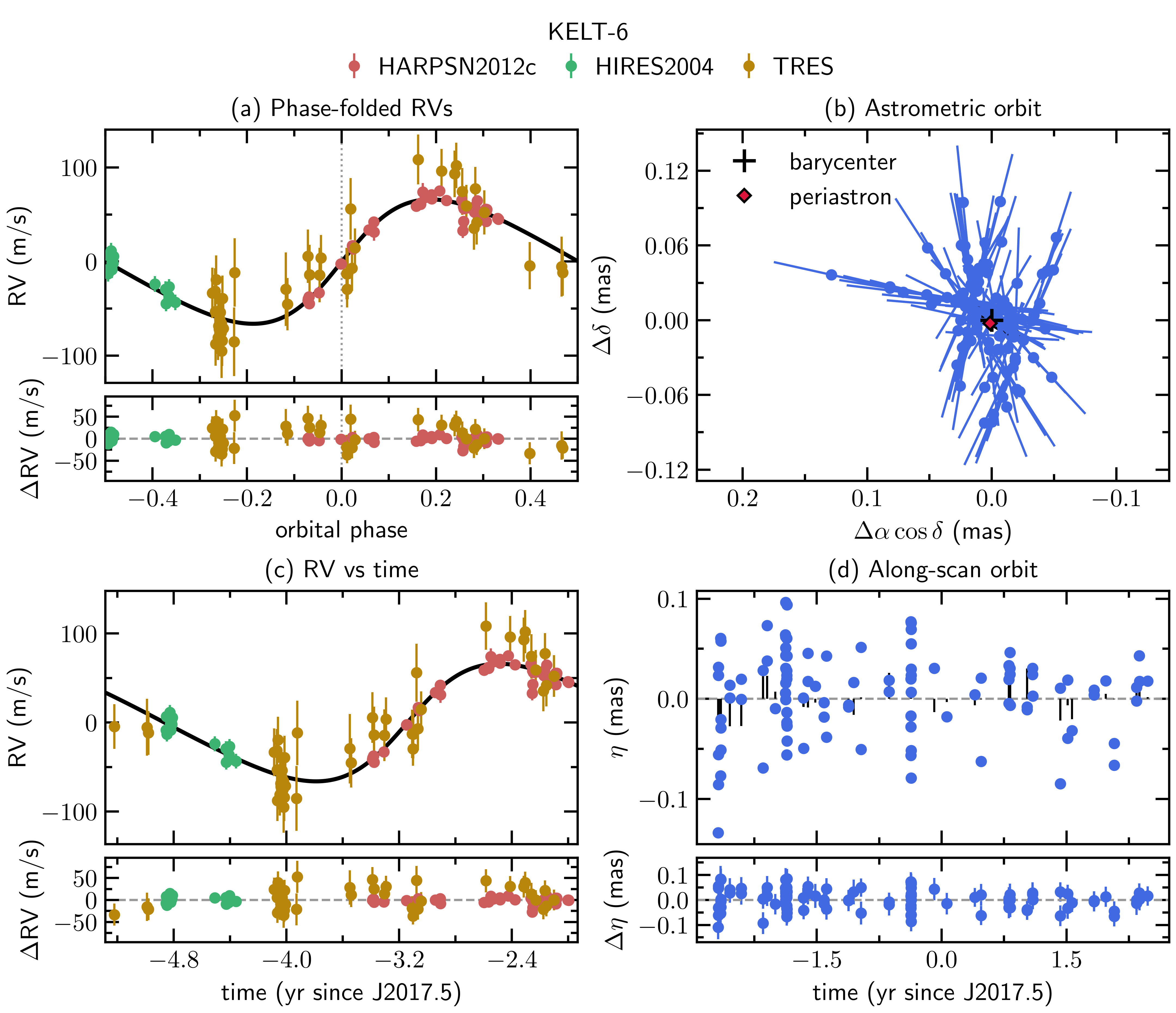}
\figsetgrpnote{Joint RV and astrometric fit for KELT-6. (a) Phase-folded RV orbit of the astrometric companion. Any long-term RV trend and contributions from other planets have been subtracted. Different colors denote different instruments. The adopted model is shown in black, with residuals below. Orbital phase zero corresponds to periastron. (b) Stellar reflex orbit projected onto the sky. The barycenter and periastron are marked by a black plus sign and a red diamond, respectively. (c) RV time series, retaining any long-term RV trend but subtracting the contributions from other planets. Residuals are shown below. (d) Along-scan astrometric orbit, with residuals below. Instrumental RV offsets have been removed, and error bars include the fitted jitter.}
\figsetgrpend

\figsetgrpstart
\figsetgrpnum{1.12}
\label{fig:summary-WASP-8}
\figsetgrptitle{WASP-8}
\figsetplot{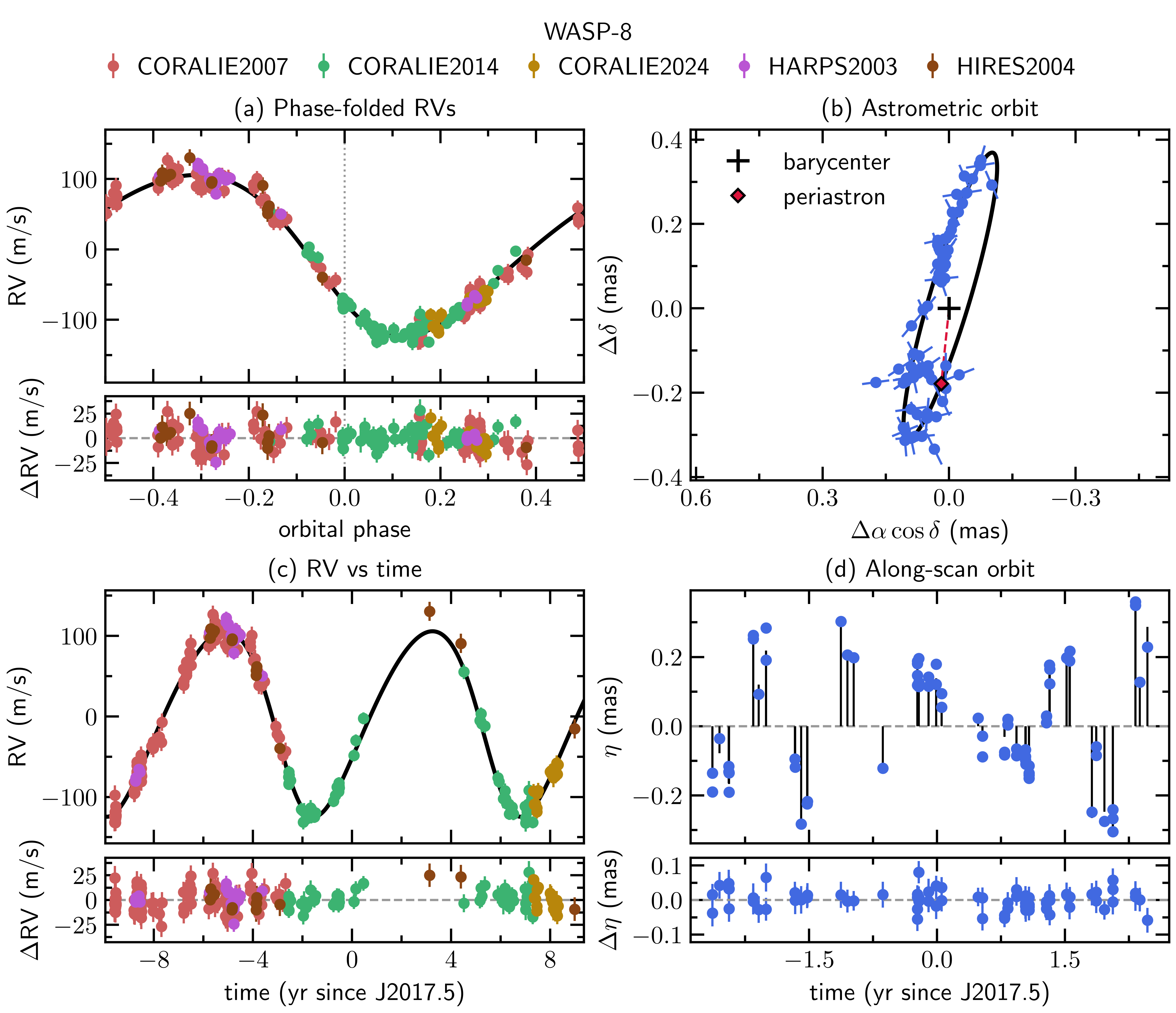}
\figsetgrpnote{Joint RV and astrometric fit for WASP-8. (a) Phase-folded RV orbit of the astrometric companion. Any long-term RV trend and contributions from other planets have been subtracted. Different colors denote different instruments. The adopted model is shown in black, with residuals below. Orbital phase zero corresponds to periastron. (b) Stellar reflex orbit projected onto the sky. The barycenter and periastron are marked by a black plus sign and a red diamond, respectively. (c) RV time series, retaining any long-term RV trend but subtracting the contributions from other planets. Residuals are shown below. (d) Along-scan astrometric orbit, with residuals below. Instrumental RV offsets have been removed, and error bars include the fitted jitter.}
\figsetgrpend

\figsetgrpstart
\figsetgrpnum{1.13}
\label{fig:summary-WASP-22}
\figsetgrptitle{WASP-22}
\figsetplot{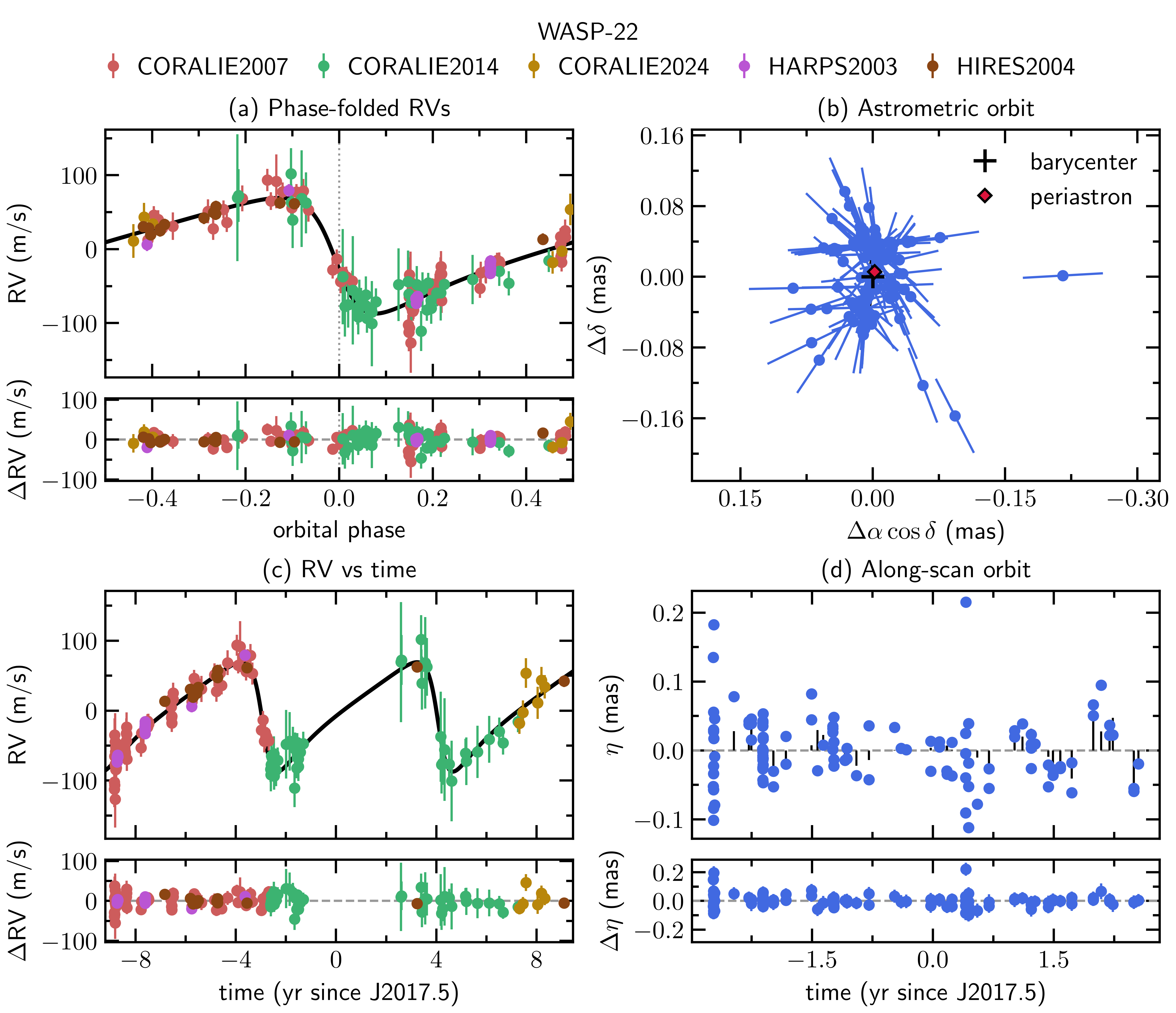}
\figsetgrpnote{Joint RV and astrometric fit for WASP-22. (a) Phase-folded RV orbit of the astrometric companion. Any long-term RV trend and contributions from other planets have been subtracted. Different colors denote different instruments. The adopted model is shown in black, with residuals below. Orbital phase zero corresponds to periastron. (b) Stellar reflex orbit projected onto the sky. The barycenter and periastron are marked by a black plus sign and a red diamond, respectively. (c) RV time series, retaining any long-term RV trend but subtracting the contributions from other planets. Residuals are shown below. (d) Along-scan astrometric orbit, with residuals below. Instrumental RV offsets have been removed, and error bars include the fitted jitter.}
\figsetgrpend

\figsetgrpstart
\figsetgrpnum{1.14}
\label{fig:summary-WASP-34}
\figsetgrptitle{WASP-34}
\figsetplot{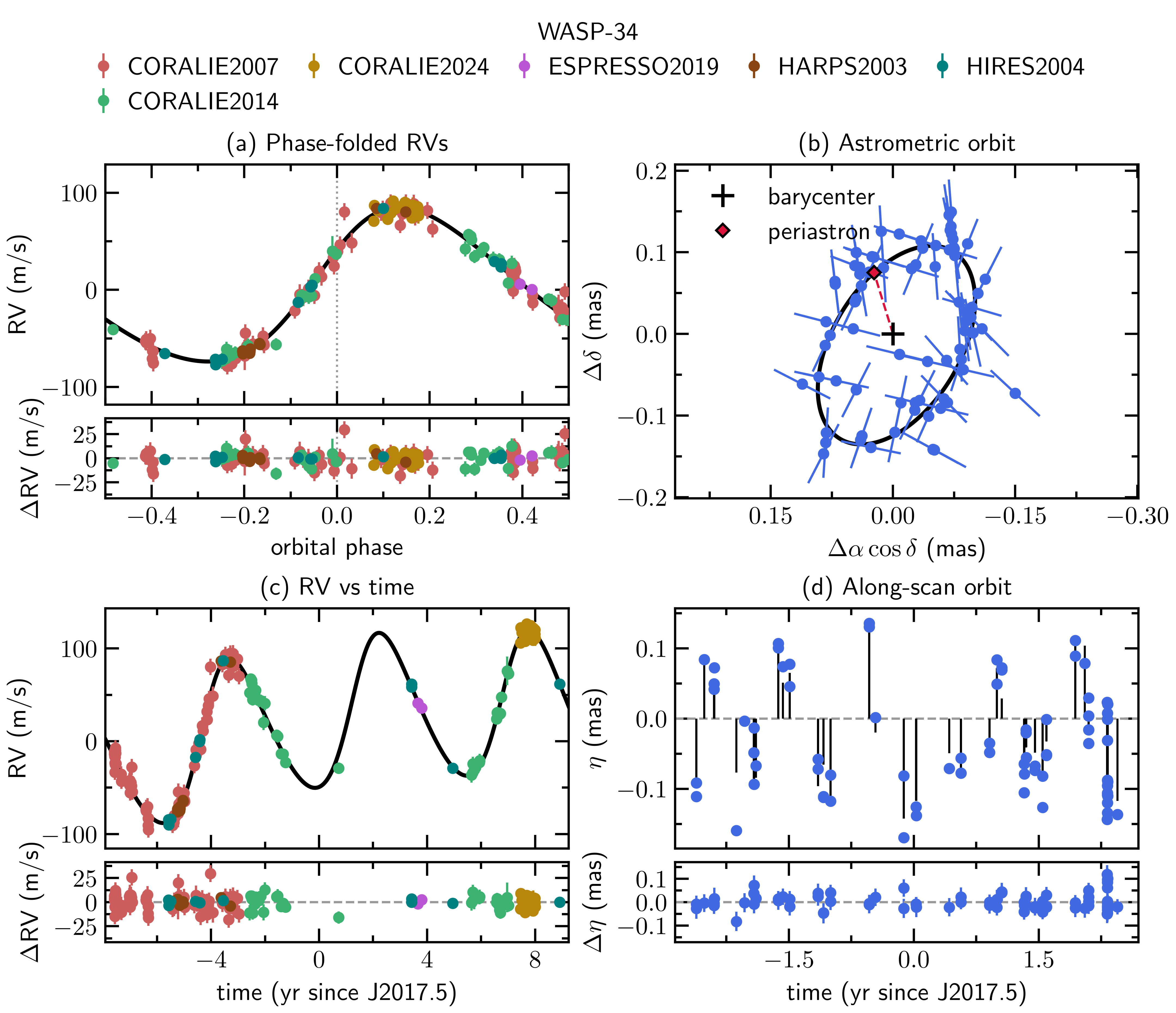}
\figsetgrpnote{Joint RV and astrometric fit for WASP-34. (a) Phase-folded RV orbit of the astrometric companion. Any long-term RV trend and contributions from other planets have been subtracted. Different colors denote different instruments. The adopted model is shown in black, with residuals below. Orbital phase zero corresponds to periastron. (b) Stellar reflex orbit projected onto the sky. The barycenter and periastron are marked by a black plus sign and a red diamond, respectively. (c) RV time series, retaining any long-term RV trend but subtracting the contributions from other planets. Residuals are shown below. (d) Along-scan astrometric orbit, with residuals below. Instrumental RV offsets have been removed, and error bars include the fitted jitter.}
\figsetgrpend

\figsetgrpstart
\figsetgrpnum{1.15}
\label{fig:summary-WASP-53}
\figsetgrptitle{WASP-53}
\figsetplot{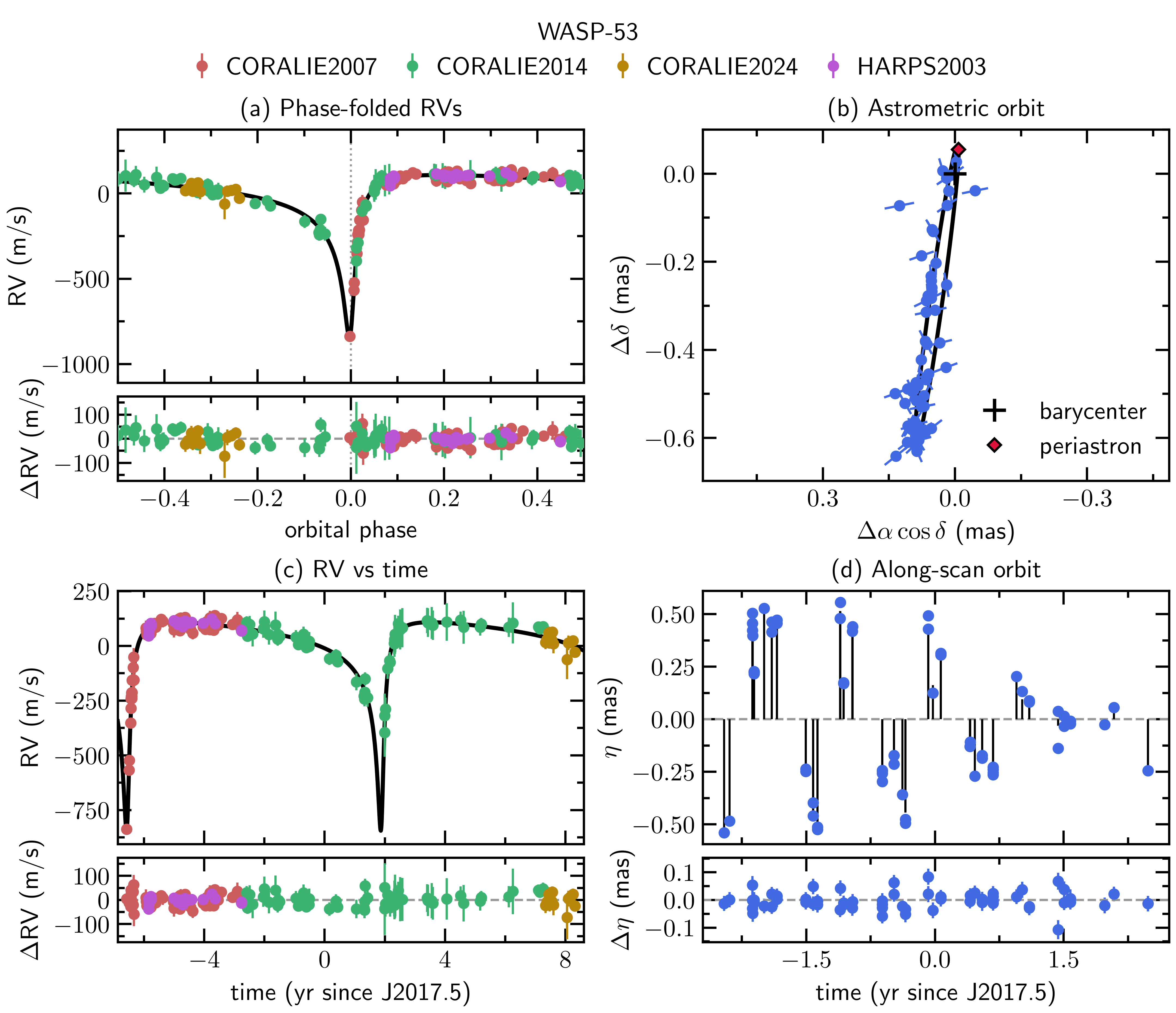}
\figsetgrpnote{Joint RV and astrometric fit for WASP-53. (a) Phase-folded RV orbit of the astrometric companion. Any long-term RV trend and contributions from other planets have been subtracted. Different colors denote different instruments. The adopted model is shown in black, with residuals below. Orbital phase zero corresponds to periastron. (b) Stellar reflex orbit projected onto the sky. The barycenter and periastron are marked by a black plus sign and a red diamond, respectively. (c) RV time series, retaining any long-term RV trend but subtracting the contributions from other planets. Residuals are shown below. (d) Along-scan astrometric orbit, with residuals below. Instrumental RV offsets have been removed, and error bars include the fitted jitter.}
\figsetgrpend

\figsetgrpstart
\figsetgrpnum{1.16}
\label{fig:summary-WASP-67}
\figsetgrptitle{WASP-67}
\figsetplot{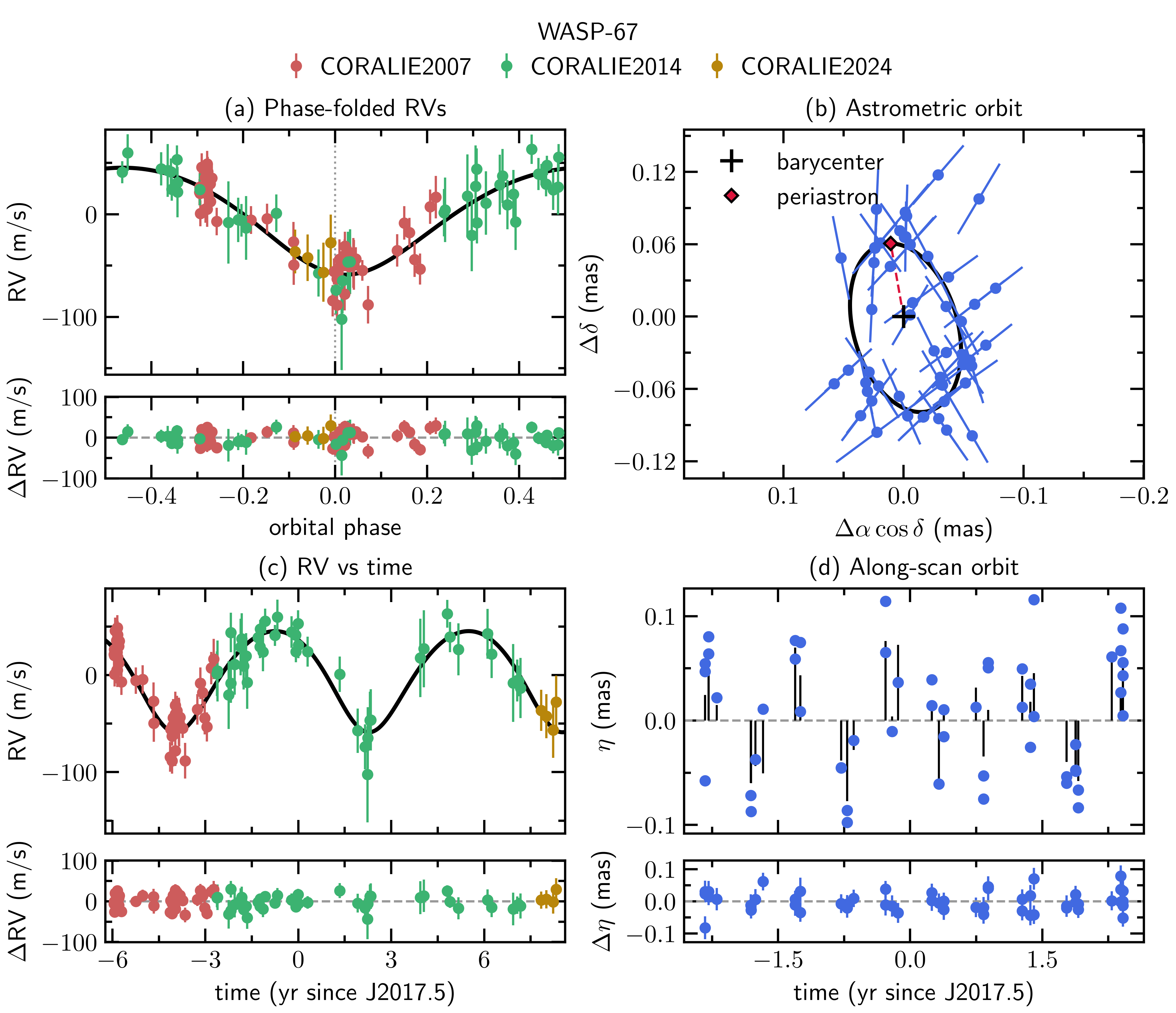}
\figsetgrpnote{Joint RV and astrometric fit for WASP-67. (a) Phase-folded RV orbit of the astrometric companion. Any long-term RV trend and contributions from other planets have been subtracted. Different colors denote different instruments. The adopted model is shown in black, with residuals below. Orbital phase zero corresponds to periastron. (b) Stellar reflex orbit projected onto the sky. The barycenter and periastron are marked by a black plus sign and a red diamond, respectively. (c) RV time series, retaining any long-term RV trend but subtracting the contributions from other planets. Residuals are shown below. (d) Along-scan astrometric orbit, with residuals below. Instrumental RV offsets have been removed, and error bars include the fitted jitter.}
\figsetgrpend

\figsetgrpstart
\figsetgrpnum{1.17}
\label{fig:summary-WASP-68}
\figsetgrptitle{WASP-68}
\figsetplot{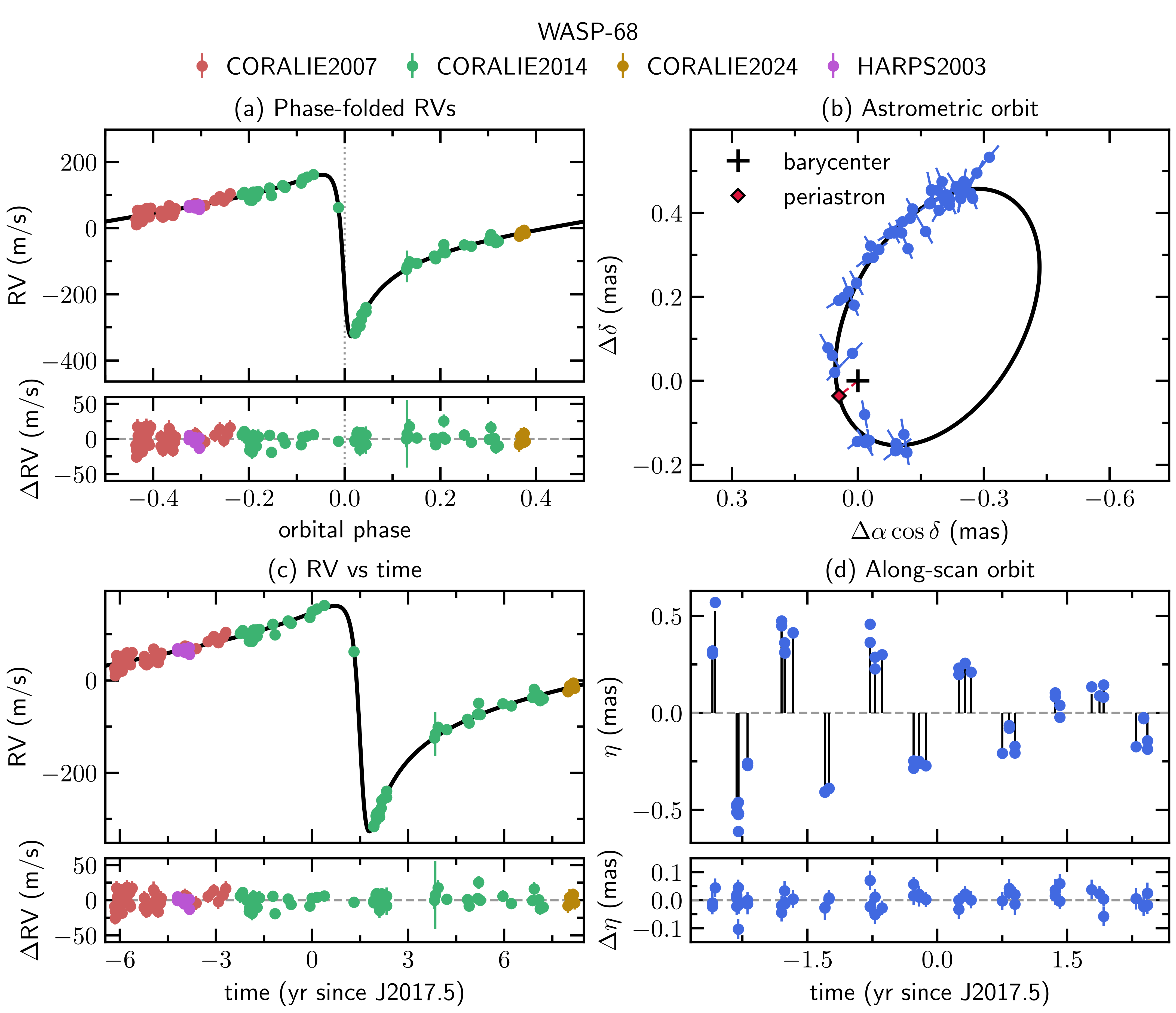}
\figsetgrpnote{Joint RV and astrometric fit for WASP-68. (a) Phase-folded RV orbit of the astrometric companion. Any long-term RV trend and contributions from other planets have been subtracted. Different colors denote different instruments. The adopted model is shown in black, with residuals below. Orbital phase zero corresponds to periastron. (b) Stellar reflex orbit projected onto the sky. The barycenter and periastron are marked by a black plus sign and a red diamond, respectively. (c) RV time series, retaining any long-term RV trend but subtracting the contributions from other planets. Residuals are shown below. (d) Along-scan astrometric orbit, with residuals below. Instrumental RV offsets have been removed, and error bars include the fitted jitter.}
\figsetgrpend

\figsetgrpstart
\figsetgrpnum{1.18}
\label{fig:summary-WASP-81}
\figsetgrptitle{WASP-81}
\figsetplot{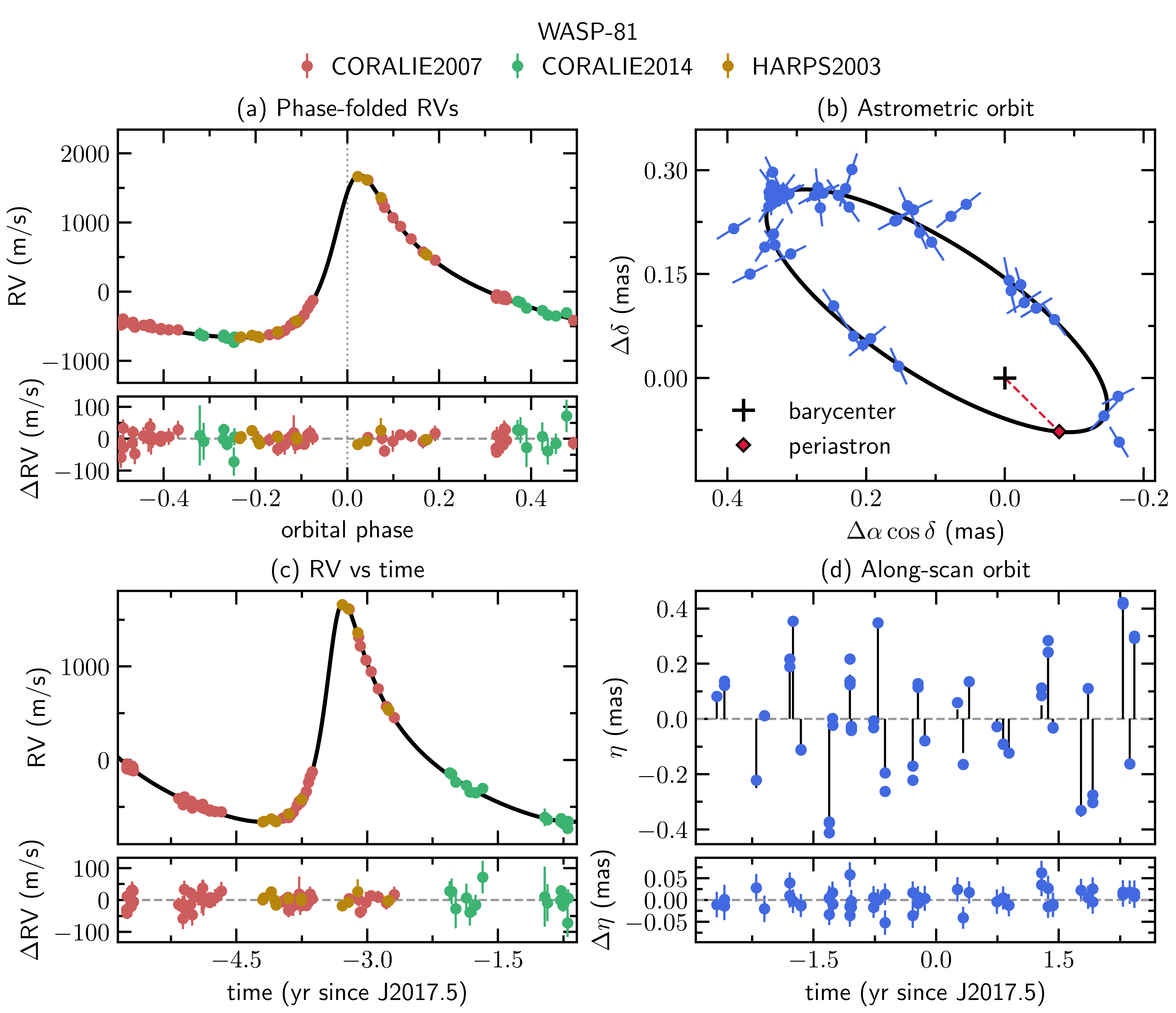}
\figsetgrpnote{Joint RV and astrometric fit for WASP-81. (a) Phase-folded RV orbit of the astrometric companion. Any long-term RV trend and contributions from other planets have been subtracted. Different colors denote different instruments. The adopted model is shown in black, with residuals below. Orbital phase zero corresponds to periastron. (b) Stellar reflex orbit projected onto the sky. The barycenter and periastron are marked by a black plus sign and a red diamond, respectively. (c) RV time series, retaining any long-term RV trend but subtracting the contributions from other planets. Residuals are shown below. (d) Along-scan astrometric orbit, with residuals below. Instrumental RV offsets have been removed, and error bars include the fitted jitter.}
\figsetgrpend

\figsetgrpstart
\figsetgrpnum{1.19}
\label{fig:summary-WASP-99}
\figsetgrptitle{WASP-99}
\figsetplot{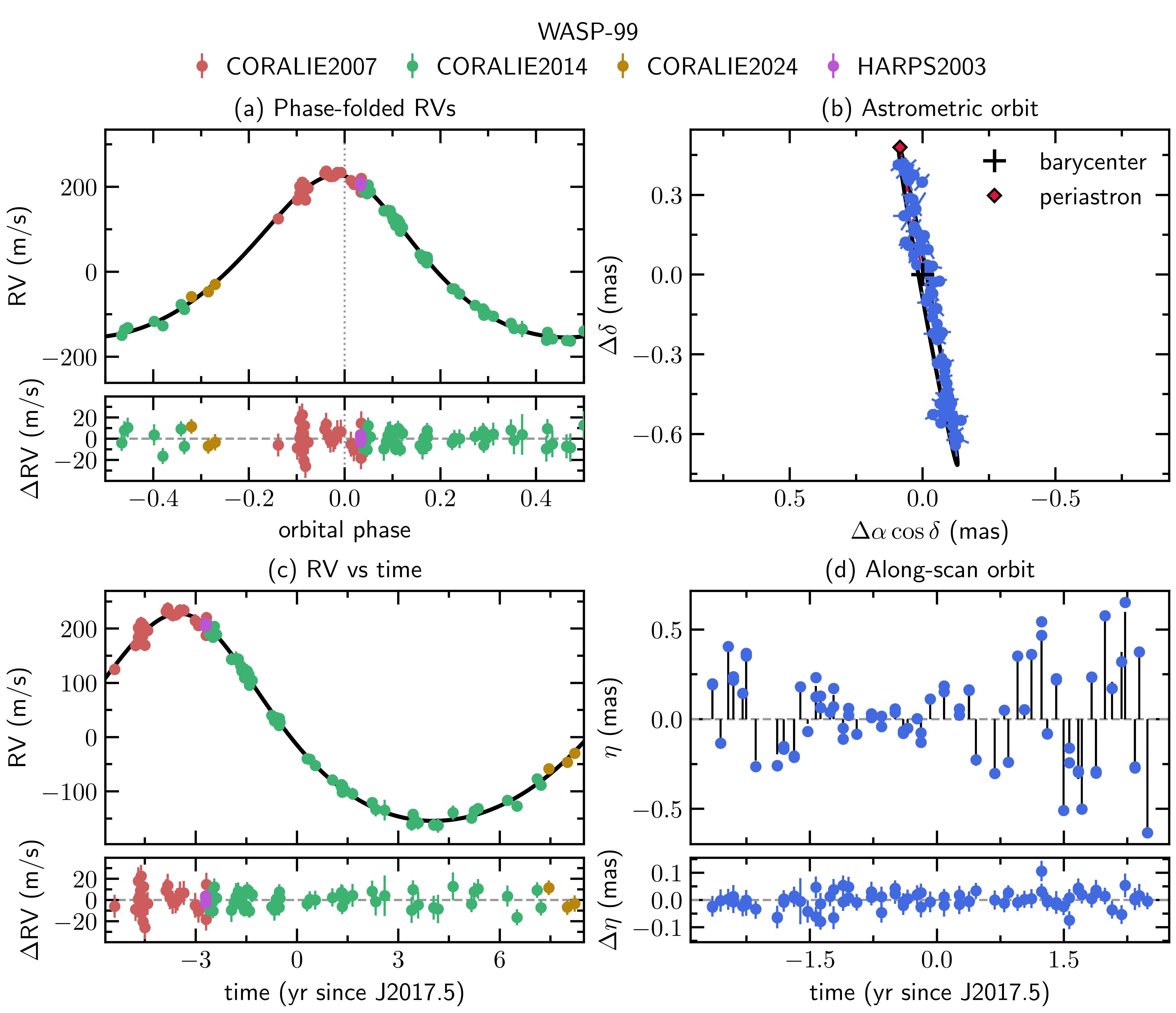}
\figsetgrpnote{Joint RV and astrometric fit for WASP-99. (a) Phase-folded RV orbit of the astrometric companion. Any long-term RV trend and contributions from other planets have been subtracted. Different colors denote different instruments. The adopted model is shown in black, with residuals below. Orbital phase zero corresponds to periastron. (b) Stellar reflex orbit projected onto the sky. The barycenter and periastron are marked by a black plus sign and a red diamond, respectively. (c) RV time series, retaining any long-term RV trend but subtracting the contributions from other planets. Residuals are shown below. (d) Along-scan astrometric orbit, with residuals below. Instrumental RV offsets have been removed, and error bars include the fitted jitter.}
\figsetgrpend

\figsetgrpstart
\figsetgrpnum{1.20}
\label{fig:summary-WASP-132}
\figsetgrptitle{WASP-132}
\figsetplot{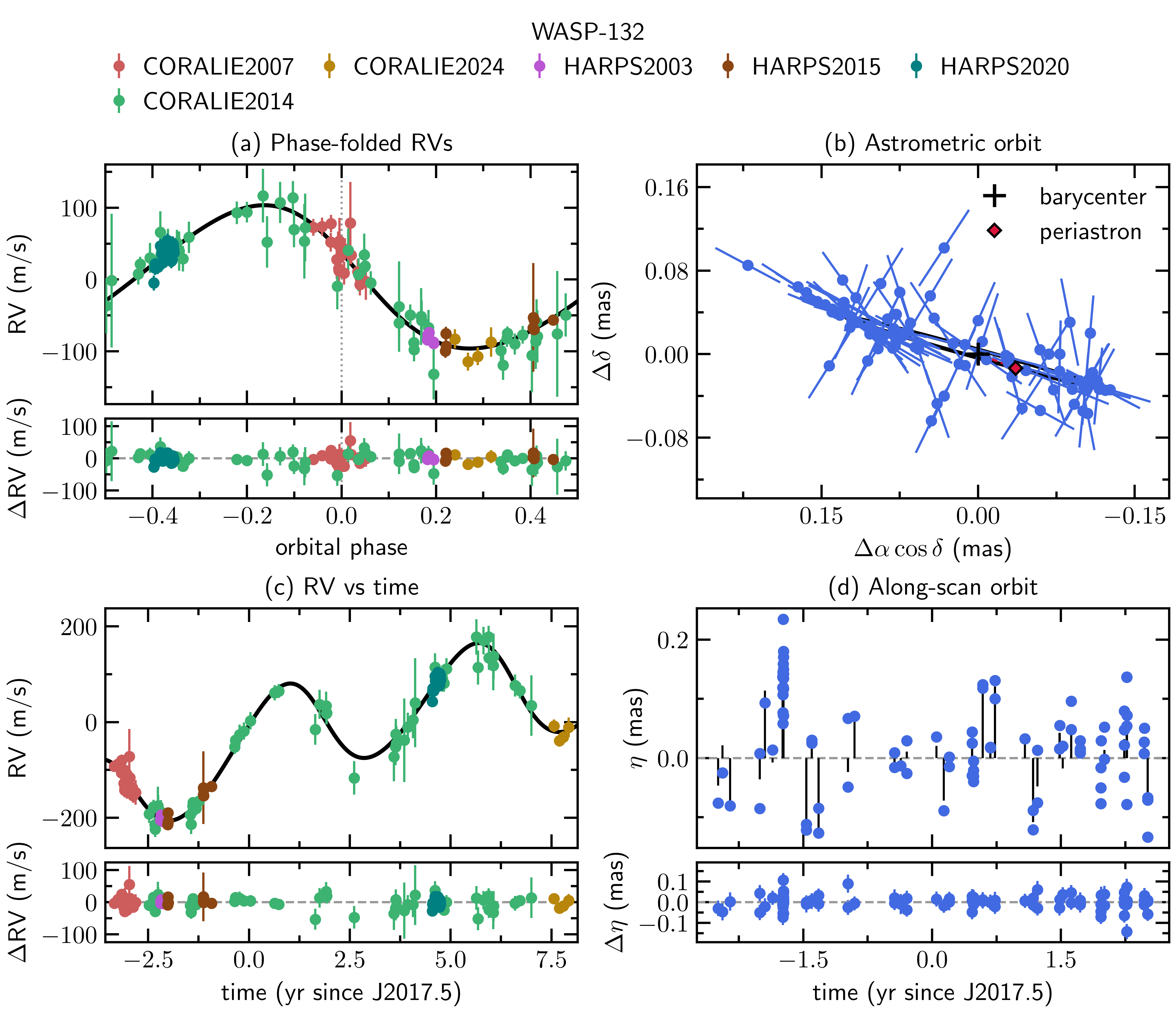}
\figsetgrpnote{Joint RV and astrometric fit for WASP-132. (a) Phase-folded RV orbit of the astrometric companion. Any long-term RV trend and contributions from other planets have been subtracted. Different colors denote different instruments. The adopted model is shown in black, with residuals below. Orbital phase zero corresponds to periastron. (b) Stellar reflex orbit projected onto the sky. The barycenter and periastron are marked by a black plus sign and a red diamond, respectively. (c) RV time series, retaining any long-term RV trend but subtracting the contributions from other planets. Residuals are shown below. (d) Along-scan astrometric orbit, with residuals below. Instrumental RV offsets have been removed, and error bars include the fitted jitter.}
\figsetgrpend

\figsetend
\endgroup

\begin{figure*}[t]
    \centering
    \includegraphics[width=\textwidth]{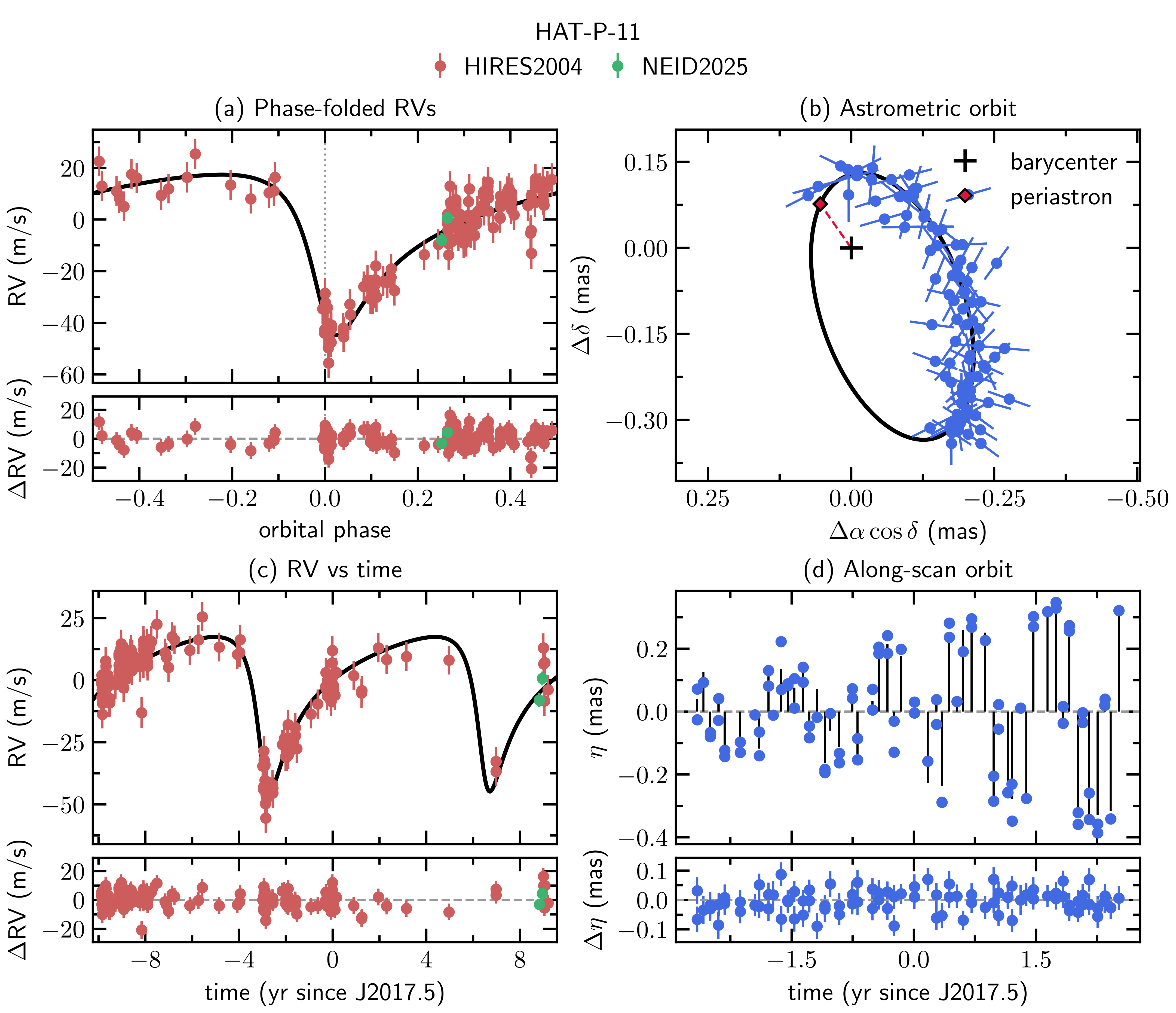}
    \caption{Joint RV and astrometric fit for HAT-P-11. (a) Phase-folded RV orbit of the astrometric companion. Any long-term RV trend and contributions from other planets have been subtracted. Different colors denote different instruments. The adopted model is shown in black, with residuals below. Orbital phase zero corresponds to periastron. (b) Stellar reflex orbit projected onto the sky. This was constructed using the adopted orbit model. The barycenter and periastron are marked by a black plus sign and a red diamond, respectively. (c) RV time series, retaining any long-term RV trend but subtracting the contributions from other planets. Residuals are shown below. (d) Along-scan astrometric orbit, with residuals below. Instrumental RV offsets have been removed, and error bars include the fitted jitter. Equivalent figures for all 20 systems are provided in the online figure set.}
    \label{fig:system_summaries}
\end{figure*}

\subsubsection{$\pi$ Men}

$\pi$~Men is a nearby, bright G-type star hosting a massive outer companion, $\pi$~Men~b ($P_b\approx2090$ days, $e_b\approx0.64$), originally discovered through RVs \citep{Jones2002}. TESS subsequently discovered the transiting super-Earth $\pi$~Men~c \citep[$P_c\approx6.27$ days;][]{Huang2018, Gandolfi2018}. Measurements of the RM effect for planet c yielded a sky-projected stellar obliquity of $\lambda=-24.0\pm4.1\degr$, indicating a modest spin--orbit misalignment \citep{KunovacHodzic2021}. RV analyses have also identified a signal with a period of approximately 125 days, interpreted as a possible third planet, $\pi$~Men~d \citep{Hatzes2022,Larsen2026}.

Joint analyses of RVs and Hipparcos--Gaia astrometry have constrained the orientation of the outer orbit. \citet{DeRosa2020} measured $i_b=49.9^{+5.3}_{-4.5}\degr$ and $M_b=13.01^{+1.03}_{-0.95}\,M_{\rm Jup}$, while \citet{Damasso2020} obtained $i_b=45.8^{+1.4}_{-1.1}\degr$ and $M_b=14.1^{+0.5}_{-0.4}\,M_{\rm Jup}$. More recently, \citet{Xiao2026} reported $i_b=57.2^{+3.2}_{-2.8}\degr$. These measurements, together with the analysis of \citet{XuanWyatt2020}, imply minimum mutual inclinations of approximately $30$--$40\degr$ between planets b and c.

Figure~\ref{fig:summary-PiMen} shows the astrometric and RV data for $\pi$ Men together with the best fit. Our RV model includes three Keplerian signals, corresponding to planets b and c and the candidate planet d, while
our astrometric model includes
only planet b. The adopted model includes neither an additional RV trend nor astrometric acceleration. We obtain $i_b=62.30\pm0.67\degr$ and $M_b=11.14\pm0.28\,M_{\rm Jup}$. Combining the inclination posterior of planet b with the photometrically constrained inclination of planet c, we obtain $\Delta I=24.75\pm0.68\degr$. This confirms that the two orbital planes are misaligned, although their minimum separation is smaller than inferred from the earlier Hipparcos--Gaia analyses. Our solution favors a more nearly edge-on orbit and a lower companion mass than those reported by \citet{DeRosa2020} and \citet{Damasso2020}, with the latter being more discrepant.
Our results are compatible with those of \citet{Xiao2026},
and the astrometry-only solution
reported by \cite{GaiaDR4Exoplanets} ($i_b=64\pm2\degr$ and $M_b=10.5\pm0.5\,M_{\rm Jup}$).

\subsubsection{Gaia-4}

Gaia-4 is a low-mass K dwarf ($M_\star\approx0.64\,M_\odot$) hosting Gaia-4~b, one of
the first planets discovered through Gaia astrometry and subsequently confirmed with RVs \citep{Stefansson2025}. Combining the Gaia DR3 orbital solution with RVs, \citet{Stefansson2025} obtained $P\approx571$ days, $e\approx0.34$, $i=116.9^{+4.2}_{-4.4}\degr$, and $M_p\approx11.8\,M_{\rm Jup}$. \citet{Barbato2026} performed additional RV observations, yielding $P\approx574$ days for a single-Keplerian model, although they
favored a model with an additional quadratic RV trend in which $P\approx589$ days and $e\approx0.32$.

Gaia-4 was useful for testing our code before DR4, owing
to the availability of pre-release epoch astrometry.
Figure~\ref{fig:summary-Gaia-4} displays the results
of our joint fit of the DR4 and RV data,
adopting a single-Keplerian model without an additional RV trend
or astrometric acceleration. This model has the highest evidence
and is favored over the model with a quadratic RV trend by
$\Delta\log Z=4.32$.
For the adopted model, we obtain
$P=575.60^{+0.83}_{-0.84}\,\mathrm{d}$,
$e=0.3215^{+0.0092}_{-0.0095}$,
$i=120.66^{+1.63}_{-1.71}\degr$, and
$M_p=10.73^{+0.36}_{-0.34}\,M_{\rm Jup}$.
These parameters are consistent with those of
\citet{Kanodia2026}, who also jointly analyzed the Gaia DR4
pre-release epoch astrometry and RVs, and with the Gaia-only DR4 solution reported by \citet{GaiaDR4Exoplanets}.
Our period and eccentricity agree with the single-Keplerian
solution of \citet{Barbato2026}.
The inclination remains consistent with that of
\citet{Stefansson2025}, with an uncertainty smaller by a factor
of approximately 2.6, while our inferred mass is
approximately 9\% lower.

\subsection{Hot Jupiters}

\subsubsection{CoRoT-20}

CoRoT-20 is a G-type star hosting a massive HJ, CoRoT-20 b ($M_b\approx4.3\,M_{\rm Jup}$), discovered by the CoRoT mission \citep{Deleuil2012}. The planet has an orbital period of $P_b\approx9.24$ days and an eccentricity of $e_b\approx0.56$. An additional substellar companion, CoRoT-20 c, was discovered through RV monitoring \citep{Rey2018}. This outer companion has an orbital period of $P_c\approx1675$ days, an eccentricity of $e_c\approx0.60$, and a minimum mass of $M_c\sin i_c\approx17\,M_{\rm Jup}$, placing it in the brown dwarf regime. 

Our adopted model includes both companions in the RV component and only CoRoT-20 c in the astrometry, without an additional RV trend or astrometric acceleration. The RV and astrometric data, along with the best-fit model, are shown in Figure~\ref{fig:summary-CoRoT-20}.
We obtained $i_c=102^{+22}_{-26}\degr$ and $M_c=17.6^{+2.8}_{-1.5}\,M_{\rm Jup}$, placing the companion in the brown-dwarf mass regime. Combining its inclination with the photometric constraint on CoRoT-20 b gives a minimum mutual inclination of $\Delta I=15^{+17}_{-12}\degr$, consistent with alignment.

\subsubsection{HAT-P-2}

HAT-P-2 is a bright F-type star hosting a massive HJ, HAT-P-2 b ($M_b\approx9\,M_{\rm Jup}$), on an
orbit with $P_b\approx5.63$ days and
$e_b\approx0.51$ \citep{Bakos2007}.
The planet has a nearly aligned orbit relative to the stellar spin axis, with a measured projected obliquity of $\lambda\approx9\degr$ \citep{Winn2007_HATP2, Albrecht2012}. Long-term RV variations provided evidence for an additional companion \citep{Lewis2013, Knutson2014}.
Combining RV data with Hipparcos--Gaia astrometry,
\citet{deBeurs2023} confirmed the existence of HAT-P-2~c, a massive outer companion with
$P_c\approx8500$ days, $e_c\approx0.37$, $M_c\approx11\,M_{\rm Jup}$,
and $i_c=90\pm16\degr$ \citep[see also][]{Xiao2026}.
These results imply $\Delta I \approx 0\pm15\degr$,
suggesting that the two planets have nearly coplanar orbits despite their substantial orbital eccentricities. The system has also attracted attention because of possible orbital evolution of HAT-P-2~b, although the inferred apsidal precession and eccentricity evolution depend sensitively on the adopted model for the outer companion \citep{deWit2017, deBeurs2023}.

Our adopted model includes both planets in the RVs and only HAT-P-2 c in the astrometry, without an additional RV trend or astrometric acceleration. This model has the highest evidence, although alternatives including linear or quadratic RV trends remain plausible, with $\Delta\log Z<1$. The astrometric and RV data, along with the best-fit model, are shown in Figure~\ref{fig:summary-HAT-P-2}.
We obtained $i_c=93^{+32}_{-35}\degr$, $M_c=11.5^{+3.8}_{-2.6}\,M_{\rm Jup}$, and a minimum mutual inclination of $\Delta I=21^{+19}_{-17}\degr$. The mass and inclination are consistent with the Hipparcos--Gaia constraints of \citet{deBeurs2023}, although our inclination posterior is broader. The orbital period remains poorly constrained, with $P_c=14645^{+7456}_{-4546}\,\mathrm{d}$.
The period posterior favors longer periods than previously reported,
although shorter periods remain viable
and the long-period tail extends toward the adopted prior limit of $30{,}000\,\mathrm{d}$. This uncertainty reflects the incomplete coverage of the outer orbit, whose median period exceeds both the approximately 20-year RV baseline and the Gaia observing baseline.

\subsubsection{HAT-P-13}

HAT-P-13 is a G-type star hosting a transiting HJ, HAT-P-13 b ($M_b\approx0.85\,M_{\rm Jup}$), with an orbital period of $P_b\approx2.92$ days \citep{Bakos2009}. The system also hosts a massive outer companion, HAT-P-13 c, with $P_c\approx446$ days, $e_c\approx0.66$, and $M_c\sin i_c\approx15\,M_{\rm Jup}$ \citep{Bakos2009, Winn2010-hatp13, Knutson2014}. The inner planet has a nearly circular orbit ($e_b\lesssim 0.01$) and a projected stellar obliquity of $\lambda\approx2\degr$, consistent with spin--orbit alignment \citep{Winn2010-hatp13}. Long-term RV monitoring has also revealed an additional acceleration, suggesting the presence of a third, more distant companion \citep{Winn2010, Knutson2014}. The architecture of HAT-P-13 has attracted interest because secular interactions with the eccentric outer companion could maintain a small but nonzero eccentricity for the inner planet. Assuming coplanar orbits and apsidal
alignment, this configuration could provide constraints on the HJ's tidal Love number \citep{Batygin2009, Buhler2016}, although
the underlying assumptions in this inference have
been questioned \citep{Mardling2010, Hardy2017}. Until DR4,
the orbital inclination of HAT-P-13~c was poorly constrained, leaving the relative orientation of the two planetary orbits uncertain.

Figure~\ref{fig:summary-HAT-P-13} shows the RV and astrometric data for HAT-P-13, along with the best-fit model. Our adopted model includes both planets in the RVs, an additional linear RV trend, and only HAT-P-13 c in the astrometric component, without astrometric acceleration. Although the model with a quadratic RV trend is
favored by the Bayesian evidence, the preference
is slight ($\Delta\log Z=1.31$). We therefore adopt the simpler linear-trend model. We obtained $i_c=101^{+11}_{-13}\degr$ and $M_c=15.22^{+0.82}_{-0.59}\,M_{\rm Jup}$, placing the companion close to the minimum mass inferred from previous RV analyses \citep{Winn2010-hatp13,Knutson2014}. Combining the outer inclination with the photometric constraint on HAT-P-13 b gives a minimum mutual inclination of $\Delta I=6.0^{+8.0}_{-4.0}\degr$. These orbital inclinations are compatible with the nearly coplanar configuration invoked in studies of the inner planet's tidal Love number \citep{Batygin2009,Buhler2016}.

\subsubsection{HAT-P-17}

HAT-P-17 is a bright K dwarf ($M_\star\approx0.89\,M_\odot$) hosting two known giant planets \citep{Howard2012}. The inner planet, HAT-P-17~b, is a transiting Saturn-mass planet ($M_b\approx0.56\,M_{\rm Jup}$) with $P_b\approx10.34$ days,
$e_b\approx0.34$, and $\lambda_b=-27.5\pm6.7\degr$ \citep{Mancini2022}. The outer companion, HAT-P-17~c, was discovered through RV observations and initially reported to have an orbital period of $\approx1610$ days \citep{Howard2012}. Subsequent RV monitoring revealed a longer orbital period \citep{Fulton2013}, with \citet{Bonomo2017} deriving $P_c\approx3970$ days, $e_c\approx0.30$, and $M_c\sin i_c\approx2.9\,M_{\rm Jup}$. 

Our adopted model includes both planets in the RV component, an additional linear RV trend, and only HAT-P-17 c in the astrometric component, without astrometric acceleration. 
Figure~\ref{fig:summary-HAT-P-17} shows the data and model.
We obtained $i_c=85.3^{+7.6}_{-7.4}\degr$, $M_c=2.554^{+0.099}_{-0.093}\,M_{\rm Jup}$, and a minimum mutual inclination of $\Delta I=5.4^{+6.3}_{-4.2}\degr$. The recovered period, $P_c=3899^{+23}_{-22}\,\mathrm{d}$, and eccentricity, $e_c=0.323\pm0.013$, agree with the longer-period RV solution of \citet{Bonomo2017}, with a substantially improved period precision. The nearly edge-on orientation places the true mass close to our inferred RV minimum mass, $M_c\sin i_c=2.527^{+0.086}_{-0.088}\,M_{\rm Jup}$, which is lower than the $2.88\pm0.10\,M_{\rm Jup}$ reported by \citet{Bonomo2017}.

\subsubsection{HATS-59}\label{sec:hats59}

HATS-59 is a Sun-like star ($M_\star\approx1.04\,M_\odot$) hosting two known companions, first reported by \citet{Sarkis2018}. The inner planet, HATS-59~b, is a transiting HJ with $P_b\approx5.42$ days, $M_b\approx0.81\,M_{\rm Jup}$, and $e_b\approx0.13$.
The outer companion, HATS-59~c, was detected through RV observations and has $P_c\approx1422$ days,
$M_c\sin i_c\approx12.7\,M_{\rm Jup}$, and
an orbit consistent with being circular \citep[$e_c<0.083$;][]{Sarkis2018}.
Its minimum mass lies close to the conventional deuterium-burning boundary between giant planets and brown dwarfs.
The presence of such a massive outer companion, together with the possible eccentricity of HATS-59~b, motivated \citet{Sarkis2018} to consider dynamical excitation and high-eccentricity migration as potential explanations for the system's architecture. Neither the projected stellar obliquity of HATS-59~b nor the orbital inclination of HATS-59 c has been measured, leaving their relative orientations unconstrained.

Figure~\ref{fig:summary-HATS-59} shows the RV and astrometric data for HATS-59, along with the best-fit model. Our adopted model includes both companions in the RV component and only HATS-59 c in the astrometric component, without an additional RV trend or astrometric acceleration. We obtained $i_c=100^{+15}_{-17}\degr$, $M_c=10.7^{+1.7}_{-2.0}\,M_{\rm Jup}$, and a minimum mutual inclination of $\Delta I=11.5^{+12.8}_{-9.4}\degr$. The recovered period, $P_c=1421^{+17}_{-18}\,\mathrm{d}$, agrees with \citet{Sarkis2018}. Whereas \citet{Sarkis2018} assumed a circular orbit
for the outer companion, we allowed its eccentricity to vary, obtaining a broad posterior with $e_c=0.175^{+0.112}_{-0.084}$. Our inferred RV minimum mass, $M_c\sin i_c=10.2^{+1.6}_{-1.9}\,M_{\rm Jup}$, is somewhat lower than their reported $12.70\pm0.87\,M_{\rm Jup}$. The true-mass posterior lies predominantly below the conventional deuterium-burning boundary of approximately $13\,M_{\rm Jup}$, although its upper tail extends above this threshold.

\subsubsection{HD 118203}\label{sec:hd118203}

HD 118203 is a bright, slightly evolved G-type star ($M_\star\approx1.2\,M_\odot$, $R_\star\approx2.0\,R_\odot$) hosting a transiting HJ, HD 118203 b,
with $P_b\approx6.13$ days, $M_b\approx2.1\,M_{\rm Jup}$, 
and $e_b\approx0.31$.
The planet was originally discovered through RVs \citep{DaSilva2006} and subsequently found to transit
using TESS data \citep{Pepper2020}.
Long-term RV monitoring revealed an additional massive companion, HD 118203~c, on a moderately eccentric orbit ($P_c\approx5100$ days, $a_c\approx6.2$ au, $e_c\approx0.26$), independently characterized by \citet{Maciejewski2024} and \citet{Zhang2024}.
Combining RVs with Hipparcos--Gaia astrometry, these studies measured orbital inclinations of $i_c=95^{+15}_{-19}\degr$ and $i_c=93.7^{+11.9}_{-13.8}\degr$, respectively, corresponding to $M_c \approx11$--$12\,M_{\rm Jup}$
and a minimum mutual inclination of $\Delta I=9.8^{+8.6}_{-6.7}\degr$ \citep[see also][]{Xiao2026}.
\citet{Zhang2024} measured the host star's
sky-projected obliquity with respect to the HJ's orbit,
finding
$\lambda_b =-11.7^{+7.6}_{-10.0}\degr$,
consistent with an independent measurement by \citet{Knudstrup2024}.
However, these studies disagreed on
the star's true obliquity: \citet{Zhang2024} reported $\psi_b<33.5\degr$ (95\% confidence), whereas \citet{Knudstrup2024} obtained $\psi_b=75^{+3}_{-5}\degr$. This discrepancy arises primarily from different
inferred stellar rotation periods.

Figure~\ref{fig:summary-HD118203} shows the RV and astrometric data for HD 118203, along with the best-fit model. Our adopted model includes both planets in the RV component and only HD~118203 c in the astrometric component, together with astrometric acceleration and no additional RV trend. This model has the highest evidence and is favored over the corresponding model without astrometric acceleration by $\Delta\log Z=3.85$. The additional astrometric acceleration components are $a_{\alpha *}=-0.050^{+0.074}_{-0.059}\,\mathrm{mas\,yr^{-2}}$ and $a_{\delta}=0.028^{+0.023}_{-0.043}\,\mathrm{mas\,yr^{-2}}$. These coefficients describe acceleration beyond the
reflex motion induced by HD~118203 c. Their posterior distributions are correlated, and both marginal 68\% credible intervals include zero.
We obtained $i_c=91^{+16}_{-17}\degr$, $M_c=11.84^{+0.79}_{-0.68}\,M_{\rm Jup}$, and a minimum mutual inclination of $\Delta I=10.6^{+11.1}_{-8.1}\degr$. The recovered period, $P_c=5096^{+65}_{-64}\,\mathrm{d}$, and eccentricity, $e_c=0.249\pm0.025$, also agree with the published orbital solutions. Our mass and inclination are consistent with the Hipparcos--Gaia analyses of \citet{Maciejewski2024} and \citet{Zhang2024}, and the inclination agrees with \citet{Xiao2026}. However, our inclination constraint is broader than those reported by \citet{Zhang2024} and \citet{Xiao2026} likely because the orbital period is much longer than the baseline of Gaia DR4.

\subsubsection{K2-232}\label{sec:k2232}

K2-232 is a bright late-F star hosting an eccentric transiting gas giant, K2-232~b ($P_b\approx11.17$ days, $M_b\approx0.43\,M_{\rm Jup}$, $e_b\approx0.25$), independently discovered by \citet{Brahm2018} and \citet{Yu2018}. RM observations revealed a low projected stellar obliquity ($\lambda=-11.1\pm6.6\degr$;
\citealt{Wang2021}).
\citet{Ranshaw2026} reported the RV-based
discovery of an outer giant companion, K2-232~c, with $P_c\approx1950$ days ($a_c\approx3.2$ au),
$e_c\approx0.35$, and $M_c\sin i_c\approx5.3\,M_{\rm Jup}$. 

We adopted a model containing both planets in the RV component, an additional linear RV trend, and the astrometric signal of K2-232~c, without additional astrometric acceleration. The astrometric and RV data along with the best model are shown in Figure~\ref{fig:summary-K2-232}.
We obtained $P_c=2198^{+568}_{-347}\,\mathrm{d}$, $e_c=0.612^{+0.111}_{-0.125}$, $i_c=89.5^{+7.0}_{-7.5}\degr$, and $M_c=8.8^{+2.3}_{-1.9}\,M_{\rm Jup}$. Combining the orbital inclination of planet c with the photometric inclination of planet b gives $\Delta I=4.6^{+6.0}_{-3.3}\degr$. Our orbital period is consistent with the RV solution of \citet{Ranshaw2026}, but we infer a higher eccentricity and companion mass. Because the outer orbit is nearly edge-on, the inferred true mass is close to its RV minimum mass, $M_c\sin i_c=8.7^{+2.3}_{-1.9}\,M_{\rm Jup}$.

\subsubsection{KELT-6}\label{sec:kelt6}

KELT-6 is a slightly evolved, metal-poor late-F star ($M_\star\approx1.1\,M_\odot$, $T_{\rm eff}\approx6200$ K) hosting an inflated Saturn-mass planet, KELT-6~b ($P_b\approx7.85$ days, $e_b\approx0.03$,
$M_b\approx0.44\,M_{\rm Jup}$, $R_b\approx1.2\,R_{\rm Jup}$), discovered by \citet{Collins2014}. 
\cite{Damasso2015} reported the RV detection
of a second planet, KELT-6~c,
with $P_c\approx1276$ days ($a_c\approx2.4$ au),
$M_c\sin i_c\approx3.7\,M_{\rm Jup}$, and
$e_c\approx0.21$. They also
measured a projected stellar obliquity of $\lambda_b =-36\pm11\degr$, indicating a prograde, moderately misaligned orbit, although the incomplete pre-transit RV coverage prevented them from conclusively ruling out an aligned configuration. The same study explored coplanar high-eccentricity migration as a possible evolutionary pathway, finding that the observed architecture could be reproduced if the inner planet initially had a more eccentric orbit and a mutual inclination of $\approx10$--$20\degr$ relative to the outer companion. Knowledge of KELT-6~c's
orbital inclination would be helpful for evaluating
this proposed scenario.

We adopted a model containing both planets in the RV component and only KELT-6~c in the astrometric component, without an additional RV trend or astrometric acceleration. The astrometric and RV data along with the best model are shown in Figure~\ref{fig:summary-KELT-6}. We obtained $P_c=1293^{+48}_{-44}\,\mathrm{d}$, $e_c=0.201^{+0.029}_{-0.026}$, $i_c=90.4^{+15.6}_{-15.7}\degr$, and $M_c=3.96^{+0.28}_{-0.23}\,M_{\rm Jup}$. The period, eccentricity, and inferred minimum mass, $M_c\sin i_c=3.84^{+0.21}_{-0.19}\,M_{\rm Jup}$, are consistent with the RV solution of \citet{Damasso2015}. Combining the outer orbital inclination with the photometric inclination of KELT-6~b gives $\Delta I=8.3^{+10.4}_{-6.7}\degr$. These measurements are compatible with nearly coplanar orbits and the coplanar high-eccentricity migration scenario discussed by \citet{Damasso2015}.

\subsubsection{WASP-8}\label{sec:wasp8}

WASP-8 is a nearby late-G star hosting a HJ, WASP-8~b, with
$P_b\approx8.16$ days, $M_b\approx2.2\,M_{\rm Jup}$,
and $e_b\approx0.31$ \citep{Queloz2010}.
The discovery observations also revealed that the planet follows a retrograde orbit relative to the stellar rotation, with an initially measured projected stellar obliquity of $\lambda_b =-123.3^{+3.4}_{-4.4}\degr$, later
refined to $\lambda_b =-143.0^{+1.6}_{-1.5}\degr$ \citep{Bourrier2017}.
The system also hosts a wide M-dwarf companion, WASP-8 B, at a projected separation of $\approx440$ au \citep{Queloz2010}.
Long-term RV monitoring revealed an additional massive companion, WASP-8~c \citep{Knutson2014}.
\citet{Xiao2026} combined Hipparcos--Gaia astrometry with RVs to infer $P_c\approx9600$ days,
$M_c\approx26\,M_{\rm Jup}$, and 
$i_c=93^{+23}_{-21}\degr$,
corresponding to a minimum mutual inclination
consistent with zero. \citet{Parc2026} presented an updated RV analysis based on CORALIE observations spanning more than two complete orbits of WASP-8~c, obtaining a shorter and more precisely constrained orbital period ($P_c\approx3055$ days), as well as $e_c\approx0.15$ and $M_c\sin i_c\approx8.3\,M_{\rm Jup}$. Given the
large discrepancy between the two orbital solutions,
revisiting this system with Gaia epoch astrometry is
especially interesting.

Figure~\ref{fig:summary-WASP-8} shows the RV and astrometric data for WASP-8, along with the best-fit model. We adopted a model containing both planets in the RV component and only WASP-8~c in the astrometric component, without an additional RV trend or astrometric acceleration. We obtained $P_c=3059^{+10}_{-9}\,\mathrm{d}$, $e_c=0.140\pm0.010$, $i_c=98.8^{+3.8}_{-4.1}\degr$, and $M_c=7.93\pm0.30\,M_{\rm Jup}$. Combining the orbital inclinations of planets b and c gives $\Delta I=7.3^{+3.8}_{-4.1}\degr$. The period and eccentricity agree with the updated solution of \citet{Parc2026}, and the nearly edge-on orientation implies only a small correction to the RV minimum mass. Our solution therefore places WASP-8~c in the planetary-mass regime, substantially below the approximately $26\,M_{\rm Jup}$ inferred by \citet{Xiao2026} for their longer-period orbit. The inclination remains compatible with their measurement, with an uncertainty smaller by approximately a factor of five. WASP-8 thus combines a large projected stellar obliquity with a small minimum mutual inclination between its planetary orbits.

\subsubsection{WASP-22}\label{sec:wasp22}

WASP-22 is a solar-type star ($T_{\rm eff}\approx6000$ K) hosting a transiting HJ, WASP-22 b,
with $P_b\approx3.53$ days and $M_b\approx0.56\,M_{\rm Jup}$
\citep{Maxted2010}. Observations of the RM effect
revealed a projected stellar obliquity of $\lambda_b =22\pm16\degr$ \citep{Anderson2011}.
Following up on an initial detection of a long-term RV trend, \citet{Parc2026} presented a more extensive set of
RVs that confirmed the presence of an outer companion,
WASP-22~c, with
$P_c\approx2540$ days ($a_c\approx3.8$ au),
$e_c\approx0.46$, and
$M_c\sin i_c\approx4.9\,M_{\rm Jup}$.
The inclination of WASP-22 c remained unknown, leaving the relative orientation of the two planetary orbits unconstrained.

Figure~\ref{fig:summary-WASP-22} shows the RV and astrometric data for WASP-22, along with the best-fit model. We adopted a model containing both planets in the RV component and only WASP-22~c in the astrometric component, without an additional RV trend or astrometric acceleration. We obtained $P_c=2553^{+27}_{-29}\,\mathrm{d}$, $e_c=0.484\pm0.023$, $i_c=97.3^{+19.3}_{-21.7}\degr$, and $M_c=5.06^{+0.54}_{-0.28}\,M_{\rm Jup}$. The period, eccentricity, and inferred minimum mass, $M_c\sin i_c=4.83\pm0.19\,M_{\rm Jup}$, are consistent with the solution of \citet{Parc2026}. The astrometric constraint places the companion near an edge-on orientation, although its inclination remains relatively uncertain. Combining this measurement with the photometric inclination of WASP-22~b gives $\Delta I=13.7^{+14.4}_{-10.5}\degr$.

\subsubsection{WASP-34}\label{sec:wasp34}

WASP-34 is a solar-type star hosting a transiting HJ on a nearly grazing orbit, WASP-34 b,
with $P_b\approx4.32$ days, $M_b\approx0.59\,M_{\rm Jup}$, and $R_b\approx1.2\,R_{\rm Jup}$
\citep{Smalley2011}.
The planet was initially reported to have $e_b\approx0.04$
although a subsequent analysis combining Spitzer secondary eclipses with photometric and RV observations found its eccentricity to be consistent with zero \citep{Challener2022}. The discovery RVs also revealed a long-term acceleration, indicating the presence of an additional massive companion.
\citet{Parc2026} were able to confirm the
presence of this companion, WASP-34~c, with
$P_c\approx2040$ days ($a_c\approx3.1$ au), 
$e_c\approx0.2$, and $M_c\sin i_c\approx5\,M_{\rm Jup}$. Their analysis also revealed marginal evidence for an additional long-period signal, 
which could be modeled either as a quadratic RV trend or as a second outer companion, WASP-34~d ($P_d\approx3100$ days, $M_d\sin i_d\approx1.2\,M_{\rm Jup}$). In the two-companion scenario, the orbital periods lie close to a 3:2 commensurability.

Figure~\ref{fig:summary-WASP-34} shows the RV and astrometric data for WASP-34, along with the best-fit model. We adopt a model with planets b and c, a quadratic RV trend, and astrometric motion from c. We recover $P_c=2033.4^{+4.7}_{-4.6}\,\mathrm{d}$, consistent with \citet{Parc2026}, and obtain $i_c=125.9^{+3.4}_{-3.7}\degr$ and $M_c=6.09^{+0.40}_{-0.38}\,M_{\rm Jup}$. The resulting $\Delta I=31.1^{+3.4}_{-3.8}\degr$ demonstrates that the two orbital planes are misaligned. Including the candidate planet d while retaining the quadratic trend changes $i_c$ and $\Delta I$ by less than $1\degr$ and $M_c$ by approximately $0.1\,M_{\rm Jup}$.
Adding planet d to the quadratic-trend model is not
favored by the data, and replacing the quadratic trend
with the candidate's Keplerian signal is strongly
disfavored.

\subsubsection{WASP-53}\label{sec:wasp53}

WASP-53 is a K-type dwarf ($M_\star\approx0.84\,M_\odot$) hosting a transiting HJ, WASP-53 b,
with $P_b\approx3.31$ days and
$M_b\approx2.1\,M_{\rm Jup}$ \citep{Triaud2017}.
The inner planet follows a nearly circular orbit with
$\lambda_b=-4\pm12\degr$, consistent with alignment with 
the star's equatorial plane. The discovery observations also revealed a massive outer companion, WASP-53~c, with
$e_c\approx0.84$ and a minimum mass placing it in the brown-dwarf regime. 
With an extended RV dataset spanning nearly two
complete orbits, \citet{Parc2026} refined the orbital parameters:
$P_c\approx3084$ days ($a_c\approx3.9$ au),  $e_c\approx0.84$, and $M_c\sin i_c\approx16.7\,M_{\rm Jup}$. The periastron distance is only $\approx0.6$ au,
making the system an interesting case study
of dynamical interactions between HJs and massive outer companions. Combining Hipparcos--Gaia astrometry with RVs, \citet{Xiao2026} measured an orbital inclination of $i_c=90^{+31}_{-29}\degr$ and a mass of $M_c \approx18\,M_{\rm Jup}$. Their inferred minimum mutual inclination is consistent with zero, although the 
inclination posterior is relatively broad.

Figure~\ref{fig:summary-WASP-53} shows the RV and astrometric data for WASP-53, along with the best-fit model. We adopt a model with two Keplerian signals in the RVs and the astrometric orbit of WASP-53~c, without an additional RV trend or astrometric acceleration. Models with an RV trend improve the log evidence by less than 0.7, so we retain the simpler model. We obtain $P_c=3086.9^{+4.1}_{-4.2}\,\mathrm{d}$, $e_c=0.8345^{+0.0050}_{-0.0044}$, $i_c=94.4^{+4.2}_{-4.5}\degr$, and $M_c=16.6^{+1.3}_{-1.4}\,M_{\rm Jup}$. The period and eccentricity agree with the updated RV solution of \citet{Parc2026}, while the nearly edge-on orientation implies a true mass close to their reported minimum mass. Our inclination and mass are also consistent with the Hipparcos--Gaia solution of \citet{Xiao2026}, with a substantially tighter inclination constraint. Combining the inclinations of planets b and c gives $\Delta I=2.3^{+3.4}_{-1.6}\degr$. The system is therefore compatible with coplanar planetary orbits despite the outer companion's high eccentricity.

\subsubsection{WASP-67}\label{sec:wasp67}

WASP-67 is a late-G dwarf ($M_\star\approx0.87\,M_\odot$) hosting a low-mass HJ, WASP-67~b, ($P_b\approx4.61$ days, $M_b\approx0.42\,M_{\rm Jup}$), discovered by \citet{Hellier2012}.
The planet undergoes grazing transits \citep{Mancini2014}, resulting
in larger-than-usual uncertainties in its physical properties and orbital inclination. Although the discovery RVs showed no evidence for an additional companion, \citet{Parc2026} identified a second planet, WASP-67~c, with $P_c\approx2244$ days ($a_c\approx3.2$ au),
$e_c\approx0.13$, and $M_c\sin i_c\approx2.9\,M_{\rm Jup}$.

Figure~\ref{fig:summary-WASP-67} shows the RV and astrometric data for WASP-67, along with the best-fit model. We adopt a model with two Keplerian signals in the RVs and the astrometric orbit of WASP-67~c, without an additional RV trend or astrometric acceleration. This model has the highest evidence among the configurations considered. We obtain $P_c=2259^{+45}_{-47}\,\mathrm{d}$, $e_c=0.144^{+0.067}_{-0.063}$, $i_c=58.1^{+13.2}_{-9.9}\degr$, and $M_c=3.50^{+0.44}_{-0.41}\,M_{\rm Jup}$. Our period, eccentricity, and minimum mass, $M_c\sin i_c=2.94^{+0.30}_{-0.28}\,M_{\rm Jup}$, agree with the RV solution of \citet{Parc2026}. Combining the outer orbit's inclination with the photometric constraint on WASP-67~b gives $\Delta I=27.8^{+9.8}_{-13.2}\degr$, favoring a tilted orbital configuration.

\subsubsection{WASP-68}\label{sec:wasp68}

WASP-68 is a slightly evolved G-type star 
with $M_\star\approx1.24\,M_\odot$ and $R_\star\approx1.7\,R_\odot$.
It is transited by a HJ, WASP-68 b,
with $P_b\approx5.08$ days and
$M_b\approx0.95\,M_{\rm Jup}$
\citep{Delrez2014}.
Following up on an indication of a long-term RV trend,
\citet{Parc2026} obtained additional data that confirmed
the presence of a massive outer companion, WASP-68 c,
with $P_c\approx6210$ days ($a_c\approx7.1$ au), 
$e_c\approx0.80$, and $M_c\sin i_c\approx15.4\,M_{\rm Jup}$, placing it in the brown-dwarf regime. Its eccentric orbit brings the companion to within $\approx1.4$ au of the host star at periastron, raising the possibility of significant secular interactions with the inner HJ.

Figure~\ref{fig:summary-WASP-68} shows the RV and astrometric data for WASP-68, along with the best-fit model. We adopt a model with two Keplerian signals in the RVs and the astrometric orbit of WASP-68~c, without an additional RV trend or astrometric acceleration. This model has the highest evidence, although a model with a linear RV trend remains a plausible alternative, with $\Delta\log Z=1.20$. For the adopted model, we obtain $P_c=6293^{+226}_{-210}\,\mathrm{d}$, $e_c=0.807\pm0.013$, $i_c=58.7^{+4.3}_{-3.5}\degr$, and $M_c=18.05\pm0.78\,M_{\rm Jup}$. The period, eccentricity, and minimum mass, $M_c\sin i_c=15.43\pm0.30\,M_{\rm Jup}$, are consistent with the RV solution of \citet{Parc2026}, while the astrometric inclination establishes a true mass in the brown-dwarf regime. The Gaia-only DR4 solution gives a compatible inclination \citep{GaiaDR4Exoplanets}. Combining the inclinations of planets b and c gives $\Delta I=29.4^{+3.5}_{-4.5}\degr$, implying a substantial misalignment between their orbital planes. The combination of a large minimum mutual inclination and a highly eccentric outer orbit provides evidence for a dynamically excited architecture, although these measurements alone do not identify the mechanism responsible for producing it.

\subsubsection{WASP-81}\label{sec:wasp81}

WASP-81 is an F9-type star hosting a HJ, WASP-81 b ($P_b\approx2.72$ days, $M_b\approx0.73\,M_{\rm Jup}$, $R_b\approx1.43\,R_{\rm Jup}$), discovered by \citet{Triaud2017}. The inner planet follows a nearly circular orbit, and attempts to detect the RM
effect have been unsuccessful, leaving the star's projected obliquity
unconstrained.
The discovery RVs revealed a massive outer companion, WASP-81~c, with $P_c\approx1297$ days, $e_c\approx0.56$, and $M_c\sin i_c\approx57\,M_{\rm Jup}$, placing it firmly in the brown-dwarf regime
\citep[see also][]{Parc2026}.
Combining Hipparcos--Gaia astrometry with RVs, \citet{Xiao2026} measured 
$i_c=54^{+21}_{-14}\degr$ and 
$M_c \approx64\,M_{\rm Jup}$, corresponding to a minimum mutual inclination of $\Delta I=36^{+14}_{-21}\degr$.

Figure~\ref{fig:summary-WASP-81} shows the RV and astrometric data for WASP-81, along with the best-fit model. We adopt a model with two Keplerian signals in the RVs and the astrometric orbit of WASP-81~c, without an additional RV trend or astrometric acceleration. We obtain $P_c=1297.2\pm5.4\,\mathrm{d}$, $e_c=0.5569^{+0.0036}_{-0.0038}$, $i_c=67.8\pm1.5\degr$, and $M_c=55.7^{+2.7}_{-2.9}\,M_{\rm Jup}$. The period and eccentricity agree with the RV solutions of \citet{Triaud2017} and \citet{Parc2026}. Our inclination is consistent with the broader Hipparcos--Gaia constraint of \citet{Xiao2026}, while our inferred mass is lower than their reported value of approximately $64\,M_{\rm Jup}$ and remains firmly in the brown-dwarf regime. Combining the inclinations of planets b and c yields $\Delta I=20.8^{+1.7}_{-1.8}\degr$, establishing a significant misalignment. This minimum mutual inclination is consistent with the earlier astrometric estimate but is now much more precisely constrained.

\subsubsection{WASP-99}\label{sec:wasp99}

WASP-99 is a bright, slightly evolved F8 star ($M_\star\approx1.5\,M_\odot$, $R_\star\approx1.8\,R_\odot$) hosting a relatively massive HJ, WASP-99~b ($P_b\approx5.75$ days, $e_b \lesssim 0.02$, $M_b\approx2.8\,M_{\rm Jup}$), discovered by \citet{Hellier2014}. 
Through long-term RV monitoring, \citet{Parc2026} detected a massive outer companion, WASP-99~c, with $P_c\approx5795$ days ($a_c\approx7.3$ au), $e_c\approx0.20$, and $M_c\sin i_c\approx21.4\,M_{\rm Jup}$. Because the RV observations did not cover a complete orbit, the 
inferred orbital parameters had asymmetric posterior distributions.

Figure~\ref{fig:summary-WASP-99} shows the RV and astrometric data for WASP-99, along with the best-fit model. We adopt a model with two Keplerian signals in the RVs and the astrometric orbit of WASP-99~c, without an additional RV trend or astrometric acceleration. This model has the highest evidence, although a model with a linear RV trend remains a plausible alternative, with $\Delta\log Z=1.27$. We obtain $P_c=5798^{+126}_{-104}\,\mathrm{d}$, $e_c=0.2023^{+0.0098}_{-0.0094}$, $i_c=92.7^{+3.4}_{-3.6}\degr$, and $M_c=21.5\pm1.0\,M_{\rm Jup}$. The period and eccentricity agree with the RV solution of \citet{Parc2026}, with the period posterior retaining a modest asymmetry. The nearly edge-on orientation implies a true mass close to the previously reported minimum mass, confirming the companion's brown-dwarf mass. Combining the inclinations of planets b and c yields $\Delta I=2.0^{+2.9}_{-1.5}\degr$.

\subsubsection{WASP-132}\label{sec:wasp132}

WASP-132 is a K4 dwarf with $M_\star\approx0.79\,M_\odot$
that hosts a HJ, WASP-132~b, with $P_b\approx7.13$ days
and $M_b\approx0.43\,M_{\rm Jup}$. The
planet was discovered by \citet{Hellier2017}.
TESS observations later revealed an inner transiting
planet, WASP-132 c, with $P_c\approx1.01$ days
and $R_c\approx1.84\,R_\oplus$ \citep{Hord2022}. \citet{Grieves2025} found the smaller planet's
mass to be $M_c\approx6.3\,M_\oplus$
and discovered an outer giant companion, WASP-132~d, through long-term RV monitoring.
\citet{Parc2026} obtained tighter constraints
on the outer body's orbital parameters, 
obtaining $P_d\approx1741$ days ($a_d\approx2.7$ au), $e_d\approx0.17$, and $M_d\sin i_d\approx5.6\,M_{\rm Jup}$. They also found evidence for a long-term RV acceleration of $\approx20\,{\rm m\,s^{-1}\,yr^{-1}}$, possibly
from an additional companion on a wider orbit. The coexistence of a HJ and an interior planet is uncommon \citep[e.g.,][]{Steffen2012,Sha2026}.
It suggests that the HJ did not form
via high-eccentricity migration, which would likely
have destabilized the inner planet \citep[e.g.,][]{Mustill2015,Becker2025}.

We jointly model the RV contributions of all three known planets and the astrometric orbit of WASP-132~d, including a quadratic RV trend but no additional astrometric acceleration. This model is favored over the corresponding linear-trend model by $\Delta\log Z=2.93$. The astrometric and RV data for WASP-132 are shown in Figure~\ref{fig:summary-WASP-132}. We obtain $P_d=1755\pm20\,\mathrm{d}$, $e_d=0.068\pm0.038$, $i_d=93.1^{+5.2}_{-5.4}\degr$, and $M_d=5.08^{+0.29}_{-0.28}\,M_{\rm Jup}$. The period is consistent with the RV determinations of \citet{Grieves2025} and \citet{Parc2026}, while our minimum mass, $M_d\sin i_d=5.05^{+0.30}_{-0.28}\,M_{\rm Jup}$, agrees with both studies. Our eccentricity is consistent with the relatively broad constraint of \citet{Grieves2025}, but lower than the median reported by \citet{Parc2026}. Adopting a linear rather than quadratic
trend yields consistent estimates of the
planet d's inclination and mass, indicating that the geometric inference is robust to this choice of trend model. Our orbital parameters and companion mass are also consistent with the Gaia-only DR4 solution reported by \citet{GaiaDR4Exoplanets}, with substantially tighter constraints on the period and eccentricity. Using the adopted photometric inclination constraints, we obtain minimum mutual inclinations of $\Delta I_{bd}=3.7^{+4.3}_{-2.9}\degr$ relative to the HJ and $\Delta I_{cd}=2.7^{+3.2}_{-1.9}\degr$ relative to the inner super-Earth.

\section{The Mutual Inclination Distribution}\label{sec:distribution}

Although the mutual inclination cannot be
determined uniquely for any single system,
the ensemble of orbital inclination measurements
can provide statistical constraints on the
distribution of mutual inclinations.
If the orbits of HJs and their outer companions tend
to be coplanar, then the outer companions of transiting HJs should also tend to have nearly edge-on orbits.
In contrast, if the orientations of the two orbits are
uncorrelated, the viewing inclinations of the outer companions
should follow an isotropic distribution.

We assumed the mutual inclinations $I$
follow a von Mises-Fisher distribution,
\begin{equation}
    p(I|\kappa) = \frac{\kappa}{2\sinh\kappa}
    \exp(\kappa\cos I)\sin I,
\end{equation}
where $\kappa$ is the concentration parameter.
In the limit $\kappa \to \infty$, this distribution approaches a Rayleigh distribution with scale parameter $\sigma=\kappa^{-1/2}$,
and in the limit $\kappa \to 0$, the
model approaches an isotropic distribution.

Transit photometry constrains the angle
between the HJ's orbital angular momentum vector and the line of
sight, but does not determine the longitude of the ascending node
and cannot distinguish between $i_{\rm HJ}$ and $\pi - i_{\rm HJ}$.
Consequently, our
measurements cannot distinguish a population
of preferentially aligned systems
from a population of preferentially anti-aligned systems.
We therefore focused on the angle between the two
orbital planes, $\bar{I} \equiv \min(I,\pi-I)$,
for which the probability density is
\begin{equation}
\begin{aligned}
p(\bar{I}\mid\kappa)
&= \frac{\kappa}{\sinh\kappa}\sin \bar{I}
\cosh(\kappa\cos \bar{I}).
\end{aligned}
\label{eq:population_planes}
\end{equation}

To infer the concentration parameter $\kappa$,
we first calculated the
probability density of the observable orbital
inclinations for a given value of $\kappa$.
To do so, we first needed
to calculate the distribution of the observable orbital inclinations
predicted by the population model
for a given value of $\kappa$.
The relevant geometric relation is
\begin{equation}
    \cos \bar{I} = \left| xy + \sqrt{(1-x^2)(1-y^2)}\cos\Delta\Omega \right|,
\end{equation}
where $x=\cos i_{\rm out}$,
$y=\cos i_{\rm HJ}$, and
$\Delta\Omega$ is the difference between the longitudes
of the ascending nodes.
Assuming axial symmetry of the distribution
of the outer orbital angular momentum vector about the
HJ's orbital axis,
marginalizing over the unknown nodal angle,
and accounting for the $y\leftrightarrow -y$
ambiguity inherent to transiting planets, we obtained
\begin{equation}
p(x | y, \kappa) = \frac{\kappa\cosh (\kappa x y)}
{2\sinh \kappa} I_0\left(\kappa\sqrt{(1-x^2)(1-y^2)}\right).
\end{equation}
Here, $I_0$ is the zeroth-order modified Bessel function of the first kind,
which emerges from integrating the von Mises-Fisher density
over the unknown nodal angle; the hyperbolic cosine
comes from averaging over the two possible values of $i_{\rm HJ}$.
As expected, this expression reduces to a uniform
distribution of $x$ in the isotropic limit, and becomes
concentrated near $x=\pm y$ in the limit of large $\kappa$.

We adapted the hierarchical Bayesian technique of
\cite{MortonWinn2014} to infer $\kappa$ from the
posterior samples obtained from the individual
orbit fits. In effect, we replaced the isotropic prior on the outer
companion's orbital inclination that was used in each individual
fit with the inclination distribution predicted by the
population model. 
We performed this replacement
by reweighting the posterior samples, obviating the need
to repeat the orbital fits for each trial
value of $\kappa$, 
Each system contributes a factor to the
population likelihood:
\begin{equation}
  {\mathcal L}_j(\kappa) \propto
  \sum_{n=1}^{N_j} w_{jn}
  \frac{p(x_{jn}|y_{jn},\kappa)}{p_0(x_{jn})},
\end{equation}
where $N_j$ is the number of posterior samples for
system $j$, $w_{jn}$ are the normalized posterior
weights, and $p_0(x)=\frac{1}{2}$ is the isotropic
prior that was adopted in the individual fits.

\begin{figure*}[t!]
    \centering
    \includegraphics[width=\linewidth]{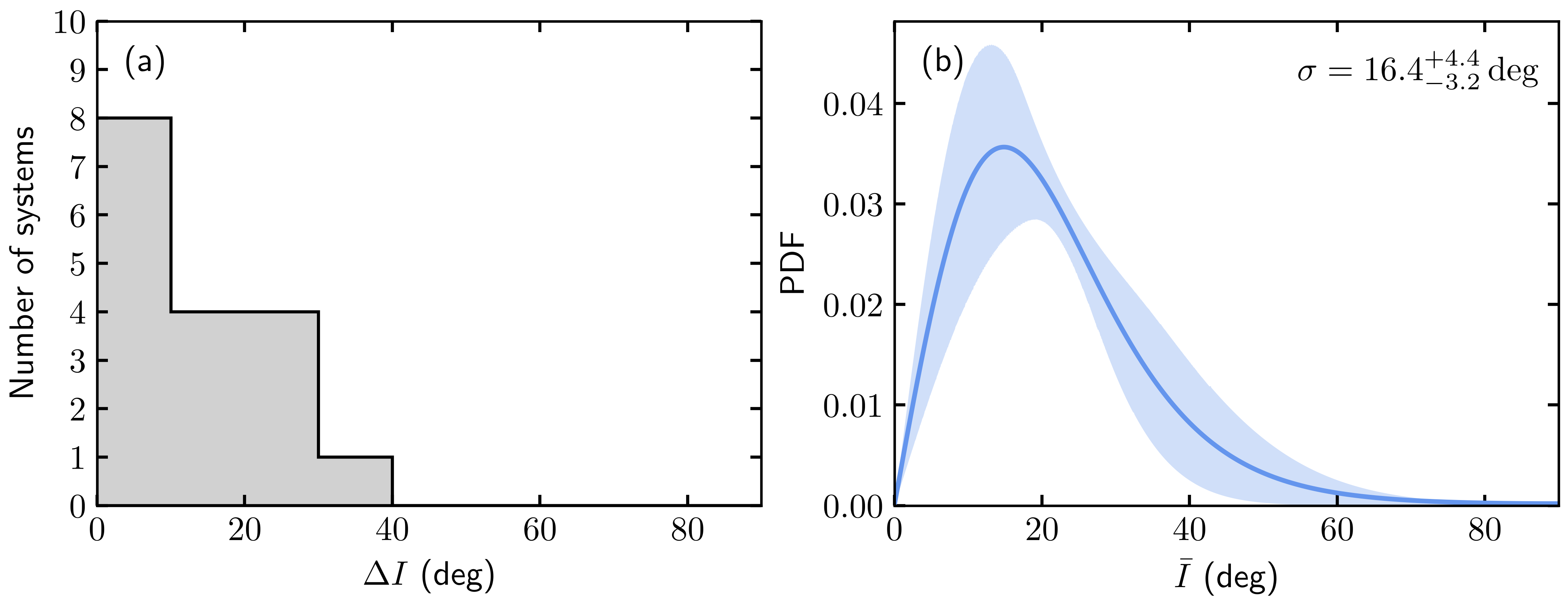}
    \caption{(a) Histogram of the median minimum mutual inclinations for the 17 systems. (b) Distribution of the angle $\bar{I}$ between the orbital planes of HJs and their outer companions. The curve shows the posterior mean probability density, and the shaded region shows the pointwise 68\% credible band. }
    \label{fig:PDF}
\end{figure*}

The posterior probability density for $\kappa$ is 
\begin{equation}
p(\kappa | D) \propto p(\kappa) \prod_{j=1}^{17}
{\mathcal L}_j(\kappa),
\end{equation}
where $D$ represents the data for all 17 systems.
We adopted a prior uniform in $\log\kappa$ over 
the interval
$0.1\leq\kappa\leq10^4$.
We also considered exact isotropy ($\kappa=0$)
as a separate model.

Finally, we obtained the inferred distribution of angles
between the orbital planes by marginalizing over the
posterior distribution of $\kappa$:
\begin{equation}
p(\bar{I} | D) = \int p(\bar{I}|\kappa) p(\kappa|D) d\kappa.
\end{equation}
To characterize the uncertainty in the shape of the distribution, we also computed the central 68\% credible interval of $p(\bar{I} | \kappa)$
at each value of $\bar{I}$, based on the posterior distribution of
$\kappa$. The results are shown in Figure~\ref{fig:PDF}.

For the 17 HJ systems included in this analysis, we obtained
$\kappa=12.3^{+6.7}_{-4.6}$, which corresponds to a
Rayleigh scale of $\sigma=16.4^{+4.4}_{-3.2}\degr$.
The inferred distribution of $\bar I$ has
a median of $19.3^{+5.2}_{-3.8}\degr$,
with $47.7^{+15.4}_{-15.9}\%$ of the HJ systems having
$\bar I>20\degr$.
The difference in log evidence relative to isotropy is
$\Delta\log Z\approx5.61$, providing
evidence for preferentially aligned orbits in our sample.
Although the von Mises--Fisher model is favored over isotropy,
the width of the distribution remains uncertain.

We assessed the influence of individual systems by repeating
the analysis after removing each system in turn.
The posterior median of $\kappa$ ranges from
11.1 to 18.0, with the smallest and largest values
obtained after removing WASP-99 and WASP-34, respectively.
The evidence in favor of the von Mises--Fisher
model over isotropy is insensitive to reasonable
changes in the prior bounds:
we obtain $\Delta\log Z\approx5.43$--$5.84$
when using alternative prior bounds of
$0.01\leq\kappa\leq10^4$, $0.1\leq\kappa\leq10^3$,
and $1\leq\kappa\leq10^4$.
We also repeated the analysis after averaging over the orbital
models considered for each system, weighted by their posterior
probabilities. This gave $\kappa=12.0^{+6.7}_{-4.6}$,
consistent with the result obtained using the adopted models.

\section{Discussion}\label{sec:discussion}

\subsection{On the origins of hot Jupiters}\label{sec:origins}

Until now, little has been known about the relative orientations of the orbits of HJs and their outer companions, a key discriminant among the proposed formation pathways. We find that the orbital planes are neither randomly oriented nor strictly coplanar. The inferred dispersion, $\sigma=16.4^{+4.4}_{-3.2}\degr$, implies that $47.7^{+15.4}_{-15.9}\%$ of the systems have orbital planes separated by more than $20\degr$, but only $5.7^{+11.1}_{-4.5}\%$ by more than $40\degr$. Four systems (WASP-34, WASP-67, WASP-68, and WASP-81) provide evidence
for mutually inclined orbits, but none of the systems
has a posterior-median $\Delta I$ exceeding
$40\degr$. Below, we compare our population-level results
with the predictions of various migration scenarios,
without attempting to reconstruct the dynamical histories
of individual systems.

\subsubsection{Disk migration and in situ formation}

If a HJ formed near its present locations or migrated through a nearly flat protoplanetary disk, the system should be coplanar 
to within a few degrees in the absence of subsequent dynamical
excitation.
However, a population with $\sigma\lesssim5\degr$ is strongly disfavored by the data.
The best candidates for 
a quiescent dynamical history are systems
with low values of both
$e_{\rm out}$
and $\Delta I$.
Six systems have $e_{\rm out}<0.25$ and $\Delta I\lesssim12\degr$ (HATS-59, HD~118203, KELT-6, WASP-8, WASP-99, and WASP-132). WASP-132 is the clearest
candidate for a quiescent history, because the survival of the super-Earth interior to the HJ is difficult to reconcile with high-eccentricity migration \citep[e.g.,][]{Mustill2015,Becker2025}.

Disk-driven migration by itself would have difficulty
explaining the inclined systems, although
the outer companion's inclination
could have been excited afterward through planet-planet scattering.
The HJ is tightly coupled to its host star, making it resistant
to dynamical perturbations from giant planets at several au.
In this scenario, $\Delta I$ reflects
the inclination of the surviving outer planet relative to the initial plane of the system.
Scattering experiments predict that the survivors' inclinations relative to the initial plane are modest: for the ten-planet ensembles of \citet{JuricTremaine2008}, the distribution corresponds to an equivalent Rayleigh width of $\sigma\approx10\degr$ for $\Delta I$,
rising to $\approx20\degr$ for their most closely spaced initial orbital separations.
Likewise, the three-planet experiments of \citet{Simbulan2017} give $\sigma\approx16\degr$. These values bracket our measurement. The same experiments produce a broad eccentricity distribution, with $\sigma_e\approx0.3$ \citep{JuricTremaine2008,Chatterjee2008}, similar to that of the companions in our sample. Thus, at face value, disk-driven migration followed by scattering among the outer planets may be compatible with the data, though further exploration tailored to the architectures of these systems is needed.

\begin{figure*}[t!]
    \centering
    \includegraphics[width=0.75\textwidth]{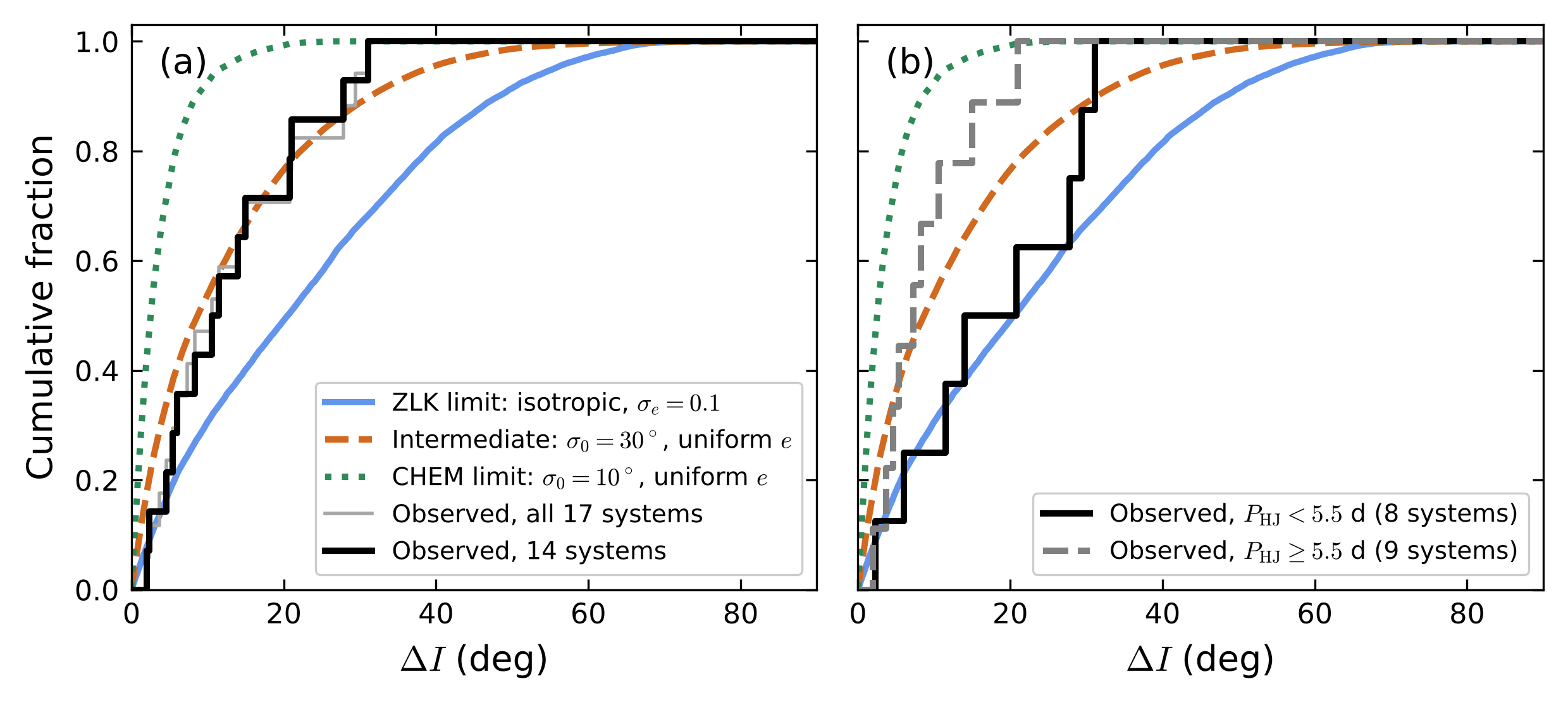}
    \caption{Cumulative distributions of $\Delta I$,
    based on posterior medians in our sample (black and gray)
    and predictions of secular migration scenarios (colored curves).
    (a) Black: the 14 HJ systems with only a single known companion;
    gray: all 17 systems.
    (b) All 17 systems, divided at $P_{\rm HJ}=5.5$~days into
    shorter-period (black; 8 systems) and longer-period
    (gray dashed; 9 systems) subsamples.
    Colored curves: simulations of \citet{Bhaskar2026} with initial
    mutual inclinations that are isotropic (blue; ZLK limit, with
    Rayleigh eccentricities, $\sigma_e=0.1$) or von Mises--Fisher
    distributed with $\sigma_0=30^\circ$ (orange; intermediate) and
    $\sigma_0=10^\circ$ (green; CHEM limit), both with uniform
    eccentricities. Curves are for transiting inner planets, using
    Equation~(\ref{eq:minimum_mutual_inclination}).}
    \label{fig:cdf}
\end{figure*}

\subsubsection{High-eccentricity migration}

The data disfavor the classical ZLK scenario, in which companions are posited to start on nearly circular orbits with random orientations \citep[hereafter the ZLK limit;][]{WuMurray2003}. In this limit, tidal dissipation arrests the oscillations at mutual inclinations near $40\degr$ and $140\degr$ \citep{FabryckyTremaine2007}.
For planetary companions, \citet{PetrovichTremaine2016} predicted $40\degr\pm13\degr$, starting from prograde orbits rather than the isotropic distribution of \citet{FabryckyTremaine2007}. Seen in projection, such a population would have a median $\Delta I$ of $20\degr$, with 30\% of the systems above $30\degr$, compared with a median of $10.6\degr$ and a single system above $30\degr$ in our sample. Eccentric companions add octupole-order forcing, which widens the range of initial inclinations that produce HJs but still yields mutual inclinations of several tens of degrees \citep[the eccentric Kozai--Lidov mechanism;][]{Naoz2011,Naoz2013,Teyssandier2013,Li2014,Naoz2016}. At the opposite extreme, coplanar high-eccentricity migration \citep[CHEM;][]{Petrovich2015} keeps the orbits aligned to within $\lesssim$$10\degr$ (hereafter the CHEM limit) and cannot account for the misaligned systems.

The ZLK and CHEM scenarios represent limiting cases
of a more general class of secular interactions,
as explained by \citet{Bhaskar2026}.
They simulated the secular and tidal evolution of two planets over a grid of initial eccentricities and mutual inclinations. We used their simulations to predict the distribution of $\Delta I$ for transiting HJs (Figure~\ref{fig:cdf}). We selected the systems in which the inner planet ends with $a<0.1$~au, weighted them according to an assumed distribution of initial conditions, and computed $\Delta I$ with Equation~(\ref{eq:minimum_mutual_inclination}) for random lines of sight along which the inner planet transits. The initial mutual inclinations were chosen to be either isotropic, or to
follow a von Mises--Fisher distribution with a given
value of $\sigma_0$. We also fitted a von Mises--Fisher distribution to the final mutual inclinations, for comparison with the observed $\sigma=16.4^{+4.4}_{-3.2}\degr$. Because the simulations include only two planets, we excluded WASP-8, WASP-68, and WASP-132 from the comparison.

We considered three cases. In the ZLK limit (isotropic orientations; Rayleigh-distributed eccentricities with $\sigma_e=0.1$), the final mutual inclinations have $\sigma\approx34\degr$ and half of the systems have $\Delta I>20\degr$, compared with 4 of the 14 observed; the median outer eccentricity is 0.12. In the CHEM limit ($\sigma_0=10\degr$; uniformly distributed eccentricities), $\sigma\approx6.5\degr$ and only 1\% of the systems have $\Delta I>20\degr$, which is difficult to reconcile with the well-measured misalignments of WASP-34 and WASP-81. An intermediate case ($\sigma_0=30\degr$; uniformly distributed eccentricities) gives $\sigma\approx20\degr$ and a median outer eccentricity of 0.30, consistent with the observed mutual inclinations and with the typical eccentricities of the companions, although the simulations do not reach the highest observed eccentricities ($e_{\rm out}\gtrsim0.65$). Secular migration driven by the observed companions is therefore viable if the progenitor systems
had a broad range of eccentricities and moderate mutual inclinations.
Such initial conditions resemble the outcome of planet--planet scattering, suggesting a two-step history in which an early instability excited the eccentricities and inclinations and secular interactions,
followed by secular interactions with the surviving
outer planet that drove the inward migration of the
HJ \citep[e.g.,][]{Nagasawa2008,BeaugeNesvorny2012}. 

\begin{figure*}[t!]
    \centering
    \includegraphics[width=\linewidth]{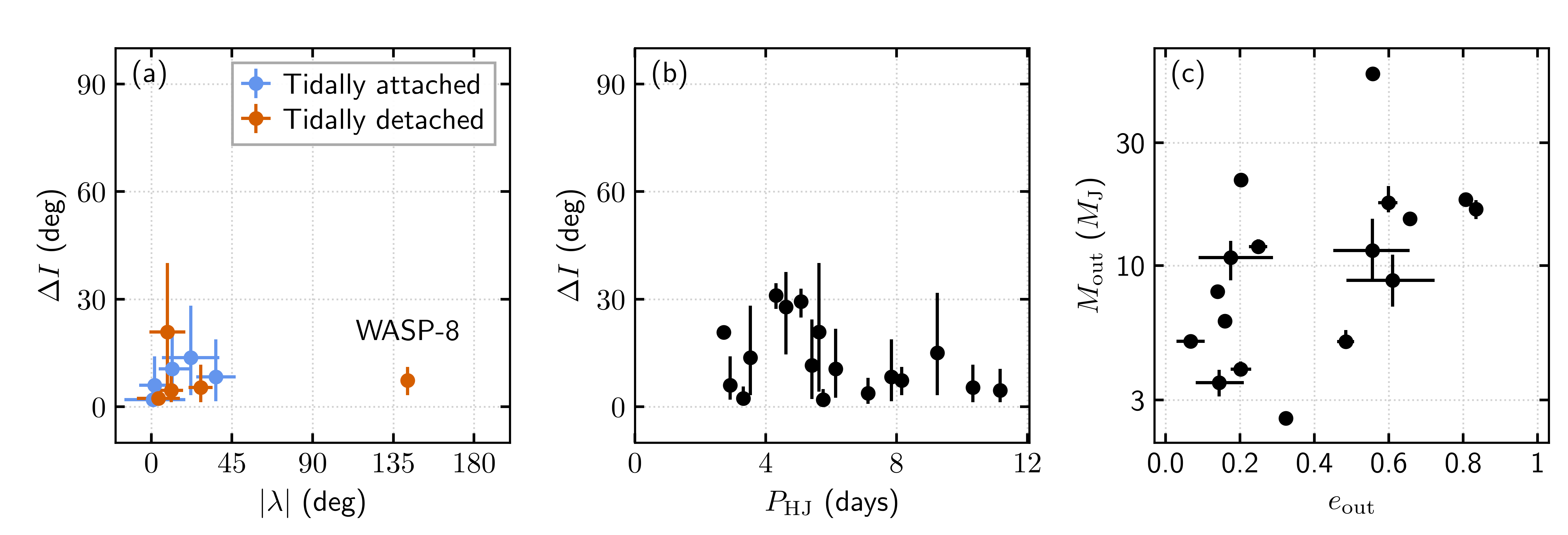}
    \caption{(a) Minimum mutual inclination as a function of the sky-projected stellar obliquity. Only the 10 systems with published obliquity measurements are shown. We classify systems with $T_{\rm eff}<6250\,\mathrm{K}$ and $a_{\rm HJ}/R_\star<11$ as tidally attached (blue), and the remaining systems as tidally detached (orange). (b) Minimum mutual inclination as a function of the orbital period of the HJ. (c) Mass of the outer companion as a function of its eccentricity.}
    \label{fig:deltaI}
\end{figure*}

\subsubsection{Trends with the hot Jupiter's orbital period}

The misaligned systems appear to be
concentrated at short orbital periods (Figure~\ref{fig:deltaI}).
The four HJs for which $\Delta I=0$ can be confidently
excluded all have $P_{\rm HJ}\lesssim5$ days, and a two-sample
Kolmogorov-Smirnov (KS) test comparing their orbital periods with those of
the other 13 systems gives $p=0.03$.
Dividing the sample near its median period, at $P_{\rm HJ}=5.5$ days
(Figure~\ref{fig:cdf}b), the median $\Delta I$ is $17\degr$ for the eight
shorter-period systems and $7\degr$ for the nine longer-period systems.
Fitting the two subsamples with our hierarchical model gives
$\sigma=27.1^{+35.9}_{-8.2}\degr$ for $P_{\rm HJ}<5.5$ days and
$\sigma=2.0^{+2.7}_{-1.1}\degr$ for $P_{\rm HJ}\geq5.5$ days, with separate
distributions favored over a common one ($\Delta\log Z=4.38$).
This preference is sensitive to the choice of dividing period, however:
for a division at 5 days, which moves two systems to the longer-period
subsample, the two fits overlap and separate distributions are no longer
favored ($\Delta\log Z=-0.25$). A two-sample KS test on the posterior
medians, which neglects measurement uncertainties, likewise does not
distinguish the two $\Delta I$ distributions ($p=0.14$). With only 17
systems, we regard the trend as suggestive.

The trend is in the direction predicted by secular migration: in the
simulations of \citet{Bhaskar2026}, shorter-period HJs form closer to the
ZLK limit and retain large mutual inclinations (Figure~\ref{fig:cdf}b), while longer-period HJs
form closer to the CHEM limit and remain nearly coplanar with their
companions. Consistent with this, the shorter-period subsample is
compatible with the ZLK limit (KS $p=0.33$) and incompatible with the CHEM
limit ($p<0.001$), whereas the longer-period subsample is in tension with
the ZLK limit ($p=0.02$); both are compatible with the intermediate case
($p=0.28$ and 0.68). For the initial conditions that reproduce the overall
distribution, the predicted width is $\approx$1.7 times larger for the
shortest-period third of the simulated HJs than for the longest-period
third, similar to the observed contrast. The comparison should
be regarded as a comparison of trends rather
than absolute orbital periods,
because the simulated periods (2--3 days) are shorter than those in our
sample and depend on the uncertain efficiency of tidal dissipation. In
contrast, if the HJs migrated through the disk and the companions were
tilted by later scattering, no dependence on $P_{\rm HJ}$ would be
expected. We find no clear trends of $\Delta I$ with other stellar or
planetary properties.

\subsubsection{Stellar companions and stellar obliquities}

Most of the ten systems with measured stellar obliquities have both small $|\lambda|$ and small $\Delta I$ (Figure~\ref{fig:deltaI}). WASP-8 stands out: its HJ has a retrograde orbit relative to the stellar rotation \citep[$\lambda=-143\degr$;][]{Bourrier2017}, but a small minimum mutual inclination relative to the outer companion, $\Delta I=7.3^{+3.8}_{-4.1}\degr$. 
One possibility is that the orbits 
are nearly anti-aligned, rather than being aligned; as noted
earlier, such configurations are indistinguishable by the data.
Another possibility is
that WASP-8's stellar companion tilted the protoplanetary disk relative to the stellar equator, allowing both planets to form in a common plane misaligned with the stellar spin \citep[e.g.,][]{Batygin2012,BatyginAdams2013,Lai2014,SpaldingBatygin2014,ZanazziLai2018}, as proposed for the coplanar and retrograde planets of K2-290 \citep{Hjorth2021}. Further dynamical investigation
of the WASP-8 system seems warranted.

\subsubsection{Summary}

Taken together, the measurements 
disfavor both an isotropic distribution of present-day orbital
orientations and a population in which all systems
have remained nearly coplanar.
They also disfavor 
the classical ZLK scenario with initially
circular and randomly oriented orbits.
The measured dispersion of $\approx16\degr$ can be
reproduced by companion-driven
high-eccentricity migration in systems with
initially eccentric and moderately inclined orbits.
Disk-driven migration followed by scattering among the outer planets
could also account for the observed dispersion.
The mutual inclinations alone do not distinguish between these histories. The tentative decline of $\Delta I$ with $P_{\rm HJ}$, if confirmed, would favor the former. It also remains possible that the sample is a mixture, with WASP-132 and perhaps other low-eccentricity, aligned systems having formed quiescently, and the short-period, misaligned systems having been delivered by their companions.

\subsection{Caveats and Future Work}\label{sec:caveats}

Our sample was restricted to HJs with known outer companions expected to produce detectable astrometric signals. The sample is therefore not necessarily representative of the entire population of HJs, nor of all HJs with outer companions. In particular, our selection procedure favors massive companions and may favor companions on orbits that are viewed nearly edge-on, owing both to the inclination dependence of the RV amplitude and to our use of the RV minimum mass in estimating the expected astrometric signal. This selection effect could lead to an overestimate of the degree of orbital coplanarity. 

An important next step would be to conduct an astrometric
search for outer companions to HJs, independent of previous
RV detections. Of particular interest are systems for which the available RV data show long-term trends but do not
yet constrain the companion's orbit. In other cases, Gaia may reveal companions whose RV signals are small owing to their nearly face-on orbital orientations. The latter systems would be especially valuable because the corresponding mutual inclinations would necessarily be large.

Another useful investigation would be to compare the architectures of giant-planet systems with and without HJs. If the inward migration of HJs is generally a consequence of strong dynamical interactions among planets, then their host systems might be expected to exhibit a greater degree of inclination or eccentricity excitation than other giant-planet systems. Alternatively, a high degree of coplanarity specifically among systems containing HJs could lend support to coplanar migration mechanisms. Establishing whether the architectures of HJ systems are unusual in this respect would help clarify the role of outer companions in the production of HJs.

Finally, the combination of Gaia astrometry and RV observations will allow for improved measurements of the occurrence rate of outer giant planets as a function of their true masses and orbital parameters. Combining such measurements with the mutual inclination distribution will provide more stringent constraints on the relative importance of the various proposed migration pathways than either type of measurement can provide in isolation.

\section*{Data and Code Availability}

A data package containing the scripts used for the various analyses, the datasets for each system, and Jupyter notebooks that reproduce the figures from this paper has been deposited on Zenodo. A copy of the code \texttt{romeo} is included.

\begin{acknowledgments}

We are grateful to the Gaia team for producing a dataset of remarkable scientific value.
We thank Jessica Ranshaw for kindly sharing the RVs of K2-232.
J.I.E.-R.\ acknowledges support from the Heising-Simons Foundation 51 Pegasi b Fellowship.
C.L.\ acknowledges support from a Natural Sciences and Engineering Research Council of Canada (NSERC) Postgraduate Scholarship.
J.N.W.\ acknowledges a grant associated with a NASA Keck observing program (JPL RSA 1731173).

This work has made use of data from the European Space Agency (ESA) mission Gaia (\url{https://www.cosmos.esa.int/gaia}), processed by the Gaia Data Processing and Analysis Consortium (DPAC, \url{https://www.cosmos.esa.int/web/gaia/dpac/consortium}). Funding for the DPAC has been provided by national institutions, in particular the institutions participating in the Gaia Multilateral Agreement.

This work was supported by a NASA-Keck PI Data Award, administered by the NASA Exoplanet Science Institute. Data presented herein were obtained at the W.\ M.\ Keck Observatory from telescope time allocated to the National Aeronautics and Space Administration through the agency's scientific partnership with the California Institute of Technology and the University of California. The Observatory was made possible by the generous financial support of the W.\ M.\ Keck Foundation. The authors wish to recognize and acknowledge the very significant cultural role and reverence that the summit of Maunakea has always had within the indigenous Hawaiian community. We are most fortunate to have the opportunity to conduct observations from this mountain.

This work is based on observations taken with the NEID instrument on the WIYN 3.5 m telescope at Kitt Peak National Observatory (Proposal ID 2026A-568415, 2026B-480753; PI Juan I.\ Espinoza-Retamal). We thank the NEID Queue Observers and WIYN Observing Associates for their skillful execution of our NEID observations. The authors are honored to be permitted to conduct astronomical research on I'oligam Du'ag (Kitt Peak), a mountain with particular significance to the Tohono O'odham. Kitt Peak is a facility of NSF's NOIRLab, managed by the Association of Universities for Research in Astronomy (AURA). The WIYN telescope is a joint facility of NOIRLab, Indiana University, the University of Wisconsin-Madison, Pennsylvania State University, Purdue University, and Princeton University. NEID was funded by the NASA-NSF Exoplanet Observational Research (NN-EXPLORE) partnership and built by Pennsylvania State University. The NEID archive is operated by the NASA Exoplanet Science Institute at the California Institute of Technology. NN-EXPLORE is managed by the Jet Propulsion Laboratory, California Institute of Technology under contract with NASA.

We are pleased to acknowledge that the work reported in this paper was substantially performed using Princeton Research Computing resources at Princeton University, which is a consortium of groups led by the Princeton Institute for Computational Science and Engineering (PICSciE) and the Office of Information Technology’s Research Computing.

The authors declare the use of generative AI during manuscript preparation. OpenAI's GPT-6 Astra and Anthropic's Claude Fable 5.2 were used under human supervision to assist with literature review, code development, data analysis, scientific writing, and proofreading. All AI-generated content was reviewed and verified by the authors, who take full responsibility for the scientific content and final manuscript.

\facilities{Gaia, AAT (UCLES, CYCLOPS), APF (Levy), ESO:3.6m (HARPS), Euler1.2m (CORALIE), FLWO:1.5m (TRES), HET (HPF, HRS), Keck:I (HIRES), Magellan:Clay (PFS), Max Planck:2.2m (FEROS), NOT (FIES), OHP:1.93m (ELODIE, SOPHIE), TNG (HARPS-N), VLT (ESPRESSO), WIYN (NEID), Exoplanet Archive.}

\software{\texttt{romeo} (this work),
\texttt{astropy} \citep{astropy,astropy2,astropy3}, 
\texttt{corner} \citep{Foreman-Mackey2016}, 
\texttt{dynesty} \citep{Speagle2020}, 
\texttt{gaiamock} \citep{El-Badry2024}, 
\texttt{matplotlib} \citep{Hunter2007}, 
\texttt{numba} \citep{Lam2015}, 
\texttt{numpy} \citep{VanDerWalt2011}, 
\texttt{pandas} \citep{McKinney2010}, 
\texttt{scipy} \citep{Virtanen2020}.}

\end{acknowledgments}

\bibliography{sample702}{}

\begin{thebibliography}{}
\expandafter\ifx\csname natexlab\endcsname\relax\def\natexlab#1{#1}\fi
\providecommand{\url}[1]{\href{#1}{#1}}
\providecommand{\dodoi}[1]{doi:~\href{http://doi.org/#1}{\nolinkurl{#1}}}
\providecommand{\doeprint}[1]{\href{http://ascl.net/#1}{\nolinkurl{http://ascl.net/#1}}}
\providecommand{\doarXiv}[1]{\href{https://arxiv.org/abs/#1}{\nolinkurl{https://arxiv.org/abs/#1}}}

\bibitem[{S. {Albrecht} {et~al.}(2012){Albrecht}, {Winn}, {Johnson}, {Howard}, {Marcy}, {Butler}, {Arriagada}, {Crane}, {Shectman}, {Thompson}, {Hirano}, {Bakos}, \& {Hartman}}]{Albrecht2012}
{Albrecht}, S., {Winn}, J.~N., {Johnson}, J.~A., {et~al.} 2012, \bibinfo{title}{{Obliquities of Hot Jupiter Host Stars: Evidence for Tidal Interactions and Primordial Misalignments},} \apj, 757, 18, \dodoi{10.1088/0004-637X/757/1/18}

\bibitem[{S.~H. {Albrecht} {et~al.}(2022){Albrecht}, {Dawson}, \& {Winn}}]{Albrecht2022}
{Albrecht}, S.~H., {Dawson}, R.~I., \& {Winn}, J.~N. 2022, \bibinfo{title}{{Stellar Obliquities in Exoplanetary Systems},} \pasp, 134, 082001, \dodoi{10.1088/1538-3873/ac6c09}

\bibitem[{Q. {An} {et~al.}(2025){An}, {Lu}, {Brandt}, {Brandt}, \& {Li}}]{An2025}
{An}, Q., {Lu}, T., {Brandt}, G.~M., {Brandt}, T.~D., \& {Li}, G. 2025, \bibinfo{title}{{Significant Mutual Inclinations Between the Stellar Spin and the Orbits of Both Planets in the HAT-P-11 System},} \aj, 169, 22, \dodoi{10.3847/1538-3881/ad90b4}

\bibitem[{D.~R. {Anderson} {et~al.}(2011){Anderson}, {Collier Cameron}, {Gillon}, {Hellier}, {Jehin}, {Lendl}, {Queloz}, {Smalley}, {Triaud}, \& {Vanhuysse}}]{Anderson2011}
{Anderson}, D.~R., {Collier Cameron}, A., {Gillon}, M., {et~al.} 2011, \bibinfo{title}{{Spin-orbit measurements and refined parameters for the exoplanet systems WASP-22 and WASP-26},} \aap, 534, A16, \dodoi{10.1051/0004-6361/201117597}

\bibitem[{ {Astropy Collaboration} {et~al.}(2013){Astropy Collaboration}, {Robitaille}, {Tollerud}, {Greenfield}, {Droettboom}, {Bray}, {Aldcroft}, {Davis}, {Ginsburg}, {Price-Whelan}, {Kerzendorf}, {Conley}, {Crighton}, {Barbary}, {Muna}, {Ferguson}, {Grollier}, {Parikh}, {Nair}, {Unther}, {Deil}, {Woillez}, {Conseil}, {Kramer}, {Turner}, {Singer}, {Fox}, {Weaver}, {Zabalza}, {Edwards}, {Azalee Bostroem}, {Burke}, {Casey}, {Crawford}, {Dencheva}, {Ely}, {Jenness}, {Labrie}, {Lim}, {Pierfederici}, {Pontzen}, {Ptak}, {Refsdal}, {Servillat}, \& {Streicher}}]{astropy}
{Astropy Collaboration}, {Robitaille}, T.~P., {Tollerud}, E.~J., {et~al.} 2013, \bibinfo{title}{{Astropy: A community Python package for astronomy},} \aap, 558, A33, \dodoi{10.1051/0004-6361/201322068}

\bibitem[{ {Astropy Collaboration} {et~al.}(2018){Astropy Collaboration}, {Price-Whelan}, {Sip{\H{o}}cz}, {G{\"u}nther}, {Lim}, {Crawford}, {Conseil}, {Shupe}, {Craig}, {Dencheva}, {Ginsburg}, {VanderPlas}, {Bradley}, {P{\'e}rez-Su{\'a}rez}, {de Val-Borro}, {Aldcroft}, {Cruz}, {Robitaille}, {Tollerud}, {Ardelean}, {Babej}, {Bach}, {Bachetti}, {Bakanov}, {Bamford}, {Barentsen}, {Barmby}, {Baumbach}, {Berry}, {Biscani}, {Boquien}, {Bostroem}, {Bouma}, {Brammer}, {Bray}, {Breytenbach}, {Buddelmeijer}, {Burke}, {Calderone}, {Cano Rodr{\'\i}guez}, {Cara}, {Cardoso}, {Cheedella}, {Copin}, {Corrales}, {Crichton}, {D'Avella}, {Deil}, {Depagne}, {Dietrich}, {Donath}, {Droettboom}, {Earl}, {Erben}, {Fabbro}, {Ferreira}, {Finethy}, {Fox}, {Garrison}, {Gibbons}, {Goldstein}, {Gommers}, {Greco}, {Greenfield}, {Groener}, {Grollier}, {Hagen}, {Hirst}, {Homeier}, {Horton}, {Hosseinzadeh}, {Hu}, {Hunkeler}, {Ivezi{\'c}}, {Jain}, {Jenness}, {Kanarek}, {Kendrew}, {Kern}, {Kerzendorf}, {Khvalko}, {King}, {Kirkby}, {Kulkarni},
  {Kumar}, {Lee}, {Lenz}, {Littlefair}, {Ma}, {Macleod}, {Mastropietro}, {McCully}, {Montagnac}, {Morris}, {Mueller}, {Mumford}, {Muna}, {Murphy}, {Nelson}, {Nguyen}, {Ninan}, {N{\"o}the}, {Ogaz}, {Oh}, {Parejko}, {Parley}, {Pascual}, {Patil}, {Patil}, {Plunkett}, {Prochaska}, {Rastogi}, {Reddy Janga}, {Sabater}, {Sakurikar}, {Seifert}, {Sherbert}, {Sherwood-Taylor}, {Shih}, {Sick}, {Silbiger}, {Singanamalla}, {Singer}, {Sladen}, {Sooley}, {Sornarajah}, {Streicher}, {Teuben}, {Thomas}, {Tremblay}, {Turner}, {Terr{\'o}n}, {van Kerkwijk}, {de la Vega}, {Watkins}, {Weaver}, {Whitmore}, {Woillez}, {Zabalza}, \& {Astropy Contributors}}]{astropy2}
{Astropy Collaboration}, {Price-Whelan}, A.~M., {Sip{\H{o}}cz}, B.~M., {et~al.} 2018, \bibinfo{title}{{The Astropy Project: Building an Open-science Project and Status of the v2.0 Core Package},} \aj, 156, 123, \dodoi{10.3847/1538-3881/aabc4f}

\bibitem[{ {Astropy Collaboration} {et~al.}(2022){Astropy Collaboration}, {Price-Whelan}, {Lim}, {Earl}, {Starkman}, {Bradley}, {Shupe}, {Patil}, {Corrales}, {Brasseur}, {N{\"o}the}, {Donath}, {Tollerud}, {Morris}, {Ginsburg}, {Vaher}, {Weaver}, {Tocknell}, {Jamieson}, {van Kerkwijk}, {Robitaille}, {Merry}, {Bachetti}, {G{\"u}nther}, {Aldcroft}, {Alvarado-Montes}, {Archibald}, {B{\'o}di}, {Bapat}, {Barentsen}, {Baz{\'a}n}, {Biswas}, {Boquien}, {Burke}, {Cara}, {Cara}, {Conroy}, {Conseil}, {Craig}, {Cross}, {Cruz}, {D'Eugenio}, {Dencheva}, {Devillepoix}, {Dietrich}, {Eigenbrot}, {Erben}, {Ferreira}, {Foreman-Mackey}, {Fox}, {Freij}, {Garg}, {Geda}, {Glattly}, {Gondhalekar}, {Gordon}, {Grant}, {Greenfield}, {Groener}, {Guest}, {Gurovich}, {Handberg}, {Hart}, {Hatfield-Dodds}, {Homeier}, {Hosseinzadeh}, {Jenness}, {Jones}, {Joseph}, {Kalmbach}, {Karamehmetoglu}, {Ka{\l}uszy{\'n}ski}, {Kelley}, {Kern}, {Kerzendorf}, {Koch}, {Kulumani}, {Lee}, {Ly}, {Ma}, {MacBride}, {Maljaars}, {Muna}, {Murphy}, {Norman},
  {O'Steen}, {Oman}, {Pacifici}, {Pascual}, {Pascual-Granado}, {Patil}, {Perren}, {Pickering}, {Rastogi}, {Roulston}, {Ryan}, {Rykoff}, {Sabater}, {Sakurikar}, {Salgado}, {Sanghi}, {Saunders}, {Savchenko}, {Schwardt}, {Seifert-Eckert}, {Shih}, {Jain}, {Shukla}, {Sick}, {Simpson}, {Singanamalla}, {Singer}, {Singhal}, {Sinha}, {Sip{\H{o}}cz}, {Spitler}, {Stansby}, {Streicher}, {{\v{S}}umak}, {Swinbank}, {Taranu}, {Tewary}, {Tremblay}, {de Val-Borro}, {Van Kooten}, {Vasovi{\'c}}, {Verma}, {de Miranda Cardoso}, {Williams}, {Wilson}, {Winkel}, {Wood-Vasey}, {Xue}, {Yoachim}, {Zhang}, {Zonca}, \& {Astropy Project Contributors}}]{astropy3}
{Astropy Collaboration}, {Price-Whelan}, A.~M., {Lim}, P.~L., {et~al.} 2022, \bibinfo{title}{{The Astropy Project: Sustaining and Growing a Community-oriented Open-source Project and the Latest Major Release (v5.0) of the Core Package},} \apj, 935, 167, \dodoi{10.3847/1538-4357/ac7c74}

\bibitem[{G.~{\'A}. {Bakos} {et~al.}(2007){Bakos}, {Kov{\'a}cs}, {Torres}, {Fischer}, {Latham}, {Noyes}, {Sasselov}, {Mazeh}, {Shporer}, {Butler}, {Stefanik}, {Fern{\'a}ndez}, {Sozzetti}, {P{\'a}l}, {Johnson}, {Marcy}, {Winn}, {Sip{\H{o}}cz}, {L{\'a}z{\'a}r}, {Papp}, \& {S{\'a}ri}}]{Bakos2007}
{Bakos}, G.~{\'A}., {Kov{\'a}cs}, G., {Torres}, G., {et~al.} 2007, \bibinfo{title}{{HD 147506b: A Supermassive Planet in an Eccentric Orbit Transiting a Bright Star},} \apj, 670, 826, \dodoi{10.1086/521866}

\bibitem[{G.~{\'A}. {Bakos} {et~al.}(2009){Bakos}, {Howard}, {Noyes}, {Hartman}, {Torres}, {Kov{\'a}cs}, {Fischer}, {Latham}, {Johnson}, {Marcy}, {Sasselov}, {Stefanik}, {Sip{\H{o}}cz}, {Kov{\'a}cs}, {Esquerdo}, {P{\'a}l}, {L{\'a}z{\'a}r}, {Papp}, \& {S{\'a}ri}}]{Bakos2009}
{Bakos}, G.~{\'A}., {Howard}, A.~W., {Noyes}, R.~W., {et~al.} 2009, \bibinfo{title}{{HAT-P-13b,c: A Transiting Hot Jupiter with a Massive Outer Companion on an Eccentric Orbit},} \apj, 707, 446, \dodoi{10.1088/0004-637X/707/1/446}

\bibitem[{G.~{\'A}. {Bakos} {et~al.}(2010){Bakos}, {Torres}, {P{\'a}l}, {Hartman}, {Kov{\'a}cs}, {Noyes}, {Latham}, {Sasselov}, {Sip{\H{o}}cz}, {Esquerdo}, {Fischer}, {Johnson}, {Marcy}, {Butler}, {Isaacson}, {Howard}, {Vogt}, {Kov{\'a}cs}, {Fernandez}, {Mo{\'o}r}, {Stefanik}, {L{\'a}z{\'a}r}, {Papp}, \& {S{\'a}ri}}]{Bakos2010}
{Bakos}, G.~{\'A}., {Torres}, G., {P{\'a}l}, A., {et~al.} 2010, \bibinfo{title}{{HAT-P-11b: A Super-Neptune Planet Transiting a Bright K Star in the Kepler Field},} \apj, 710, 1724, \dodoi{10.1088/0004-637X/710/2/1724}

\bibitem[{A. {Baranne} {et~al.}(1996){Baranne}, {Queloz}, {Mayor}, {Adrianzyk}, {Knispel}, {Kohler}, {Lacroix}, {Meunier}, {Rimbaud}, \& {Vin}}]{Baranne1996}
{Baranne}, A., {Queloz}, D., {Mayor}, M., {et~al.} 1996, \bibinfo{title}{{ELODIE: A spectrograph for accurate radial velocity measurements.},} \aaps, 119, 373

\bibitem[{D. {Barbato} {et~al.}(2026){Barbato}, {Pinamonti}, {Sozzetti}, {Desidera}, {D'Orazi}, {Maldonado}, {Biazzo}, {Naponiello}, {Lanza}, {Bignamini}, {Bonomo}, {Brogi}, {Cabona}, {Damasso}, {Gratton}, {Mancini}, {Mantovan}, {Nardiello}, {Rainer}, {Guilluy}, {Giacobbe}, {Malavolta}, {Cosentino}, {Boschin}, \& {Claudi}}]{Barbato2026}
{Barbato}, D., {Pinamonti}, M., {Sozzetti}, A., {et~al.} 2026, \bibinfo{title}{{The GAPS programme at TNG: LXXV. Validating and confirming Gaia sub-stellar astrometric candidates with HARPS-N},} \aap, 712, A213, \dodoi{10.1051/0004-6361/202557585}

\bibitem[{M. {Basilicata} {et~al.}(2024){Basilicata}, {Giacobbe}, {Bonomo}, {Scandariato}, {Brogi}, {Singh}, {Di Paola}, {Mancini}, {Sozzetti}, {Lanza}, {Cubillos}, {Damasso}, {Desidera}, {Biazzo}, {Bignamini}, {Borsa}, {Cabona}, {Carleo}, {Ghedina}, {Guilluy}, {Maggio}, {Mainella}, {Micela}, {Molinari}, {Molinaro}, {Nardiello}, {Pedani}, {Pino}, {Poretti}, {Southworth}, {Stangret}, \& {Turrini}}]{Basilicata2024}
{Basilicata}, M., {Giacobbe}, P., {Bonomo}, A.~S., {et~al.} 2024, \bibinfo{title}{{The GAPS Programme at TNG. LV. Multiple molecular species in the atmosphere of HAT-P-11 b and review of the HAT-P-11 planetary system},} \aap, 686, A127, \dodoi{10.1051/0004-6361/202347659}

\bibitem[{K. {Batygin}(2012){Batygin}}]{Batygin2012}
{Batygin}, K. 2012, \bibinfo{title}{{A primordial origin for misalignments between stellar spin axes and planetary orbits},} \nat, 491, 418, \dodoi{10.1038/nature11560}

\bibitem[{K. {Batygin} \& F.~C. {Adams}(2013){Batygin} \& {Adams}}]{BatyginAdams2013}
{Batygin}, K., \& {Adams}, F.~C. 2013, \bibinfo{title}{{Magnetic and Gravitational Disk-Star Interactions: An Interdependence of PMS Stellar Rotation Rates and Spin-Orbit Misalignments},} \apj, 778, 169, \dodoi{10.1088/0004-637X/778/2/169}

\bibitem[{K. {Batygin} {et~al.}(2009){Batygin}, {Bodenheimer}, \& {Laughlin}}]{Batygin2009}
{Batygin}, K., {Bodenheimer}, P., \& {Laughlin}, G. 2009, \bibinfo{title}{{Determination of the Interior Structure of Transiting Planets in Multiple-Planet Systems},} \apjl, 704, L49, \dodoi{10.1088/0004-637X/704/1/L49}

\bibitem[{C. {Beaug{\'e}} \& D. {Nesvorn{\'y}}(2012){Beaug{\'e}} \& {Nesvorn{\'y}}}]{BeaugeNesvorny2012}
{Beaug{\'e}}, C., \& {Nesvorn{\'y}}, D. 2012, \bibinfo{title}{{Multiple-planet Scattering and the Origin of Hot Jupiters},} \apj, 751, 119, \dodoi{10.1088/0004-637X/751/2/119}

\bibitem[{J. {Becker}(2026){Becker}}]{Becker2025}
{Becker}, J. 2026, \bibinfo{title}{{Warm Jupiter Tidal Migration Can Spare Inner Planets; Hot Jupiter Tidal Migration May Not},} \apj, 997, 327, \dodoi{10.3847/1538-4357/ae2f58}

\bibitem[{H.~G. {Bhaskar} {et~al.}(2026){Bhaskar}, {Petrovich}, \& {Mu{\~n}oz}}]{Bhaskar2026}
{Bhaskar}, H.~G., {Petrovich}, C., \& {Mu{\~n}oz}, D.~J. 2026, \bibinfo{title}{{Planet─Planet Secular Migration Predicts a Stellar Obliquity─Period Anticorrelation},} \apjl, 1007, L12, \dodoi{10.3847/2041-8213/ae8dbc}

\bibitem[{A.~S. {Bonomo} {et~al.}(2017){Bonomo}, {Desidera}, {Benatti}, {Borsa}, {Crespi}, {Damasso}, {Lanza}, {Sozzetti}, {Lodato}, {Marzari}, {Boccato}, {Claudi}, {Cosentino}, {Covino}, {Gratton}, {Maggio}, {Micela}, {Molinari}, {Pagano}, {Piotto}, {Poretti}, {Smareglia}, {Affer}, {Biazzo}, {Bignamini}, {Esposito}, {Giacobbe}, {H{\'e}brard}, {Malavolta}, {Maldonado}, {Mancini}, {Martinez Fiorenzano}, {Masiero}, {Nascimbeni}, {Pedani}, {Rainer}, \& {Scandariato}}]{Bonomo2017}
{Bonomo}, A.~S., {Desidera}, S., {Benatti}, S., {et~al.} 2017, \bibinfo{title}{{The GAPS Programme with HARPS-N at TNG . XIV. Investigating giant planet migration history via improved eccentricity and mass determination for 231 transiting planets},} \aap, 602, A107, \dodoi{10.1051/0004-6361/201629882}

\bibitem[{F. {Bouchy} {et~al.}(2013){Bouchy}, {D{\'\i}az}, {H{\'e}brard}, {Arnold}, {Boisse}, {Delfosse}, {Perruchot}, \& {Santerne}}]{Bouchy2013}
{Bouchy}, F., {D{\'\i}az}, R.~F., {H{\'e}brard}, G., {et~al.} 2013, \bibinfo{title}{{SOPHIE+: First results of an octagonal-section fiber for high-precision radial velocity measurements},} \aap, 549, A49, \dodoi{10.1051/0004-6361/201219979}

\bibitem[{V. {Bourrier} {et~al.}(2017){Bourrier}, {Cegla}, {Lovis}, \& {Wyttenbach}}]{Bourrier2017}
{Bourrier}, V., {Cegla}, H.~M., {Lovis}, C., \& {Wyttenbach}, A. 2017, \bibinfo{title}{{Refined architecture of the WASP-8 system: A cautionary tale for traditional Rossiter-McLaughlin analysis},} \aap, 599, A33, \dodoi{10.1051/0004-6361/201629973}

\bibitem[{R. {Brahm} {et~al.}(2018){Brahm}, {Espinoza}, {Jord{\'a}n}, {Rojas}, {Sarkis}, {D{\'\i}az}, {Rabus}, {Drass}, {Lachaume}, {Soto}, {Jenkins}, {Jones}, {Henning}, {Pantoja}, \& {Vu{\v{c}}kovi{\'c}}}]{Brahm2018}
{Brahm}, R., {Espinoza}, N., {Jord{\'a}n}, A., {et~al.} 2018, \bibinfo{title}{{K2-232 b: a transiting warm Saturn on an eccentric P = 11.2 d orbit around a V = 9.9 star},} \mnras, 477, 2572, \dodoi{10.1093/mnras/sty795}

\bibitem[{T.~D. {Brandt} {et~al.}(2021){Brandt}, {Dupuy}, {Li}, {Brandt}, {Zeng}, {Michalik}, {Bardalez Gagliuffi}, \& {Raposo-Pulido}}]{Brandt2021}
{Brandt}, T.~D., {Dupuy}, T.~J., {Li}, Y., {et~al.} 2021, \bibinfo{title}{{orvara: An Efficient Code to Fit Orbits Using Radial Velocity, Absolute, and/or Relative Astrometry},} \aj, 162, 186, \dodoi{10.3847/1538-3881/ac042e}

\bibitem[{M.~L. {Bryan} {et~al.}(2016){Bryan}, {Knutson}, {Howard}, {Ngo}, {Batygin}, {Crepp}, {Fulton}, {Hinkley}, {Isaacson}, {Johnson}, \& et~al.}]{Bryan2016}
{Bryan}, M.~L., {Knutson}, H.~A., {Howard}, A.~W., {et~al.} 2016, \bibinfo{title}{{Statistics of Long Period Gas Giant Planets in Known Planetary Systems},} \apj, 821, 89, \dodoi{10.3847/0004-637X/821/2/89}

\bibitem[{P.~B. {Buhler} {et~al.}(2016){Buhler}, {Knutson}, {Batygin}, {Fulton}, {Fortney}, {Burrows}, \& {Wong}}]{Buhler2016}
{Buhler}, P.~B., {Knutson}, H.~A., {Batygin}, K., {et~al.} 2016, \bibinfo{title}{{Dynamical Constraints on the Core Mass of Hot Jupiter HAT-P-13b},} \apj, 821, 26, \dodoi{10.3847/0004-637X/821/1/26}

\bibitem[{R.~P. {Butler} {et~al.}(2006){Butler}, {Wright}, {Marcy}, {Fischer}, {Vogt}, {Tinney}, {Jones}, {Carter}, {Johnson}, {McCarthy}, \& et~al.}]{Butler2006}
{Butler}, R.~P., {Wright}, J.~T., {Marcy}, G.~W., {et~al.} 2006, \bibinfo{title}{{Catalog of Nearby Exoplanets},} \apj, 646, 505, \dodoi{10.1086/504701}

\bibitem[{R.~C. {Challener} {et~al.}(2022){Challener}, {Harrington}, {Cubillos}, {Blecic}, \& {Smalley}}]{Challener2022}
{Challener}, R.~C., {Harrington}, J., {Cubillos}, P.~E., {Blecic}, J., \& {Smalley}, B. 2022, \bibinfo{title}{{Spitzer Dayside Emission of WASP-34b},} \psj, 3, 86, \dodoi{10.3847/PSJ/ac1e9e}

\bibitem[{S. {Chatterjee} {et~al.}(2008){Chatterjee}, {Ford}, {Matsumura}, \& {Rasio}}]{Chatterjee2008}
{Chatterjee}, S., {Ford}, E.~B., {Matsumura}, S., \& {Rasio}, F.~A. 2008, \bibinfo{title}{{Dynamical Outcomes of Planet-Planet Scattering},} \apj, 686, 580, \dodoi{10.1086/590227}

\bibitem[{J.~L. {Christiansen} {et~al.}(2025){Christiansen}, {McElroy}, {Harbut}, {Ciardi}, {Crane}, {Good}, {Hardegree-Ullman}, {Kesseli}, {Lund}, {Lynn}, \& et~al.}]{Christiansen2025}
{Christiansen}, J.~L., {McElroy}, D.~L., {Harbut}, M., {et~al.} 2025, \bibinfo{title}{{The NASA Exoplanet Archive and Exoplanet Follow-up Observing Program: Data, Tools, and Usage},} \psj, 6, 186, \dodoi{10.3847/PSJ/ade3c2}

\bibitem[{K.~A. {Collins} {et~al.}(2014){Collins}, {Eastman}, {Beatty}, {Siverd}, {Gaudi}, {Pepper}, {Kielkopf}, {Johnson}, {Howard}, {Fischer}, {Manner}, {Bieryla}, {Latham}, {Fulton}, {Gregorio}, {Buchhave}, {Jensen}, {Stassun}, {Penev}, {Crepp}, {Hinkley}, {Street}, {Cargile}, {Mack}, {Oberst}, {Avril}, {Mellon}, {McLeod}, {Penny}, {Stefanik}, {Berlind}, {Calkins}, {Mao}, {Richert}, {DePoy}, {Esquerdo}, {Gould}, {Marshall}, {Oelkers}, {Pogge}, {Trueblood}, \& {Trueblood}}]{Collins2014}
{Collins}, K.~A., {Eastman}, J.~D., {Beatty}, T.~G., {et~al.} 2014, \bibinfo{title}{{KELT-6b: A P \raisebox{-0.5ex}\textasciitilde 7.9 Day Hot Saturn Transiting a Metal-poor Star with a Long-period Companion},} \aj, 147, 39, \dodoi{10.1088/0004-6256/147/2/39}

\bibitem[{R. {Cosentino} {et~al.}(2012){Cosentino}, {Lovis}, {Pepe}, {Collier Cameron}, {Latham}, {Molinari}, {Udry}, {Bezawada}, {Black}, {Born}, \& et~al.}]{Cosentino2012}
{Cosentino}, R., {Lovis}, C., {Pepe}, F., {et~al.} 2012, \bibinfo{title}{{Harps-N: the new planet hunter at TNG},} in Society of Photo-Optical Instrumentation Engineers (SPIE) Conference Series, Vol. 8446, Ground-based and Airborne Instrumentation for Astronomy IV, ed. I.~S. {McLean}, S.~K. {Ramsay}, \& H.~{Takami}, 84461V, \dodoi{10.1117/12.925738}

\bibitem[{J.~D. {Crane} {et~al.}(2010){Crane}, {Shectman}, {Butler}, {Thompson}, {Birk}, {Jones}, \& {Burley}}]{Crane2010}
{Crane}, J.~D., {Shectman}, S.~A., {Butler}, R.~P., {et~al.} 2010, \bibinfo{title}{{The Carnegie Planet Finder Spectrograph: integration and commissioning},} in Society of Photo-Optical Instrumentation Engineers (SPIE) Conference Series, Vol. 7735, Ground-based and Airborne Instrumentation for Astronomy III, ed. I.~S. {McLean}, S.~K. {Ramsay}, \& H.~{Takami}, 773553, \dodoi{10.1117/12.857792}

\bibitem[{R. {da Silva} {et~al.}(2006){da Silva}, {Udry}, {Bouchy}, {Mayor}, {Moutou}, {Pont}, {Queloz}, {Santos}, {S{\'e}gransan}, \& {Zucker}}]{DaSilva2006}
{da Silva}, R., {Udry}, S., {Bouchy}, F., {et~al.} 2006, \bibinfo{title}{{Elodie metallicity-biased search for transiting Hot Jupiters. I. Two Hot Jupiters orbiting the slightly evolved stars <ASTROBJ>HD 118203</ASTROBJ> and <ASTROBJ>HD 149143</ASTROBJ>},} \aap, 446, 717, \dodoi{10.1051/0004-6361:20054116}

\bibitem[{M. {Damasso} {et~al.}(2015){Damasso}, {Esposito}, {Nascimbeni}, {Desidera}, {Bonomo}, {Bieryla}, {Malavolta}, {Biazzo}, {Sozzetti}, {Covino}, {Latham}, {Gandolfi}, {Rainer}, {Petrovich}, {Collins}, {Boccato}, {Claudi}, {Cosentino}, {Gratton}, {Lanza}, {Maggio}, {Micela}, {Molinari}, {Pagano}, {Piotto}, {Poretti}, {Smareglia}, {Di Fabrizio}, {Giacobbe}, {Gomez-Jimenez}, {Murabito}, {Molinaro}, {Affer}, {Barbieri}, {Bedin}, {Benatti}, {Borsa}, {Maldonado}, {Mancini}, {Scandariato}, {Southworth}, \& {Zanmar Sanchez}}]{Damasso2015}
{Damasso}, M., {Esposito}, M., {Nascimbeni}, V., {et~al.} 2015, \bibinfo{title}{{The GAPS programme with HARPS-N at TNG. IX. The multi-planet system KELT-6: Detection of the planet KELT-6 c and measurement of the Rossiter-McLaughlin effect for KELT-6 b},} \aap, 581, L6, \dodoi{10.1051/0004-6361/201526995}

\bibitem[{M. {Damasso} {et~al.}(2020){Damasso}, {Sozzetti}, {Lovis}, {Barros}, {Sousa}, {Demangeon}, {Faria}, {Lillo-Box}, {Cristiani}, {Pepe}, {Rebolo}, {Santos}, {Zapatero Osorio}, {Gonz{\'a}lez Hern{\'a}ndez}, {Amate}, {Pasquini}, {Zerbi}, {Adibekyan}, {Abreu}, {Affolter}, {Alibert}, {Aliverti}, {Allart}, {Allende Prieto}, {{\'A}lvarez}, {Alves}, {Avila}, {Baldini}, {Bandy}, {Benz}, {Bianco}, {Borsa}, {Bossini}, {Bourrier}, {Bouchy}, {Broeg}, {Cabral}, {Calderone}, {Cirami}, {Coelho}, {Conconi}, {Coretti}, {Cumani}, {Cupani}, {D'Odorico}, {Deiries}, {Dekker}, {Delabre}, {Di Marcantonio}, {Dumusque}, {Ehrenreich}, {Figueira}, {Fragoso}, {Genolet}, {Genoni}, {G{\'e}nova Santos}, {Hughes}, {Iwert}, {Kerber}, {Knudstrup}, {Landoni}, {Lavie}, {Lizon}, {Lo Curto}, {Maire}, {Martins}, {M{\'e}gevand}, {Mehner}, {Micela}, {Modigliani}, {Molaro}, {Monteiro}, {Monteiro}, {Moschetti}, {Mueller}, {Murphy}, {Nunes}, {Oggioni}, {Oliveira}, {Oshagh}, {Pall{\'e}}, {Pariani}, {Poretti}, {Rasilla}, {Rebord{\~a}o},
  {Redaelli}, {Riva}, {Santana Tschudi}, {Santin}, {Santos}, {S{\'e}gransan}, {Schmidt}, {Segovia}, {Sosnowska}, {Span{\`o}}, {Su{\'a}rez Mascare{\~n}o}, {Tabernero}, {Tenegi}, {Udry}, \& {Zanutta}}]{Damasso2020}
{Damasso}, M., {Sozzetti}, A., {Lovis}, C., {et~al.} 2020, \bibinfo{title}{{A precise architecture characterization of the {\ensuremath{\pi}} Mensae planetary system},} \aap, 642, A31, \dodoi{10.1051/0004-6361/202038416}

\bibitem[{R.~I. {Dawson} \& J.~A. {Johnson}(2018){Dawson} \& {Johnson}}]{DawsonJohnson2018}
{Dawson}, R.~I., \& {Johnson}, J.~A. 2018, \bibinfo{title}{{Origins of Hot Jupiters},} \araa, 56, 175, \dodoi{10.1146/annurev-astro-081817-051853}

\bibitem[{Z.~L. {de Beurs} {et~al.}(2023){de Beurs}, {de Wit}, {Venner}, {Berardo}, {Bryan}, {Winn}, {Fulton}, \& {Howard}}]{deBeurs2023}
{de Beurs}, Z.~L., {de Wit}, J., {Venner}, A., {et~al.} 2023, \bibinfo{title}{{Revisiting Orbital Evolution in HAT-P-2 b and Confirmation of HAT-P-2 c},} \aj, 166, 136, \dodoi{10.3847/1538-3881/acedf1}

\bibitem[{R.~J. {De Rosa} {et~al.}(2020){De Rosa}, {Dawson}, \& {Nielsen}}]{DeRosa2020}
{De Rosa}, R.~J., {Dawson}, R., \& {Nielsen}, E.~L. 2020, \bibinfo{title}{{A significant mutual inclination between the planets within the {\ensuremath{\pi}} Mensae system},} \aap, 640, A73, \dodoi{10.1051/0004-6361/202038496}

\bibitem[{J. {de Wit} {et~al.}(2017){de Wit}, {Lewis}, {Knutson}, {Fuller}, {Antoci}, {Fulton}, {Laughlin}, {Deming}, {Shporer}, {Batygin}, {Cowan}, {Agol}, {Burrows}, {Fortney}, {Langton}, \& {Showman}}]{deWit2017}
{de Wit}, J., {Lewis}, N.~K., {Knutson}, H.~A., {et~al.} 2017, \bibinfo{title}{{Planet-induced Stellar Pulsations in HAT-P-2's Eccentric System},} \apjl, 836, L17, \dodoi{10.3847/2041-8213/836/2/L17}

\bibitem[{M. {Deleuil} {et~al.}(2012){Deleuil}, {Bonomo}, {Ferraz-Mello}, {Erikson}, {Bouchy}, {Havel}, {Aigrain}, {Almenara}, {Alonso}, {Auvergne}, {Baglin}, {Barge}, {Bord{\'e}}, {Bruntt}, {Cabrera}, {Carpano}, {Cavarroc}, {Csizmadia}, {Damiani}, {Deeg}, {Dvorak}, {Fridlund}, {H{\'e}brard}, {Gandolfi}, {Gillon}, {Guenther}, {Guillot}, {Hatzes}, {Jorda}, {L{\'e}ger}, {Lammer}, {Mazeh}, {Moutou}, {Ollivier}, {Ofir}, {Parviainen}, {Queloz}, {Rauer}, {Rodr{\'\i}guez}, {Rouan}, {Santerne}, {Schneider}, {Tal-Or}, {Tingley}, {Weingrill}, \& {Wuchterl}}]{Deleuil2012}
{Deleuil}, M., {Bonomo}, A.~S., {Ferraz-Mello}, S., {et~al.} 2012, \bibinfo{title}{{Transiting exoplanets from the CoRoT space mission. XX. CoRoT-20b: A very high density, high eccentricity transiting giant planet},} \aap, 538, A145, \dodoi{10.1051/0004-6361/201117681}

\bibitem[{J.-B. {Delisle} \& D. {S{\'e}gransan}(2022){Delisle} \& {S{\'e}gransan}}]{DelisleSegransan2022}
{Delisle}, J.-B., \& {S{\'e}gransan}, D. 2022, \bibinfo{title}{{Analytical determination of orbital elements using Fourier analysis. II. Gaia astrometry and its combination with radial velocities},} \aap, 667, A172, \dodoi{10.1051/0004-6361/202244018}

\bibitem[{L. {Delrez} {et~al.}(2014){Delrez}, {Van Grootel}, {Anderson}, {Collier-Cameron}, {Doyle}, {Fumel}, {Gillon}, {Hellier}, {Jehin}, {Lendl}, {Neveu-VanMalle}, {Maxted}, {Pepe}, {Pollacco}, {Queloz}, {S{\'e}gransan}, {Smalley}, {Smith}, {Southworth}, {Triaud}, {Udry}, \& {West}}]{Delrez2014}
{Delrez}, L., {Van Grootel}, V., {Anderson}, D.~R., {et~al.} 2014, \bibinfo{title}{{Transiting planets from WASP-South, Euler, and TRAPPIST. WASP-68 b, WASP-73 b, and WASP-88 b, three hot Jupiters transiting evolved solar-type stars},} \aap, 563, A143, \dodoi{10.1051/0004-6361/201323204}

\bibitem[{S. {Desidera} {et~al.}(2013){Desidera}, {Sozzetti}, {Bonomo}, {Gratton}, {Poretti}, {Claudi}, {Latham}, {Affer}, {Cosentino}, {Damasso}, \& et~al.}]{Desidera2013}
{Desidera}, S., {Sozzetti}, A., {Bonomo}, A.~S., {et~al.} 2013, \bibinfo{title}{{The GAPS programme with HARPS-N at TNG. II. No giant planets around the metal-poor star HIP 11952},} \aap, 554, A29, \dodoi{10.1051/0004-6361/201321155}

\bibitem[{F. {Diego} {et~al.}(1990){Diego}, {Charalambous}, {Fish}, \& {Walker}}]{Diego1990}
{Diego}, F., {Charalambous}, A., {Fish}, A.~C., \& {Walker}, D.~D. 1990, \bibinfo{title}{{Final tests and commissioning of the UCL echelle spectrograph},} in Society of Photo-Optical Instrumentation Engineers (SPIE) Conference Series, Vol. 1235, Instrumentation in Astronomy VII, ed. D.~L. {Crawford}, 562--576, \dodoi{10.1117/12.19119}

\bibitem[{K. {El-Badry} {et~al.}(2024){El-Badry}, {Lam}, {Holl}, {Halbwachs}, {Rix}, {Mazeh}, \& {Shahaf}}]{El-Badry2024}
{El-Badry}, K., {Lam}, C., {Holl}, B., {et~al.} 2024, \bibinfo{title}{{A generative model for Gaia astrometric orbit catalogs: selection functions for binary stars, giant planets, and compact object companions},} The Open Journal of Astrophysics, 7, 100, \dodoi{10.33232/001c.125461}

\bibitem[{J.~I. {Espinoza-Retamal} {et~al.}(2023){Espinoza-Retamal}, {Zhu}, \& {Petrovich}}]{Espinoza-Retamal2023}
{Espinoza-Retamal}, J.~I., {Zhu}, W., \& {Petrovich}, C. 2023, \bibinfo{title}{{Prospects from TESS and Gaia to Constrain the Flatness of Planetary Systems},} \aj, 166, 231, \dodoi{10.3847/1538-3881/ad00b9}

\bibitem[{D. {Fabrycky} \& S. {Tremaine}(2007){Fabrycky} \& {Tremaine}}]{FabryckyTremaine2007}
{Fabrycky}, D., \& {Tremaine}, S. 2007, \bibinfo{title}{{Shrinking Binary and Planetary Orbits by Kozai Cycles with Tidal Friction},} \apj, 669, 1298, \dodoi{10.1086/521702}

\bibitem[{D. {Foreman-Mackey}(2016){Foreman-Mackey}}]{Foreman-Mackey2016}
{Foreman-Mackey}, D. 2016, \bibinfo{title}{{corner.py: Scatterplot matrices in Python},} The Journal of Open Source Software, 1, 24, \dodoi{10.21105/joss.00024}

\bibitem[{B.~J. {Fulton} {et~al.}(2013){Fulton}, {Howard}, {Winn}, {Albrecht}, {Marcy}, {Crepp}, {Bakos}, {Johnson}, {Hartman}, {Isaacson}, {Knutson}, \& {Zhao}}]{Fulton2013}
{Fulton}, B.~J., {Howard}, A.~W., {Winn}, J.~N., {et~al.} 2013, \bibinfo{title}{{The Stellar Obliquity and the Long-period Planet in the HAT-P-17 Exoplanetary System},} \apj, 772, 80, \dodoi{10.1088/0004-637X/772/2/80}

\bibitem[{ {Gaia Collaboration} {et~al.}(2026{\natexlab{a}}){Gaia Collaboration}, Brown, Vallenari, {et~al.}}]{GaiaDR4}
{Gaia Collaboration}, Brown, A. G.~A., Vallenari, A., {et~al.} 2026{\natexlab{a}}, {Gaia Data Release 4: Content and Properties},, ESA/Gaia/DPAC preprint, DR4-DPACP-297 \url{https://www.cosmos.esa.int/web/gaia/dr4-papers}

\bibitem[{ {Gaia Collaboration} {et~al.}(2026{\natexlab{b}}){Gaia Collaboration}, S{\'e}gransan, Delisle, {et~al.}}]{Segransan2026}
{Gaia Collaboration}, S{\'e}gransan, D., Delisle, J.-B., {et~al.} 2026{\natexlab{b}}, \bibinfo{title}{{Gaia Data Release 4. Exploring the brown-dwarf desert and the architectures of multiple systems from stellar companions down to giant planets},} \aap, \dodoi{10.1051/0004-6361/202663449}

\bibitem[{ {Gaia Collaboration} {et~al.}(2026{\natexlab{c}}){Gaia Collaboration}, Sozzetti, Pinamonti, {et~al.}}]{GaiaDR4Exoplanets}
{Gaia Collaboration}, Sozzetti, A., Pinamonti, M., {et~al.} 2026{\natexlab{c}}, {Gaia Data Release 4: The Exoplanet Candidate Catalogue},, ESA/Gaia/DPAC preprint, DR4-DPACP-292 \url{https://www.cosmos.esa.int/web/gaia/dr4-papers}

\bibitem[{D. {Gandolfi} {et~al.}(2018){Gandolfi}, {Barrag{\'a}n}, {Livingston}, {Fridlund}, {Justesen}, {Redfield}, {Fossati}, {Mathur}, {Grziwa}, {Cabrera}, {Garc{\'\i}a}, {Persson}, {Van Eylen}, {Hatzes}, {Hidalgo}, {Albrecht}, {Bugnet}, {Cochran}, {Csizmadia}, {Deeg}, {Eigm{\"u}ller}, {Endl}, {Erikson}, {Esposito}, {Guenther}, {Korth}, {Luque}, {Monta{\~n}es Rodr{\'\i}guez}, {Nespral}, {Nowak}, {P{\"a}tzold}, \& {Prieto-Arranz}}]{Gandolfi2018}
{Gandolfi}, D., {Barrag{\'a}n}, O., {Livingston}, J.~H., {et~al.} 2018, \bibinfo{title}{{TESS's first planet. A super-Earth transiting the naked-eye star {\ensuremath{\pi}} Mensae},} \aap, 619, L10, \dodoi{10.1051/0004-6361/201834289}

\bibitem[{N. {Grieves} {et~al.}(2025){Grieves}, {Bouchy}, {Armstrong}, {Akinsanmi}, {Psaridi}, {Ulmer-Moll}, {Frensch}, {Helled}, {M{\"u}ller}, {Knierim}, {Santos}, {Adibekyan}, {Parc}, {Lendl}, {Battley}, {Unger}, {Chaverot}, {Bayliss}, {Dumusque}, {Hawthorn}, {Figueira}, {Fetzner Keniger}, {Lillo-Box}, {Dyregaard Nielsen}, {Osborn}, {Sousa}, {Str{\o}m}, \& {Udry}}]{Grieves2025}
{Grieves}, N., {Bouchy}, F., {Armstrong}, D.~J., {et~al.} 2025, \bibinfo{title}{{Discovery of a cold giant planet and mass measurement of a hot super-Earth in the multi-planetary system WASP-132},} \aap, 693, A144, \dodoi{10.1051/0004-6361/202348177}

\bibitem[{A.~S. {Hamers} {et~al.}(2017){Hamers}, {Antonini}, {Lithwick}, {Perets}, \& {Portegies Zwart}}]{Hamers2017}
{Hamers}, A.~S., {Antonini}, F., {Lithwick}, Y., {Perets}, H.~B., \& {Portegies Zwart}, S.~F. 2017, \bibinfo{title}{{Secular dynamics of multiplanet systems: implications for the formation of hot and warm Jupiters via high-eccentricity migration},} \mnras, 464, 688, \dodoi{10.1093/mnras/stw2370}

\bibitem[{R.~A. {Hardy} {et~al.}(2017){Hardy}, {Harrington}, {Hardin}, {Madhusudhan}, {Loredo}, {Challener}, {Foster}, {Cubillos}, \& {Blecic}}]{Hardy2017}
{Hardy}, R.~A., {Harrington}, J., {Hardin}, M.~R., {et~al.} 2017, \bibinfo{title}{{Secondary Eclipses of HAT-P-13b},} \apj, 836, 143, \dodoi{10.3847/1538-4357/836/1/143}

\bibitem[{A.~P. {Hatzes} {et~al.}(2022){Hatzes}, {Gandolfi}, {Korth}, {Rodler}, {Sabotta}, {Esposito}, {Barrag{\'a}n}, {Van Eylen}, {Livingston}, {Serrano}, {Luque}, {Smith}, {Redfield}, {Persson}, {P{\"a}tzold}, {Palle}, {Nowak}, {Osborne}, {Narita}, {Mathur}, {Lam}, {Kab{\'a}th}, {Johnson}, {Guenther}, {Grziwa}, {Goffo}, {Fridlund}, {Endl}, {Deeg}, {Csizmadia}, {Cochran}, {Cuesta}, {Chaturvedi}, {Carleo}, {Cabrera}, {Beck}, \& {Albrecht}}]{Hatzes2022}
{Hatzes}, A.~P., {Gandolfi}, D., {Korth}, J., {et~al.} 2022, \bibinfo{title}{{A Radial Velocity Study of the Planetary System of {\ensuremath{\pi}} Mensae: Improved Planet Parameters for {\ensuremath{\pi}} Mensae c and a Third Planet on a 125 Day Orbit},} \aj, 163, 223, \dodoi{10.3847/1538-3881/ac5dcb}

\bibitem[{C. {Hellier} {et~al.}(2012){Hellier}, {Anderson}, {Collier Cameron}, {Doyle}, {Fumel}, {Gillon}, {Jehin}, {Lendl}, {Maxted}, {Pepe}, {Pollacco}, {Queloz}, {S{\'e}gransan}, {Smalley}, {Smith}, {Southworth}, {Triaud}, {Udry}, \& {West}}]{Hellier2012}
{Hellier}, C., {Anderson}, D.~R., {Collier Cameron}, A., {et~al.} 2012, \bibinfo{title}{{Seven transiting hot Jupiters from WASP-South, Euler and TRAPPIST: WASP-47b, WASP-55b, WASP-61b, WASP-62b, WASP-63b, WASP-66b and WASP-67b},} \mnras, 426, 739, \dodoi{10.1111/j.1365-2966.2012.21780.x}

\bibitem[{C. {Hellier} {et~al.}(2014){Hellier}, {Anderson}, {Collier Cameron}, {Delrez}, {Gillon}, {Jehin}, {Lendl}, {Maxted}, {Pepe}, {Pollacco}, {Queloz}, {S{\'e}gransan}, {Smalley}, {Smith}, {Southworth}, {Triaud}, {Udry}, \& {West}}]{Hellier2014}
{Hellier}, C., {Anderson}, D.~R., {Collier Cameron}, A., {et~al.} 2014, \bibinfo{title}{{Transiting hot Jupiters from WASP-South, Euler and TRAPPIST: WASP-95b to WASP-101b},} \mnras, 440, 1982, \dodoi{10.1093/mnras/stu410}

\bibitem[{C. {Hellier} {et~al.}(2017){Hellier}, {Anderson}, {Collier Cameron}, {Delrez}, {Gillon}, {Jehin}, {Lendl}, {Maxted}, {Neveu-VanMalle}, {Pepe}, {Pollacco}, {Queloz}, {S{\'e}gransan}, {Smalley}, {Southworth}, {Triaud}, {Udry}, {Wagg}, \& {West}}]{Hellier2017}
{Hellier}, C., {Anderson}, D.~R., {Collier Cameron}, A., {et~al.} 2017, \bibinfo{title}{{WASP-South transiting exoplanets: WASP-130b, WASP-131b, WASP-132b, WASP-139b, WASP-140b, WASP-141b and WASP-142b},} \mnras, 465, 3693, \dodoi{10.1093/mnras/stw3005}

\bibitem[{M. {Hjorth} {et~al.}(2021){Hjorth}, {Albrecht}, {Hirano}, {Winn}, {Dawson}, {Zanazzi}, {Knudstrup}, \& {Sato}}]{Hjorth2021}
{Hjorth}, M., {Albrecht}, S., {Hirano}, T., {et~al.} 2021, \bibinfo{title}{{A backward-spinning star with two coplanar planets},} Proceedings of the National Academy of Science, 118, e2017418118, \dodoi{10.1073/pnas.2017418118}

\bibitem[{B. {Holl} {et~al.}(2023){Holl}, {Sozzetti}, {Sahlmann}, {Giacobbe}, {S{\'e}gransan}, {Unger}, {Delisle}, {Barbato}, {Lattanzi}, {Morbidelli}, \& {Sosnowska}}]{Holl2023}
{Holl}, B., {Sozzetti}, A., {Sahlmann}, J., {et~al.} 2023, \bibinfo{title}{{Gaia Data Release 3. Astrometric orbit determination with Markov chain Monte Carlo and genetic algorithms: Systems with stellar, sub-stellar, and planetary mass companions},} \aap, 674, A10, \dodoi{10.1051/0004-6361/202244161}

\bibitem[{B.~J. {Hord} {et~al.}(2022){Hord}, {Col{\'o}n}, {Berger}, {Kostov}, {Silverstein}, {Stassun}, {Lissauer}, {Collins}, {Schwarz}, {Sefako}, {Ziegler}, {Brice{\~n}o}, {Law}, {Mann}, {Ricker}, {Latham}, {Seager}, {Winn}, {Jenkins}, {Bouma}, {Falk}, {Torres}, {Twicken}, \& {Vanderburg}}]{Hord2022}
{Hord}, B.~J., {Col{\'o}n}, K.~D., {Berger}, T.~A., {et~al.} 2022, \bibinfo{title}{{The Discovery of a Planetary Companion Interior to Hot Jupiter WASP-132 b},} \aj, 164, 13, \dodoi{10.3847/1538-3881/ac6f57}

\bibitem[{A.~W. {Howard} {et~al.}(2012){Howard}, {Bakos}, {Hartman}, {Torres}, {Shporer}, {Mazeh}, {Kov{\'a}cs}, {Latham}, {Noyes}, {Fischer}, {Johnson}, {Marcy}, {Esquerdo}, {B{\'e}ky}, {Butler}, {Sasselov}, {Stefanik}, {Perumpilly}, {L{\'a}z{\'a}r}, {Papp}, \& {S{\'a}ri}}]{Howard2012}
{Howard}, A.~W., {Bakos}, G.~{\'A}., {Hartman}, J., {et~al.} 2012, \bibinfo{title}{{HAT-P-17b,c: A Transiting, Eccentric, Hot Saturn and a Long-period, Cold Jupiter},} \apj, 749, 134, \dodoi{10.1088/0004-637X/749/2/134}

\bibitem[{C.~X. {Huang} {et~al.}(2018){Huang}, {Burt}, {Vanderburg}, {G{\"u}nther}, {Shporer}, {Dittmann}, {Winn}, {Wittenmyer}, {Sha}, {Kane}, {Ricker}, {Vanderspek}, {Latham}, {Seager}, {Jenkins}, {Caldwell}, {Collins}, {Guerrero}, {Smith}, {Quinn}, {Udry}, {Pepe}, {Bouchy}, {S{\'e}gransan}, {Lovis}, {Ehrenreich}, {Marmier}, {Mayor}, {Wohler}, {Haworth}, {Morgan}, {Fausnaugh}, {Ciardi}, {Christiansen}, {Charbonneau}, {Dragomir}, {Deming}, {Glidden}, {Levine}, {McCullough}, {Yu}, {Narita}, {Nguyen}, {Morton}, {Pepper}, {P{\'a}l}, {Rodriguez}, {Stassun}, {Torres}, {Sozzetti}, {Doty}, {Christensen-Dalsgaard}, {Laughlin}, {Clampin}, {Bean}, {Buchhave}, {Bakos}, {Sato}, {Ida}, {Kaltenegger}, {Palle}, {Sasselov}, {Butler}, {Lissauer}, {Ge}, \& {Rinehart}}]{Huang2018}
{Huang}, C.~X., {Burt}, J., {Vanderburg}, A., {et~al.} 2018, \bibinfo{title}{{TESS Discovery of a Transiting Super-Earth in the pi Mensae System},} \apjl, 868, L39, \dodoi{10.3847/2041-8213/aaef91}

\bibitem[{J.~D. {Hunter}(2007){Hunter}}]{Hunter2007}
{Hunter}, J.~D. 2007, \bibinfo{title}{{Matplotlib: A 2D Graphics Environment},} Computing in Science and Engineering, 9, 90, \dodoi{10.1109/MCSE.2007.55}

\bibitem[{H.~R.~A. {Jones} {et~al.}(2002){Jones}, {Paul Butler}, {Tinney}, {Marcy}, {Penny}, {McCarthy}, {Carter}, \& {Pourbaix}}]{Jones2002}
{Jones}, H. R.~A., {Paul Butler}, R., {Tinney}, C.~G., {et~al.} 2002, \bibinfo{title}{{A probable planetary companion to HD 39091 from the Anglo-Australian Planet Search},} \mnras, 333, 871, \dodoi{10.1046/j.1365-8711.2002.05459.x}

\bibitem[{M. {Juri{\'c}} \& S. {Tremaine}(2008){Juri{\'c}} \& {Tremaine}}]{JuricTremaine2008}
{Juri{\'c}}, M., \& {Tremaine}, S. 2008, \bibinfo{title}{{Dynamical Origin of Extrasolar Planet Eccentricity Distribution},} \apj, 686, 603, \dodoi{10.1086/590047}

\bibitem[{S. {Kanodia} {et~al.}(2026){Kanodia}, {Mahadevan}, {Stefansson}, {Barbato}, {Ninan}, {Cochran}, {Fernandes}, {Canas}, {Lin}, {Paredes}, \& et~al.}]{Kanodia2026}
{Kanodia}, S., {Mahadevan}, S., {Stefansson}, G., {et~al.} 2026, \bibinfo{title}{{A Joint Study of Epoch Astrometry and Radial Velocities of Gaia-4b},} arXiv e-prints, arXiv:2611.15537, \dodoi{10.48550/arXiv.2611.15537}

\bibitem[{A. {Kaufer} {et~al.}(1999){Kaufer}, {Stahl}, {Tubbesing}, {N{\o}rregaard}, {Avila}, {Francois}, {Pasquini}, \& {Pizzella}}]{Kaufer1999}
{Kaufer}, A., {Stahl}, O., {Tubbesing}, S., {et~al.} 1999, \bibinfo{title}{{Commissioning FEROS, the new high-resolution spectrograph at La-Silla.},} The Messenger, 95, 8

\bibitem[{E. {Knudstrup} {et~al.}(2024){Knudstrup}, {Albrecht}, {Winn}, {Gandolfi}, {Zanazzi}, {Persson}, {Fridlund}, {Marcussen}, {Chontos}, {Keniger}, {Eisner}, {Bieryla}, {Isaacson}, {Howard}, {Hirsch}, {Murgas}, {Narita}, {Palle}, {Kawai}, \& {Baker}}]{Knudstrup2024}
{Knudstrup}, E., {Albrecht}, S.~H., {Winn}, J.~N., {et~al.} 2024, \bibinfo{title}{{Obliquities of exoplanet host stars: Nineteen new and updated measurements, and trends in the sample of 205 measurements},} \aap, 690, A379, \dodoi{10.1051/0004-6361/202450627}

\bibitem[{E. {Knudstrup} {et~al.}(2026){Knudstrup}, {Gandolfi}, {Cochran}, {Endl}, {MacQueen}, {Pugh}, {Lundkvist}, {Persson}, {Stokholm}, {Winther}, \& et~al.}]{Knudstrup2026}
{Knudstrup}, E., {Gandolfi}, D., {Cochran}, W.~D., {et~al.} 2026, \bibinfo{title}{{TS23/McDonald and FIES/NOT strike again: Two new warm Jupiter systems and outer companions in a third},} \aap, 714, A496, \dodoi{10.1051/0004-6361/202661610}

\bibitem[{H.~A. {Knutson} {et~al.}(2014){Knutson}, {Fulton}, {Montet}, {Kao}, {Ngo}, {Howard}, {Crepp}, {Hinkley}, {Bakos}, {Batygin}, {Johnson}, {Morton}, \& {Muirhead}}]{Knutson2014}
{Knutson}, H.~A., {Fulton}, B.~J., {Montet}, B.~T., {et~al.} 2014, \bibinfo{title}{{Friends of Hot Jupiters. I. A Radial Velocity Search for Massive, Long-period Companions to Close-in Gas Giant Planets},} \apj, 785, 126, \dodoi{10.1088/0004-637X/785/2/126}

\bibitem[{V. {Kunovac Hod{\v{z}}i{\'c}} {et~al.}(2021){Kunovac Hod{\v{z}}i{\'c}}, {Triaud}, {Cegla}, {Chaplin}, \& {Davies}}]{KunovacHodzic2021}
{Kunovac Hod{\v{z}}i{\'c}}, V., {Triaud}, A. H.~M.~J., {Cegla}, H.~M., {Chaplin}, W.~J., \& {Davies}, G.~R. 2021, \bibinfo{title}{{Orbital misalignment of the super-Earth {\ensuremath{\pi}} Men c with the spin of its star},} \mnras, 502, 2893, \dodoi{10.1093/mnras/stab237}

\bibitem[{D. {Lai}(2014){Lai}}]{Lai2014}
{Lai}, D. 2014, \bibinfo{title}{{Star-disc-binary interactions in protoplanetary disc systems and primordial spin-orbit misalignments},} \mnras, 440, 3532, \dodoi{10.1093/mnras/stu485}

\bibitem[{S.~K. {Lam} {et~al.}(2015){Lam}, {Pitrou}, \& {Seibert}}]{Lam2015}
{Lam}, S.~K., {Pitrou}, A., \& {Seibert}, S. 2015, \bibinfo{title}{{Numba: A LLVM-based Python JIT Compiler},} in Proc. Second Workshop on the LLVM Compiler Infrastructure in HPC, 1--6, \dodoi{10.1145/2833157.2833162}

\bibitem[{C. {Lammers} \& J.~N. {Winn}(2026){Lammers} \& {Winn}}]{LammersWinn2026}
{Lammers}, C., \& {Winn}, J.~N. 2026, \bibinfo{title}{{On the Exoplanet Yield of Gaia Astrometry},} \aj, 171, 18, \dodoi{10.3847/1538-3881/ae21de}

\bibitem[{S.~S. {Larsen} {et~al.}(2026){Larsen}, {Turner}, {Lewis}, {El Moutamid}, {Solano-Oropeza}, {Alderson}, {Boehm}, {Yahalomi}, {Deibert}, {Jayawardhana}, {Lai}, {Langeveld}, \& {Pearson}}]{Larsen2026}
{Larsen}, S.~S., {Turner}, J.~D., {Lewis}, N.~K., {et~al.} 2026, \bibinfo{title}{{TESS Photometry and Radial-velocity Analysis of the Sub-Neptune Exoplanet {\ensuremath{\pi}} Mensae c and the Wider {\ensuremath{\pi}} Mensae Planetary System},} \aj, 172, 159, \dodoi{10.3847/1538-3881/ae8cfb}

\bibitem[{N.~K. {Lewis} {et~al.}(2013){Lewis}, {Knutson}, {Showman}, {Cowan}, {Laughlin}, {Burrows}, {Deming}, {Crepp}, {Mighell}, {Agol}, {Bakos}, {Charbonneau}, {D{\'e}sert}, {Fischer}, {Fortney}, {Hartman}, {Hinkley}, {Howard}, {Johnson}, {Kao}, {Langton}, \& {Marcy}}]{Lewis2013}
{Lewis}, N.~K., {Knutson}, H.~A., {Showman}, A.~P., {et~al.} 2013, \bibinfo{title}{{Orbital Phase Variations of the Eccentric Giant Planet HAT-P-2b},} \apj, 766, 95, \dodoi{10.1088/0004-637X/766/2/95}

\bibitem[{G. {Li} {et~al.}(2014){Li}, {Naoz}, {Kocsis}, \& {Loeb}}]{Li2014}
{Li}, G., {Naoz}, S., {Kocsis}, B., \& {Loeb}, A. 2014, \bibinfo{title}{{Eccentricity Growth and Orbit Flip in Near-coplanar Hierarchical Three-body Systems},} \apj, 785, 116, \dodoi{10.1088/0004-637X/785/2/116}

\bibitem[{L. {Lindegren} {et~al.}(2012){Lindegren}, {Lammers}, {Hobbs}, {O'Mullane}, {Bastian}, \& {Hern{\'a}ndez}}]{Lindegren2012}
{Lindegren}, L., {Lammers}, U., {Hobbs}, D., {et~al.} 2012, \bibinfo{title}{{The astrometric core solution for the Gaia mission. Overview of models, algorithms, and software implementation},} \aap, 538, A78, \dodoi{10.1051/0004-6361/201117905}

\bibitem[{G. {Lo Curto} {et~al.}(2015){Lo Curto}, {Pepe}, {Avila}, {Boffin}, {Bovay}, {Chazelas}, {Coffinet}, {Fleury}, {Hughes}, {Lovis}, \& et~al.}]{LoCurto2015}
{Lo Curto}, G., {Pepe}, F., {Avila}, G., {et~al.} 2015, \bibinfo{title}{{HARPS Gets New Fibres After 12 Years of Operations},} The Messenger, 162, 9

\bibitem[{G. {Maciejewski} {et~al.}(2024){Maciejewski}, {Niedzielski}, {Go{\'z}dziewski}, {Wolszczan}, {Villaver}, {Fern{\'a}ndez}, {Adam{\'o}w}, \& {Sierzputowska}}]{Maciejewski2024}
{Maciejewski}, G., {Niedzielski}, A., {Go{\'z}dziewski}, K., {et~al.} 2024, \bibinfo{title}{{Tracking Advanced Planetary Systems (TAPAS) with HARPS-N. VIII. A wide-orbit planetary companion in the hot-Jupiter system HD 118203},} \aap, 688, A172, \dodoi{10.1051/0004-6361/202451084}

\bibitem[{S. {Mahadevan} {et~al.}(2012){Mahadevan}, {Ramsey}, {Bender}, {Terrien}, {Wright}, {Halverson}, {Hearty}, {Nelson}, {Burton}, {Redman}, \& et~al.}]{Mahadevan2012}
{Mahadevan}, S., {Ramsey}, L., {Bender}, C., {et~al.} 2012, \bibinfo{title}{{The habitable-zone planet finder: a stabilized fiber-fed NIR spectrograph for the Hobby-Eberly Telescope},} in Society of Photo-Optical Instrumentation Engineers (SPIE) Conference Series, Vol. 8446, Ground-based and Airborne Instrumentation for Astronomy IV, ed. I.~S. {McLean}, S.~K. {Ramsay}, \& H.~{Takami}, 84461S, \dodoi{10.1117/12.926102}

\bibitem[{L. {Mancini} {et~al.}(2014){Mancini}, {Southworth}, {Ciceri}, {Calchi Novati}, {Dominik}, {Henning}, {J{\o}rgensen}, {Korhonen}, {Nikolov}, {Alsubai}, {Bozza}, {Bramich}, {D'Ago}, {Figuera Jaimes}, {Galianni}, {Gu}, {Harps{\o}e}, {Hinse}, {Hundertmark}, {Juncher}, {Kains}, {Popovas}, {Rabus}, {Rahvar}, {Skottfelt}, {Snodgrass}, {Street}, {Surdej}, {Tsapras}, {Vilela}, {Wang}, \& {Wertz}}]{Mancini2014}
{Mancini}, L., {Southworth}, J., {Ciceri}, S., {et~al.} 2014, \bibinfo{title}{{Physical properties of the WASP-67 planetary system from multi-colour photometry},} \aap, 568, A127, \dodoi{10.1051/0004-6361/201424106}

\bibitem[{L. {Mancini} {et~al.}(2022){Mancini}, {Esposito}, {Covino}, {Southworth}, {Poretti}, {Andreuzzi}, {Barbato}, {Biazzo}, {Borsato}, {Bruni}, {Damasso}, {Di Fabrizio}, {Evans}, {Granata}, {Lanza}, {Naponiello}, {Nascimbeni}, {Pinamonti}, {Sozzetti}, {Tregloan-Reed}, {Basilicata}, {Bignamini}, {Bonomo}, {Claudi}, {Cosentino}, {Desidera}, {Fiorenzano}, {Giacobbe}, {Harutyunyan}, {Henning}, {Knapic}, {Maggio}, {Micela}, {Molinari}, {Pagano}, {Pedani}, \& {Piotto}}]{Mancini2022}
{Mancini}, L., {Esposito}, M., {Covino}, E., {et~al.} 2022, \bibinfo{title}{{The GAPS Programme at TNG. XXXVI. Measurement of the Rossiter-McLaughlin effect and revising the physical and orbital parameters of the HAT-P-15, HAT-P-17, HAT-P-21, HAT-P-26, HAT-P-29 eccentric planetary systems},} \aap, 664, A162, \dodoi{10.1051/0004-6361/202243742}

\bibitem[{R.~A. {Mardling}(2010){Mardling}}]{Mardling2010}
{Mardling}, R.~A. 2010, \bibinfo{title}{{The determination of planetary structure in tidally relaxed inclined systems},} \mnras, 407, 1048, \dodoi{10.1111/j.1365-2966.2010.16814.x}

\bibitem[{P.~F.~L. {Maxted} {et~al.}(2010){Maxted}, {Anderson}, {Gillon}, {Hellier}, {Queloz}, {Smalley}, {Triaud}, {West}, {Wilson}, {Bentley}, {Cegla}, {Collier Cameron}, {Enoch}, {Hebb}, {Horne}, {Irwin}, {Lister}, {Mayor}, {Parley}, {Pepe}, {Pollacco}, {Segransan}, {Udry}, \& {Wheatley}}]{Maxted2010}
{Maxted}, P.~F.~L., {Anderson}, D.~R., {Gillon}, M., {et~al.} 2010, \bibinfo{title}{{WASP-22 b: A Transiting ``Hot Jupiter'' Planet in a Hierarchical Triple System},} \aj, 140, 2007, \dodoi{10.1088/0004-6256/140/6/2007}

\bibitem[{M. {Mayor} {et~al.}(2003){Mayor}, {Pepe}, {Queloz}, {Bouchy}, {Rupprecht}, {Lo Curto}, {Avila}, {Benz}, {Bertaux}, {Bonfils}, \& et~al.}]{Mayor2003}
{Mayor}, M., {Pepe}, F., {Queloz}, D., {et~al.} 2003, \bibinfo{title}{{Setting New Standards with HARPS},} The Messenger, 114, 20

\bibitem[{W. {McKinney}(2010){McKinney}}]{McKinney2010}
{McKinney}, W. 2010, {Data Structures for Statistical Computing in Python},, Proceedings of the 9th Python in Science Conference \dodoi{10.25080/Majora-92bf1922-00a}

\bibitem[{T.~D. {Morton} \& J.~N. {Winn}(2014){Morton} \& {Winn}}]{MortonWinn2014}
{Morton}, T.~D., \& {Winn}, J.~N. 2014, \bibinfo{title}{{Obliquities of Kepler Stars: Comparison of Single- and Multiple-transit Systems},} \apj, 796, 47, \dodoi{10.1088/0004-637X/796/1/47}

\bibitem[{A.~J. {Mustill} {et~al.}(2015){Mustill}, {Davies}, \& {Johansen}}]{Mustill2015}
{Mustill}, A.~J., {Davies}, M.~B., \& {Johansen}, A. 2015, \bibinfo{title}{{The Destruction of Inner Planetary Systems during High-eccentricity Migration of Gas Giants},} \apj, 808, 14, \dodoi{10.1088/0004-637X/808/1/14}

\bibitem[{M. {Nagasawa} {et~al.}(2008){Nagasawa}, {Ida}, \& {Bessho}}]{Nagasawa2008}
{Nagasawa}, M., {Ida}, S., \& {Bessho}, T. 2008, \bibinfo{title}{{Formation of Hot Planets by a Combination of Planet Scattering, Tidal Circularization, and the Kozai Mechanism},} \apj, 678, 498, \dodoi{10.1086/529369}

\bibitem[{S. {Naoz}(2016){Naoz}}]{Naoz2016}
{Naoz}, S. 2016, \bibinfo{title}{{The Eccentric Kozai-Lidov Effect and Its Applications},} \araa, 54, 441, \dodoi{10.1146/annurev-astro-081915-023315}

\bibitem[{S. {Naoz} {et~al.}(2011){Naoz}, {Farr}, {Lithwick}, {Rasio}, \& {Teyssandier}}]{Naoz2011}
{Naoz}, S., {Farr}, W.~M., {Lithwick}, Y., {Rasio}, F.~A., \& {Teyssandier}, J. 2011, \bibinfo{title}{{Hot Jupiters from secular planet-planet interactions},} \nat, 473, 187, \dodoi{10.1038/nature10076}

\bibitem[{S. {Naoz} {et~al.}(2013){Naoz}, {Farr}, {Lithwick}, {Rasio}, \& {Teyssandier}}]{Naoz2013}
{Naoz}, S., {Farr}, W.~M., {Lithwick}, Y., {Rasio}, F.~A., \& {Teyssandier}, J. 2013, \bibinfo{title}{{Secular dynamics in hierarchical three-body systems},} \mnras, 431, 2155, \dodoi{10.1093/mnras/stt302}

\bibitem[{A. {P{\'a}l} {et~al.}(2010){P{\'a}l}, {Bakos}, {Torres}, {Noyes}, {Fischer}, {Johnson}, {Henry}, {Butler}, {Marcy}, {Howard}, \& et~al.}]{Pal2010}
{P{\'a}l}, A., {Bakos}, G.~{\'A}., {Torres}, G., {et~al.} 2010, \bibinfo{title}{{Refined stellar, orbital and planetary parameters of the eccentric HAT-P-2 planetary system},} \mnras, 401, 2665, \dodoi{10.1111/j.1365-2966.2009.15849.x}

\bibitem[{L. {Parc} {et~al.}(2026){Parc}, {Faria}, {Bouchy}, {Baron}, {Bhatnagar}, {Billot}, {Carteret}, {Chaverot}, {Deline}, {Delisle}, \& et~al.}]{Parc2026}
{Parc}, L., {Faria}, J.~P., {Bouchy}, F., {et~al.} 2026, \bibinfo{title}{{Companions of Hot Jupiters: two decades of radial velocity monitoring with CORALIE},} arXiv e-prints, arXiv:2610.25152.
\newblock \doarXiv{2610.25152}

\bibitem[{K. {Penev} {et~al.}(2013){Penev}, {Bakos}, {Bayliss}, {Jord{\'a}n}, {Mohler}, {Zhou}, {Suc}, {Rabus}, {Hartman}, {Mancini}, \& et~al.}]{Penev2013}
{Penev}, K., {Bakos}, G.~{\'A}., {Bayliss}, D., {et~al.} 2013, \bibinfo{title}{{HATS-1b: The First Transiting Planet Discovered by the HATSouth Survey},} \aj, 145, 5, \dodoi{10.1088/0004-6256/145/1/5}

\bibitem[{F. {Pepe} {et~al.}(2021){Pepe}, {Cristiani}, {Rebolo}, {Santos}, {Dekker}, {Cabral}, {Di Marcantonio}, {Figueira}, {Lo Curto}, {Lovis}, \& et~al.}]{Pepe2021}
{Pepe}, F., {Cristiani}, S., {Rebolo}, R., {et~al.} 2021, \bibinfo{title}{{ESPRESSO at VLT. On-sky performance and first results},} \aap, 645, A96, \dodoi{10.1051/0004-6361/202038306}

\bibitem[{J. {Pepper} {et~al.}(2020){Pepper}, {Kane}, {Rodriguez}, {Hinkel}, {Eastman}, {Daylan}, {Mocnik}, {Dalba}, {Gaudi}, {Fetherolf}, {Stassun}, {Campante}, {Vanderburg}, {Huber}, {Bossini}, {Crossfield}, {Howell}, {Stephens}, {Furlan}, {Ricker}, {Vanderspek}, {Latham}, {Seager}, {Winn}, {Jenkins}, {Twicken}, {Rose}, {Smith}, {Glidden}, {Levine}, {Rinehart}, {Collins}, {Mann}, {Burt}, {James}, {Siverd}, \& {G{\"u}nther}}]{Pepper2020}
{Pepper}, J., {Kane}, S.~R., {Rodriguez}, J.~E., {et~al.} 2020, \bibinfo{title}{{TESS Reveals HD 118203 b to be a Transiting Planet},} \aj, 159, 243, \dodoi{10.3847/1538-3881/ab84f2}

\bibitem[{S. {Perruchot} {et~al.}(2008){Perruchot}, {Kohler}, {Bouchy}, {Richaud}, {Richaud}, {Moreaux}, {Merzougui}, {Sottile}, {Hill}, {Knispel}, \& et~al.}]{Perruchot2008}
{Perruchot}, S., {Kohler}, D., {Bouchy}, F., {et~al.} 2008, \bibinfo{title}{{The SOPHIE spectrograph: design and technical key-points for high throughput and high stability},} in Society of Photo-Optical Instrumentation Engineers (SPIE) Conference Series, Vol. 7014, Ground-based and Airborne Instrumentation for Astronomy II, ed. I.~S. {McLean} \& M.~M. {Casali}, 70140J, \dodoi{10.1117/12.787379}

\bibitem[{M. {Perryman} {et~al.}(2014){Perryman}, {Hartman}, {Bakos}, \& {Lindegren}}]{Perryman2014}
{Perryman}, M., {Hartman}, J., {Bakos}, G.~{\'A}., \& {Lindegren}, L. 2014, \bibinfo{title}{{Astrometric Exoplanet Detection with Gaia},} \apj, 797, 14, \dodoi{10.1088/0004-637X/797/1/14}

\bibitem[{C. {Petrovich}(2015){Petrovich}}]{Petrovich2015}
{Petrovich}, C. 2015, \bibinfo{title}{{Hot Jupiters from Coplanar High-eccentricity Migration},} \apj, 805, 75, \dodoi{10.1088/0004-637X/805/1/75}

\bibitem[{C. {Petrovich} \& S. {Tremaine}(2016){Petrovich} \& {Tremaine}}]{PetrovichTremaine2016}
{Petrovich}, C., \& {Tremaine}, S. 2016, \bibinfo{title}{{Warm Jupiters from Secular Planet-Planet Interactions},} \apj, 829, 132, \dodoi{10.3847/0004-637X/829/2/132}

\bibitem[{D. {Queloz} {et~al.}(2000){Queloz}, {Mayor}, {Weber}, {Bl{\'e}cha}, {Burnet}, {Confino}, {Naef}, {Pepe}, {Santos}, \& {Udry}}]{Queloz2000}
{Queloz}, D., {Mayor}, M., {Weber}, L., {et~al.} 2000, \bibinfo{title}{{The CORALIE survey for southern extra-solar planets. I. A planet orbiting the star Gliese 86},} \aap, 354, 99

\bibitem[{D. {Queloz} {et~al.}(2010){Queloz}, {Anderson}, {Collier Cameron}, {Gillon}, {Hebb}, {Hellier}, {Maxted}, {Pepe}, {Pollacco}, {S{\'e}gransan}, {Smalley}, {Triaud}, {Udry}, \& {West}}]{Queloz2010}
{Queloz}, D., {Anderson}, D.~R., {Collier Cameron}, A., {et~al.} 2010, \bibinfo{title}{{WASP-8b: a retrograde transiting planet in a multiple system},} \aap, 517, L1, \dodoi{10.1051/0004-6361/201014768}

\bibitem[{J.~A. {Ranshaw} {et~al.}(2026){Ranshaw}, {Wang}, {Burt}, {Espinoza-Retamal}, {Radzom}, {Butler}, {Holden}, {Vogt}, \& {Wang}}]{Ranshaw2026}
{Ranshaw}, J.~A., {Wang}, X.-Y., {Burt}, J.~A., {et~al.} 2026, \bibinfo{title}{{The Discovery of K2-232c: Divergent Formation Histories for Hot and Warm Jupiters Based on Outer Companion Eccentricity},} \aj, 172, 254, \dodoi{10.3847/1538-3881/ae9ff1}

\bibitem[{F.~A. {Rasio} \& E.~B. {Ford}(1996){Rasio} \& {Ford}}]{RasioFord1996}
{Rasio}, F.~A., \& {Ford}, E.~B. 1996, \bibinfo{title}{{Dynamical instabilities and the formation of extrasolar planetary systems},} Science, 274, 954, \dodoi{10.1126/science.274.5289.954}

\bibitem[{J. {Rey} {et~al.}(2018){Rey}, {Bouchy}, {Stalport}, {Deleuil}, {H{\'e}brard}, {Almenara}, {Alonso}, {Barros}, {Bonomo}, {Cazalet}, {Delisle}, {D{\'\i}az}, {Fridlund}, {Guenther}, {Guillot}, {Montagnier}, {Moutou}, {Lovis}, {Queloz}, {Santerne}, \& {Udry}}]{Rey2018}
{Rey}, J., {Bouchy}, F., {Stalport}, M., {et~al.} 2018, \bibinfo{title}{{Brown dwarf companion with a period of 4.6 yr interacting with the hot Jupiter CoRoT-20 b},} \aap, 619, A115, \dodoi{10.1051/0004-6361/201833180}

\bibitem[{P. {Sarkis} {et~al.}(2018){Sarkis}, {Henning}, {Hartman}, {Bakos}, {Brahm}, {Jord{\'a}n}, {Bayliss}, {Mancini}, {Espinoza}, {Rabus}, {Csubry}, {Bhatti}, {Penev}, {Zhou}, {Bento}, {Tan}, {Arriagada}, {Butler}, {Crane}, {Shectman}, {Tinney}, {Wright}, {Addison}, {Durkan}, {Suc}, {Buchhave}, {de Val-Borro}, {L{\'a}z{\'a}r}, {Papp}, \& {S{\'a}ri}}]{Sarkis2018}
{Sarkis}, P., {Henning}, T., {Hartman}, J.~D., {et~al.} 2018, \bibinfo{title}{{HATS-59b,c: A Transiting Hot Jupiter and a Cold Massive Giant Planet around a Sun-like Star},} \aj, 156, 216, \dodoi{10.3847/1538-3881/aade54}

\bibitem[{C. {Schwab} {et~al.}(2016){Schwab}, {Rakich}, {Gong}, {Mahadevan}, {Halverson}, {Roy}, {Terrien}, {Robertson}, {Hearty}, {Levi}, \& et~al.}]{Schwab2016}
{Schwab}, C., {Rakich}, A., {Gong}, Q., {et~al.} 2016, \bibinfo{title}{{Design of NEID, an extreme precision Doppler spectrograph for WIYN},} in Society of Photo-Optical Instrumentation Engineers (SPIE) Conference Series, Vol. 9908, Ground-based and Airborne Instrumentation for Astronomy VI, ed. C.~J. {Evans}, L.~{Simard}, \& H.~{Takami}, 99087H, \dodoi{10.1117/12.2234411}

\bibitem[{D. {S{\'e}gransan} {et~al.}(2010){S{\'e}gransan}, {Udry}, {Mayor}, {Naef}, {Pepe}, {Queloz}, {Santos}, {Demory}, {Figueira}, {Gillon}, \& et~al.}]{Segransan2010}
{S{\'e}gransan}, D., {Udry}, S., {Mayor}, M., {et~al.} 2010, \bibinfo{title}{{The CORALIE survey for southern extrasolar planets. XVI. Discovery of a planetary system around HD 147018 and of two long period and massive planets orbiting HD 171238 and HD 204313},} \aap, 511, A45, \dodoi{10.1051/0004-6361/200912136}

\bibitem[{L. {Sha} {et~al.}(2026){Sha}, {Vanderburg}, {Huang}, {Christian}, {Burdge}, {Saunders}, {Barkaoui}, {Belinski}, {Bergeron}, {de Beurs}, \& et~al.}]{Sha2026}
{Sha}, L., {Vanderburg}, A.~M., {Huang}, C.~X., {et~al.} 2026, \bibinfo{title}{{The Occurrence Rate of Nearby Planetary Companions to Hot Jupiters},} \aj, 172, 183, \dodoi{10.3847/1538-3881/ae8bb0}

\bibitem[{C. {Simbulan} {et~al.}(2017){Simbulan}, {Tamayo}, {Petrovich}, {Rein}, \& {Murray}}]{Simbulan2017}
{Simbulan}, C., {Tamayo}, D., {Petrovich}, C., {Rein}, H., \& {Murray}, N. 2017, \bibinfo{title}{{Connecting HL Tau to the observed exoplanet sample},} \mnras, 469, 3337, \dodoi{10.1093/mnras/stx772}

\bibitem[{B. {Smalley} {et~al.}(2011){Smalley}, {Anderson}, {Collier Cameron}, {Hellier}, {Lendl}, {Maxted}, {Queloz}, {Triaud}, {West}, {Bentley}, {Enoch}, {Gillon}, {Lister}, {Pepe}, {Pollacco}, {Segransan}, {Smith}, {Southworth}, {Udry}, {Wheatley}, {Wood}, \& {Bento}}]{Smalley2011}
{Smalley}, B., {Anderson}, D.~R., {Collier Cameron}, A., {et~al.} 2011, \bibinfo{title}{{WASP-34b: a near-grazing transiting sub-Jupiter-mass exoplanet in a hierarchical triple system},} \aap, 526, A130, \dodoi{10.1051/0004-6361/201015992}

\bibitem[{C. {Spalding} \& K. {Batygin}(2014){Spalding} \& {Batygin}}]{SpaldingBatygin2014}
{Spalding}, C., \& {Batygin}, K. 2014, \bibinfo{title}{{Early Excitation of Spin-Orbit Misalignments in Close-in Planetary Systems},} \apj, 790, 42, \dodoi{10.1088/0004-637X/790/1/42}

\bibitem[{J.~S. {Speagle}(2020){Speagle}}]{Speagle2020}
{Speagle}, J.~S. 2020, \bibinfo{title}{{DYNESTY: a dynamic nested sampling package for estimating Bayesian posteriors and evidences},} \mnras, 493, 3132, \dodoi{10.1093/mnras/staa278}

\bibitem[{G. {Stef{\'a}nsson} {et~al.}(2025){Stef{\'a}nsson}, {Mahadevan}, {Winn}, {Marcussen}, {Kanodia}, {Albrecht}, {Fitzmaurice}, {Mikulskyt{\.{e}}}, {Ca{\~n}as}, {Espinoza-Retamal}, {Zwart}, {Krolikowski}, {Hotnisky}, {Robertson}, {Alvarado-Montes}, {Bender}, {Blake}, {Callingham}, {Cochran}, {Delamer}, {Diddams}, {Dong}, {Fernandes}, {Giovinazzi}, {Halverson}, {Libby-Roberts}, {Logsdon}, {McElwain}, {Ninan}, {Rajagopal}, {Reji}, {Roy}, {Schwab}, \& {Wright}}]{Stefansson2025}
{Stef{\'a}nsson}, G., {Mahadevan}, S., {Winn}, J.~N., {et~al.} 2025, \bibinfo{title}{{Gaia-4b and 5b: Radial Velocity Confirmation of Gaia Astrometric Orbital Solutions Reveal a Massive Planet and a Brown Dwarf Orbiting Low-mass Stars},} \aj, 169, 107, \dodoi{10.3847/1538-3881/ada9e1}

\bibitem[{J.~H. {Steffen} {et~al.}(2012){Steffen}, {Ragozzine}, {Fabrycky}, {Carter}, {Ford}, {Holman}, {Rowe}, {Welsh}, {Borucki}, {Boss}, \& et~al.}]{Steffen2012}
{Steffen}, J.~H., {Ragozzine}, D., {Fabrycky}, D.~C., {et~al.} 2012, \bibinfo{title}{{Kepler constraints on planets near hot Jupiters},} Proceedings of the National Academy of Science, 109, 7982, \dodoi{10.1073/pnas.1120970109}

\bibitem[{A.~H. {Szentgyorgyi} \& G. {Fur{\'e}sz}(2007){Szentgyorgyi} \& {Fur{\'e}sz}}]{SzentgyorgyiFuresz2007}
{Szentgyorgyi}, A.~H., \& {Fur{\'e}sz}, G. 2007, \bibinfo{title}{{Precision Radial Velocities for the Kepler Era},} in Revista Mexicana de Astronomia y Astrofisica Conference Series, Vol.~28, Revista Mexicana de Astronomia y Astrofisica Conference Series, ed. S.~{Kurtz}, 129--133

\bibitem[{L. {Tal-Or} {et~al.}(2019){Tal-Or}, {Trifonov}, {Zucker}, {Mazeh}, \& {Zechmeister}}]{TalOr2019}
{Tal-Or}, L., {Trifonov}, T., {Zucker}, S., {Mazeh}, T., \& {Zechmeister}, M. 2019, \bibinfo{title}{{Correcting HIRES/Keck radial velocities for small systematic errors},} \mnras, 484, L8, \dodoi{10.1093/mnrasl/sly227}

\bibitem[{J.~T. {Teklu} {et~al.}(2025){Teklu}, {Perdelwitz}, {Butler}, {Trifonov}, {Vogt}, {Mukhija}, \& {Tal-Or}}]{Teklu2025}
{Teklu}, J.~T., {Perdelwitz}, V., {Butler}, R.~P., {et~al.} 2025, \bibinfo{title}{{An updated catalog of HIRES/Keck radial velocity measurements: Including Ca II H\&K measurements},} \aap, 702, A68, \dodoi{10.1051/0004-6361/202555034}

\bibitem[{J.~H. {Telting} {et~al.}(2014){Telting}, {Avila}, {Buchhave}, {Frandsen}, {Gandolfi}, {Lindberg}, {Stempels}, {Prins}, \& {NOT staff}}]{Telting2014}
{Telting}, J.~H., {Avila}, G., {Buchhave}, L., {et~al.} 2014, \bibinfo{title}{{FIES: The high-resolution Fiber-fed Echelle Spectrograph at the Nordic Optical Telescope},} Astronomische Nachrichten, 335, 41, \dodoi{10.1002/asna.201312007}

\bibitem[{J. {Teske} {et~al.}(2020){Teske}, {D{\'\i}az}, {Luque}, {Mo{\v{c}}nik}, {Seidel}, {Otegi}, {Feng}, {Jenkins}, {Pall{\`e}}, {S{\'e}gransan}, \& et~al.}]{Teske2020}
{Teske}, J., {D{\'\i}az}, M.~R., {Luque}, R., {et~al.} 2020, \bibinfo{title}{{TESS Reveals a Short-period Sub-Neptune Sibling (HD 86226c) to a Known Long-period Giant Planet},} \aj, 160, 96, \dodoi{10.3847/1538-3881/ab9f95}

\bibitem[{J. {Teyssandier} {et~al.}(2019){Teyssandier}, {Lai}, \& {Vick}}]{Teyssandier2019}
{Teyssandier}, J., {Lai}, D., \& {Vick}, M. 2019, \bibinfo{title}{{Formation of hot Jupiters through secular chaos and dynamical tides},} \mnras, 486, 2265, \dodoi{10.1093/mnras/stz1011}

\bibitem[{J. {Teyssandier} {et~al.}(2013){Teyssandier}, {Naoz}, {Lizarraga}, \& {Rasio}}]{Teyssandier2013}
{Teyssandier}, J., {Naoz}, S., {Lizarraga}, I., \& {Rasio}, F.~A. 2013, \bibinfo{title}{{Extreme Orbital Evolution from Hierarchical Secular Coupling of Two Giant Planets},} \apj, 779, 166, \dodoi{10.1088/0004-637X/779/2/166}

\bibitem[{Q.~H. {Tran} {et~al.}(2024){Tran}, {Bowler}, {Cochran}, {Halverson}, {Mahadevan}, {Ninan}, {Robertson}, {Stef{\'a}nsson}, \& {Terrien}}]{Tran2024}
{Tran}, Q.~H., {Bowler}, B.~P., {Cochran}, W.~D., {et~al.} 2024, \bibinfo{title}{{The Epoch of Giant Planet Migration Planet Search Program. II. A Young Hot Jupiter Candidate around the AB Dor Member HS Psc},} \aj, 167, 193, \dodoi{10.3847/1538-3881/ad2eaf}

\bibitem[{A.~H.~M.~J. {Triaud} {et~al.}(2017){Triaud}, {Neveu-VanMalle}, {Lendl}, {Anderson}, {Collier Cameron}, {Delrez}, {Doyle}, {Gillon}, {Hellier}, {Jehin}, {Maxted}, {S{\'e}gransan}, {Smalley}, {Queloz}, {Pollacco}, {Southworth}, {Tregloan-Reed}, {Udry}, \& {West}}]{Triaud2017}
{Triaud}, A. H.~M.~J., {Neveu-VanMalle}, M., {Lendl}, M., {et~al.} 2017, \bibinfo{title}{{Peculiar architectures for the WASP-53 and WASP-81 planet-hosting systems$^{★}$},} \mnras, 467, 1714, \dodoi{10.1093/mnras/stx154}

\bibitem[{T. {Trifonov} {et~al.}(2020){Trifonov}, {Tal-Or}, {Zechmeister}, {Kaminski}, {Zucker}, \& {Mazeh}}]{Trifonov2020}
{Trifonov}, T., {Tal-Or}, L., {Zechmeister}, M., {et~al.} 2020, \bibinfo{title}{{Public HARPS radial velocity database corrected for systematic errors},} \aap, 636, A74, \dodoi{10.1051/0004-6361/201936686}

\bibitem[{R.~G. {Tull}(1998){Tull}}]{Tull1998}
{Tull}, R.~G. 1998, \bibinfo{title}{{High-resolution fiber-coupled spectrograph of the Hobby-Eberly Telescope},} in Society of Photo-Optical Instrumentation Engineers (SPIE) Conference Series, Vol. 3355, Optical Astronomical Instrumentation, ed. S.~{D'Odorico}, 387--398, \dodoi{10.1117/12.316774}

\bibitem[{S. {Van Der Walt} {et~al.}(2011){Van Der Walt}, {Colbert}, \& {Varoquaux}}]{VanDerWalt2011}
{Van Der Walt}, S., {Colbert}, S.~C., \& {Varoquaux}, G. 2011, \bibinfo{title}{{The NumPy Array: A Structure for Efficient Numerical Computation},} Computing in Science and Engineering, 13, 22, \dodoi{10.1109/MCSE.2011.37}

\bibitem[{P. {Virtanen} {et~al.}(2020){Virtanen}, {Gommers}, {Oliphant}, {Haberland}, {Reddy}, {Cournapeau}, {Burovski}, {Peterson}, {Weckesser}, {Bright}, {van der Walt}, {Brett}, {Wilson}, {Millman}, {Mayorov}, {Nelson}, {Jones}, {Kern}, {Larson}, {Carey}, {Polat}, {Feng}, {Moore}, {VanderPlas}, {Laxalde}, {Perktold}, {Cimrman}, {Henriksen}, {Quintero}, {Harris}, {Archibald}, {Ribeiro}, {Pedregosa}, {van Mulbregt}, \& {SciPy 1. 0 Contributors}}]{Virtanen2020}
{Virtanen}, P., {Gommers}, R., {Oliphant}, T.~E., {et~al.} 2020, \bibinfo{title}{{SciPy 1.0: fundamental algorithms for scientific computing in Python},} Nature Medicine, 17, 261, \dodoi{10.1038/s41592-019-0686-2}

\bibitem[{S.~S. {Vogt} {et~al.}(1994){Vogt}, {Allen}, {Bigelow}, {Bresee}, {Brown}, {Cantrall}, {Conrad}, {Couture}, {Delaney}, {Epps}, \& et~al.}]{Vogt1994}
{Vogt}, S.~S., {Allen}, S.~L., {Bigelow}, B.~C., {et~al.} 1994, \bibinfo{title}{{HIRES: the high-resolution echelle spectrometer on the Keck 10-m Telescope},} in Society of Photo-Optical Instrumentation Engineers (SPIE) Conference Series, Vol. 2198, Instrumentation in Astronomy VIII, ed. D.~L. {Crawford} \& E.~R. {Craine}, 362, \dodoi{10.1117/12.176725}

\bibitem[{S.~S. {Vogt} {et~al.}(2014){Vogt}, {Radovan}, {Kibrick}, {Butler}, {Alcott}, {Allen}, {Arriagada}, {Bolte}, {Burt}, {Cabak}, \& et~al.}]{Vogt2014}
{Vogt}, S.~S., {Radovan}, M., {Kibrick}, R., {et~al.} 2014, \bibinfo{title}{{APF{\textemdash}The Lick Observatory Automated Planet Finder},} \pasp, 126, 359, \dodoi{10.1086/676120}

\bibitem[{S. {Wang} {et~al.}(2021){Wang}, {Winn}, {Addison}, {Dai}, {Rice}, {Holden}, {Burt}, {Wang}, {Butler}, {Vogt}, \& {Laughlin}}]{Wang2021}
{Wang}, S., {Winn}, J.~N., {Addison}, B.~C., {et~al.} 2021, \bibinfo{title}{{The Aligned Orbit of the Eccentric Warm Jupiter K2-232b},} \aj, 162, 50, \dodoi{10.3847/1538-3881/ac0626}

\bibitem[{J.~N. {Winn} {et~al.}(2007){Winn}, {Johnson}, {Peek}, {Marcy}, {Bakos}, {Enya}, {Narita}, {Suto}, {Turner}, \& {Vogt}}]{Winn2007_HATP2}
{Winn}, J.~N., {Johnson}, J.~A., {Peek}, K. M.~G., {et~al.} 2007, \bibinfo{title}{{Spin-Orbit Alignment for the Eccentric Exoplanet HD 147506b},} \apjl, 665, L167, \dodoi{10.1086/521362}

\bibitem[{J.~N. {Winn} {et~al.}(2010{\natexlab{a}}){Winn}, {Johnson}, {Howard}, {Marcy}, {Isaacson}, {Shporer}, {Bakos}, {Hartman}, \& {Albrecht}}]{Winn2010}
{Winn}, J.~N., {Johnson}, J.~A., {Howard}, A.~W., {et~al.} 2010{\natexlab{a}}, \bibinfo{title}{{The Oblique Orbit of the Super-Neptune HAT-P-11b},} \apjl, 723, L223, \dodoi{10.1088/2041-8205/723/2/L223}

\bibitem[{J.~N. {Winn} {et~al.}(2010{\natexlab{b}}){Winn}, {Johnson}, {Howard}, {Marcy}, {Bakos}, {Hartman}, {Torres}, {Albrecht}, \& {Narita}}]{Winn2010-hatp13}
{Winn}, J.~N., {Johnson}, J.~A., {Howard}, A.~W., {et~al.} 2010{\natexlab{b}}, \bibinfo{title}{{The HAT-P-13 Exoplanetary System: Evidence for Spin-Orbit Alignment and a Third Companion},} \apj, 718, 575, \dodoi{10.1088/0004-637X/718/1/575}

\bibitem[{Y. {Wu} \& Y. {Lithwick}(2011){Wu} \& {Lithwick}}]{WuLithwick2011}
{Wu}, Y., \& {Lithwick}, Y. 2011, \bibinfo{title}{{Secular Chaos and the Production of Hot Jupiters},} \apj, 735, 109, \dodoi{10.1088/0004-637X/735/2/109}

\bibitem[{Y. {Wu} \& N. {Murray}(2003){Wu} \& {Murray}}]{WuMurray2003}
{Wu}, Y., \& {Murray}, N. 2003, \bibinfo{title}{{Planet Migration and Binary Companions: The Case of HD 80606b},} \apj, 589, 605, \dodoi{10.1086/374598}

\bibitem[{G.-Y. {Xiao} {et~al.}(2026){Xiao}, {Teng}, {Huang}, {Feng}, {Lai}, {Dai}, \& {Liu}}]{Xiao2026}
{Xiao}, G.-Y., {Teng}, H.-Y., {Huang}, X., {et~al.} 2026, \bibinfo{title}{{Transiting Planetary Systems with Distant Giant Companions Remain Moderately Coplanar},} \apjl, 1009, L6, \dodoi{10.3847/2041-8213/aea15e}

\bibitem[{J.~W. {Xuan} \& M.~C. {Wyatt}(2020){Xuan} \& {Wyatt}}]{XuanWyatt2020}
{Xuan}, J.~W., \& {Wyatt}, M.~C. 2020, \bibinfo{title}{{Evidence for a high mutual inclination between the cold Jupiter and transiting super Earth orbiting {\ensuremath{\pi}} Men},} \mnras, 497, 2096, \dodoi{10.1093/mnras/staa2033}

\bibitem[{S.~W. {Yee} {et~al.}(2018){Yee}, {Petigura}, {Fulton}, {Knutson}, {Batygin}, {Bakos}, {Hartman}, {Hirsch}, {Howard}, {Isaacson}, {Kosiarek}, {Sinukoff}, \& {Weiss}}]{Yee2018}
{Yee}, S.~W., {Petigura}, E.~A., {Fulton}, B.~J., {et~al.} 2018, \bibinfo{title}{{HAT-P-11: Discovery of a Second Planet and a Clue to Understanding Exoplanet Obliquities},} \aj, 155, 255, \dodoi{10.3847/1538-3881/aabfec}

\bibitem[{S.~W. {Yee} {et~al.}(2024){Yee}, {Petigura}, {Isaacson}, {Howard}, {Blunt}, {Dalba}, {Dai}, {Fulton}, {Giacalone}, {Kane}, {Kosiarek}, {Mo{\v{c}}nik}, {Rice}, {Rubenzahl}, {Saunders}, {Tyler}, {Weiss}, \& {Zhang}}]{Yee2024}
{Yee}, S.~W., {Petigura}, E.~A., {Isaacson}, H., {et~al.} 2024, \bibinfo{title}{{Additional Doppler Monitoring Corroborates HAT-P-11c as a Planet},} Research Notes of the American Astronomical Society, 8, 187, \dodoi{10.3847/2515-5172/ad675e}

\bibitem[{L. {Yu} {et~al.}(2018){Yu}, {Rodriguez}, {Eastman}, {Crossfield}, {Shporer}, {Gaudi}, {Burt}, {Fulton}, {Sinukoff}, {Howard}, {Isaacson}, {Kosiarek}, {Ciardi}, {Schlieder}, {Penev}, {Vanderburg}, {Stassun}, {Bieryla}, {Butler}, {Berlind}, {Calkins}, {Esquerdo}, {Latham}, {Murawski}, {Stevens}, {Petigura}, {Kreidberg}, \& {Bristow}}]{Yu2018}
{Yu}, L., {Rodriguez}, J.~E., {Eastman}, J.~D., {et~al.} 2018, \bibinfo{title}{{Two Warm, Low-density Sub-Jovian Planets Orbiting Bright Stars in K2 Campaigns 13 and 14},} \aj, 156, 127, \dodoi{10.3847/1538-3881/aad6e7}

\bibitem[{J.~J. {Zanazzi} \& D. {Lai}(2018){Zanazzi} \& {Lai}}]{ZanazziLai2018}
{Zanazzi}, J.~J., \& {Lai}, D. 2018, \bibinfo{title}{{Planet formation in discs with inclined binary companions: can primordial spin-orbit misalignment be produced?},} \mnras, 478, 835, \dodoi{10.1093/mnras/sty1075}

\bibitem[{J. {Zhang} {et~al.}(2024){Zhang}, {Huber}, {Weiss}, {Xuan}, {Burt}, {Dai}, {Saunders}, {Petigura}, {Rubenzahl}, {Winn}, {Wang}, {Van Zandt}, {Brodheim}, {Claytor}, {Crossfield}, {Deich}, {Fulton}, {Gibson}, {Halverson}, {Hill}, {Holden}, {Householder}, {Howard}, {Isaacson}, {Kaye}, {Lanclos}, {Laher}, {Lubin}, {Payne}, {Roy}, {Schwab}, {Shaum}, {Walawender}, {Wishnow}, \& {Yeh}}]{Zhang2024}
{Zhang}, J., {Huber}, D., {Weiss}, L.~M., {et~al.} 2024, \bibinfo{title}{{A Testbed for Tidal Migration: The 3D Architecture of an Eccentric Hot Jupiter HD 118203 b Accompanied by a Possibly Aligned Outer Giant Planet},} \aj, 168, 295, \dodoi{10.3847/1538-3881/ad86c4}

\end{thebibliography}
\bibliographystyle{aasjournalv7}

\appendix
\restartappendixnumbering

\section{Radial Velocities}\label{app:rv_data}

Table~\ref{tab:rv_data} summarizes the adopted RV measurements and their sources, grouped into the datasets used in our analysis. Below, we define the corresponding labels and describe the instrumental interventions and divisions adopted from the literature that motivate these groups. For each system, we modeled each RV dataset with a separate velocity offset and jitter.

\begin{itemize}

\item \textbf{CORALIE.} For CORALIE \citep{Queloz2000}, we use \texttt{CORALIE1998}, \texttt{CORALIE2007}, \texttt{CORALIE2014}, and \texttt{CORALIE2024} to distinguish the original configuration and those following the interventions in 2007, 2014, and 2024. The 2007 upgrade replaced the fiber link and cross-disperser optics \citep{Segransan2010}, while the 2014 upgrade introduced octagonal fibers \citep{Grieves2025}. The replacement of the thorium--argon calibration lamp in 2024 introduced an additional RV zero-point offset \citep{Parc2026}.

\item \textbf{HARPS.} For HARPS \citep{Mayor2003}, we use \texttt{HARPS2003}, \texttt{HARPS2015}, and \texttt{HARPS2020} for the original configuration, the configuration following the June 2015 replacement of circular fibers with octagonal fibers \citep{LoCurto2015}, and observations obtained after the March 2020 warm-up during the observatory shutdown, respectively. The separate RV offsets across these interventions follow the instrument team's recommendations.\footnote{\url{https://www.eso.org/sci/facilities/lasilla/instruments/harps/news.html}}

\item \textbf{ESPRESSO.} For ESPRESSO \citep{Pepe2021}, we use \texttt{ESPRESSO2018a}, \texttt{ESPRESSO2018b}, and \texttt{ESPRESSO2019} for observations obtained before the September 2018 intervention, between that intervention and the June 2019 fiber upgrade, and after the fiber upgrade, respectively \citep{Damasso2020,Pepe2021}.

\item \textbf{HIRES.} For HIRES \citep{Vogt1994}, the label \texttt{HIRES2004} denotes the configuration following the August 2004 detector upgrade, which improved the RV precision and introduced a zero-point change in the archival time series \citep{TalOr2019}.

\item \textbf{HARPS-N.} For HARPS-N \citep{Cosentino2012}, \texttt{HARPSN2012b} denotes observations obtained while only the blue part of the original detector was functioning, and \texttt{HARPSN2012c} denotes those obtained after the detector replacement in November 2012 \citep{Desidera2013}. For HAT-P-2, we additionally use \texttt{HARPSN2012c\_R1} and \texttt{HARPSN2012c\_R2} to preserve the division between the two HARPS-N datasets analyzed separately by \citet{deBeurs2023}.

\item \textbf{NEID.} For NEID \citep{Schwab2016}, we follow the RV eras defined by the instrument's team.\footnote{\url{https://neid.ipac.caltech.edu/docs/NEID-DRP/rveras.html}} The labels \texttt{NEID2022}, \texttt{NEID2024}, and \texttt{NEID2025} correspond to eras 5, 6, and 7, respectively. These eras follow recovery after the 2022 shutdown, changes to the wavelength calibration in August 2024, and a temperature-control failure and warm-up in December 2025.

\item \textbf{SOPHIE.} We distinguish the high-resolution and high-efficiency modes of SOPHIE \citep{Perruchot2008}. The label \texttt{SOPHIEHR2006} identifies the original high-resolution configuration. For the high-efficiency mode, we use \texttt{SOPHIEHE2006} and \texttt{SOPHIEHE2011} to distinguish observations obtained before and after the 2011 octagonal-fiber upgrade \citep{Bouchy2013}.

\item \textbf{FIES.} For FIES \citep{Telting2014}, we use \texttt{FIESpre2021} and \texttt{FIES2021} to distinguish observations obtained before and after the July 2021 refurbishment, which introduced an RV offset \citep{Knudstrup2026}.

\item \textbf{HPF.} For the Habitable-zone Planet Finder \citep[HPF;][]{Mahadevan2012}, the label \texttt{HPF2022} denotes observations obtained after the 2022 maintenance warm-up and cool-down cycle, which introduced an RV zero-point offset \citep{Tran2024}.

\item \textbf{PFS.} For the Planet Finder Spectrograph \citep[PFS;][]{Crane2010}, the label \texttt{PFSpre2018} denotes the configuration preceding the detector and slit upgrade in early 2018 \citep{Teske2020}.

\item \textbf{Other instruments.} We also use measurements from \texttt{FEROS} \citep{Kaufer1999}, \texttt{APF} \citep{Vogt2014}, \texttt{TRES} \citep{SzentgyorgyiFuresz2007}, \texttt{CYCLOPS} \citep{Penev2013}, \texttt{UCLES} \citep{Diego1990}, \texttt{ELODIE} \citep{Baranne1996}, and \texttt{HRS} \citep{Tull1998}. For each system, we treat the measurements associated with each of these labels as a single RV dataset. The labels \texttt{UCLES} and \texttt{CYCLOPS} distinguish the conventional slit-fed configuration of UCLES from observations obtained with its CYCLOPS fiber feed.

\end{itemize}

\movetabledown=188pt
\begin{rotatetable*}
\begin{deluxetable*}{lr*{17}{c}l}
\tabletypesize{\fontsize{8}{10}\selectfont}
\setlength{\tabcolsep}{2.2pt}
\tablewidth{0pt}
\tablecaption{RV measurements retained for the 17 HJ systems and three benchmark systems.\label{tab:rv_data}}
\tablehead{\colhead{System} & \colhead{$N_{\rm RV}$} & \colhead{CORALIE} & \colhead{HARPS} & \colhead{ESPRESSO} & \colhead{HIRES} & \colhead{NEID} & \colhead{HARPS-N} & \colhead{SOPHIE} & \colhead{FIES} & \colhead{HPF} & \colhead{PFS} & \colhead{FEROS} & \colhead{APF} & \colhead{TRES} & \colhead{CYCLOPS} & \colhead{UCLES} & \colhead{ELODIE} & \colhead{HRS} & \colhead{Refs.}}
\startdata
\multicolumn{20}{l}{\textit{Hot-Jupiter systems}} \\
CoRoT-20 & 47 & 0 & 16/0/0 & 0 & 0 & 0 & 0 & 0/5/22 & 4/0 & 0 & 0 & 0 & 0 & 0 & 0 & 0 & 0 & 0 & \hspace{4pt}2,3 \\
HAT-P-2 & 104 & 0 & 0 & 0 & 74 & 0/0/6 & 0/(18+6)\tablenotemark{a} & 0 & 0 & 0 & 0 & 0 & 0 & 0 & 0 & 0 & 0 & 0 & \hspace{4pt}1,4,5,6,10 \\
HAT-P-13 & 78 & 0 & 0 & 0 & 76 & 0 & 0 & 2/0/0 & 0 & 0 & 0 & 0 & 0 & 0 & 0 & 0 & 0 & 0 & \hspace{4pt}1,6,7,8 \\
HAT-P-17 & 83 & 0 & 0 & 0 & 66 & 0 & 2/15 & 0 & 0 & 0 & 0 & 0 & 0 & 0 & 0 & 0 & 0 & 0 & \hspace{4pt}1,6,7,9,10 \\
HATS-59 & 42 & 0/9/0/0 & 0 & 0 & 0 & 0 & 0 & 0 & 0 & 0 & 5 & 22 & 0 & 0 & 6 & 0 & 0 & 0 & \hspace{4pt}11 \\
HD 118203 & 150 & 0 & 0 & 0 & 27 & 0 & 0/18 & 0 & 0 & 0 & 0 & 0 & 0 & 0 & 0 & 0 & 54 & 51 & \hspace{4pt}1,12,13 \\
K2-232 & 51 & 0/0/2/0 & 0/4/0 & 0 & 0 & 0 & 0 & 0 & 0 & 0 & 0 & 18 & 27 & 0 & 0 & 0 & 0 & 0 & \hspace{4pt}14,15 \\
KELT-6 & 102 & 0 & 0 & 0 & 16 & 0 & 0/41 & 0 & 0 & 0 & 0 & 0 & 0 & 45 & 0 & 0 & 0 & 0 & \hspace{4pt}16,17 \\
WASP-8 & 211 & 0/100/52/20 & 25/0/0 & 0 & 14 & 0 & 0 & 0 & 0 & 0 & 0 & 0 & 0 & 0 & 0 & 0 & 0 & 0 & \hspace{4pt}1,7,8,18,19 \\
WASP-22 & 144 & 0/69/41/6 & 15/0/0 & 0 & 13 & 0 & 0 & 0 & 0 & 0 & 0 & 0 & 0 & 0 & 0 & 0 & 0 & 0 & \hspace{4pt}1,7,8,19,20,21 \\
WASP-34 & 146 & 0/69/33/18 & 12/0/0 & 0/0/2 & 12 & 0 & 0 & 0 & 0 & 0 & 0 & 0 & 0 & 0 & 0 & 0 & 0 & 0 & \hspace{4pt}1,7,8,19,21,22 \\
WASP-53 & 179 & 0/73/64/12 & 30/0/0 & 0 & 0 & 0 & 0 & 0 & 0 & 0 & 0 & 0 & 0 & 0 & 0 & 0 & 0 & 0 & \hspace{4pt}8,19,23 \\
WASP-67 & 94 & 0/48/42/4 & 0 & 0 & 0 & 0 & 0 & 0 & 0 & 0 & 0 & 0 & 0 & 0 & 0 & 0 & 0 & 0 & \hspace{4pt}8,19,24 \\
WASP-68 & 117 & 0/55/52/4 & 6/0/0 & 0 & 0 & 0 & 0 & 0 & 0 & 0 & 0 & 0 & 0 & 0 & 0 & 0 & 0 & 0 & \hspace{4pt}8,19,21,25 \\
WASP-81 & 77 & 0/49/14/0 & 14/0/0 & 0 & 0 & 0 & 0 & 0 & 0 & 0 & 0 & 0 & 0 & 0 & 0 & 0 & 0 & 0 & \hspace{4pt}8,23 \\
WASP-99 & 97 & 0/32/56/3 & 6/0/0 & 0 & 0 & 0 & 0 & 0 & 0 & 0 & 0 & 0 & 0 & 0 & 0 & 0 & 0 & 0 & \hspace{4pt}8,19,21,26 \\
WASP-132 & 123 & 0/18/50/4 & 7/8/36 & 0 & 0 & 0 & 0 & 0 & 0 & 0 & 0 & 0 & 0 & 0 & 0 & 0 & 0 & 0 & \hspace{4pt}8,19,27 \\
\hline
\multicolumn{20}{l}{\textit{Benchmark systems}} \\
Gaia-4 & 46 & 0 & 0 & 0 & 0 & 6/2/2 & 0/17 & 0 & 0/5 & 14 & 0 & 0 & 0 & 0 & 0 & 0 & 0 & 0 & \hspace{4pt}1,28,29,30 \\
HAT-P-11 & 155 & 0 & 0 & 0 & 153 & 0/0/2 & 0 & 0 & 0 & 0 & 0 & 0 & 0 & 0 & 0 & 0 & 0 & 0 & \hspace{4pt}1,31 \\
$\pi$ Men & 909 & 14/12/46/0 & 125/349/56 & 71/197/0 & 0 & 0 & 0 & 0 & 0 & 0 & 0 & 0 & 0 & 0 & 0 & 39 & 0 & 0 & \hspace{4pt}8,32,33,34,35 \\
\hline
\textbf{Total} & 2955 & 14/534/452/71 & 256/361/92 & 71/197/2 & 451 & 6/2/10 & 2/115 & 2/5/22 & 4/5 & 14 & 5 & 40 & 27 & 45 & 6 & 39 & 54 & 51 & \ldots \\
\enddata
\makeatletter
\hsize=0pt
\def\LT@entry#1#2{\advance\hsize by #2\relax}
\csname LT@\romannumeral\c@LT@tables\endcsname
\linewidth=\hsize
\makeatother
\tablecomments{Counts refer to the RV measurements retained in our analysis. Slash-separated configurations are, in order: CORALIE1998/2007/2014/2024; HARPS2003/2015/2020; ESPRESSO2018a/2018b/2019; NEID2022/2024/2025; HARPSN2012b/2012c; SOPHIEHR2006/HE2006/HE2011; FIESpre2021/2021 (shared instrument prefixes omitted). HIRES, HPF, and PFS contain only HIRES2004, HPF2022, and PFSpre2018; other columns contain one adopted configuration. Globally empty configurations are omitted; a single zero means no retained RVs from that instrument. The sample contains 1845 RV measurements for the HJ systems and 1110 for the benchmark systems. For Gaia-4, we adopt the complete HPF, HARPS-N, and FIES time series provided by \citet{Kanodia2026}, while retaining our ten NEID measurements with the instrumental divisions listed above.}
\tablenotetext{a}{The 24 HARPSN2012c measurements for HAT-P-2 are divided into the datasets \texttt{HARPSN2012c\_R1} (18 measurements) and \texttt{HARPSN2012c\_R2} (6 measurements), which are treated separately in the analysis.}
\tablerefs{(1) This work; (2) \citealt{Deleuil2012}; (3) \citealt{Rey2018}; (4) \citealt{deBeurs2023}; (5) \citealt{Pal2010}; (6) \citealt{Teklu2025}; (7) \citealt{Knutson2014}; (8) \href{https://dace.unige.ch/radialVelocities/}{DACE}; (9) \citealt{Fulton2013}; (10) \citealt{Bonomo2017}; (11) \citealt{Sarkis2018}; (12) \citealt{Zhang2024}; (13) \citealt{Maciejewski2024}; (14) \citealt{Brahm2018}; (15) \citealt{Ranshaw2026}; (16) \citealt{Collins2014}; (17) \citealt{Damasso2015}; (18) \citealt{Queloz2010}; (19) \citealt{Parc2026}; (20) \citealt{Maxted2010}; (21) \citealt{Trifonov2020}; (22) \citealt{Smalley2011}; (23) \citealt{Triaud2017}; (24) \citealt{Hellier2012}; (25) \citealt{Delrez2014}; (26) \citealt{Hellier2014}; (27) \citealt{Grieves2025}; (28) \citealt{Stefansson2025}; (29) \citealt{Barbato2026}; (30) \citealt{Kanodia2026}; (31) \citealt{Yee2024}; (32) \citealt{Damasso2020}; (33) \citealt{Gandolfi2018}; (34) \citealt{Hatzes2022}; (35) \citealt{Butler2006}.}
\end{deluxetable*}
\end{rotatetable*}

\section{Posteriors}\label{app:posteriors}

Table~\ref{tab:orbital_results} gives the orbital
parameters of the outer companions for each system.

\begingroup
\setlength{\tabcolsep}{2pt}
\begin{rotatetable*}
\begin{deluxetable*}{lcccccccccc}
\tabletypesize{\scriptsize}
\tablewidth{0pt}
\tablecaption{Orbital parameters of the astrometric companions\label{tab:orbital_results}}
\tablehead{
\colhead{Planet} &
\colhead{$P$ (d)} &
\colhead{$K$ (m/s)} &
\colhead{$e$} &
\colhead{$\omega$ (deg)} &
\colhead{$i$ (deg)} &
\colhead{$\Omega$ (deg)} &
\colhead{$\phi$ (deg)} &
\colhead{$M$ ($M_{\rm Jup}$)} &
\colhead{$M\sin i$ ($M_{\rm Jup}$)} &
\colhead{$\Delta I$ (deg)}
}
\startdata
Gaia-4~b & $575.60^{+0.83}_{-0.84}$ & $316.2^{+3.1}_{-3.0}$ & $0.3215^{+0.0092}_{-0.0095}$ & $201.3^{+2.5}_{-2.9}$ & $120.7^{+1.6}_{-1.7}$ & $171.8^{+2.2}_{-2.2}$ & $178.1^{+2.3}_{-2.4}$ & $10.73^{+0.36}_{-0.34}$ & $9.23^{+0.27}_{-0.27}$ & \nodata \\
$\pi$ Men~b & $2088.64^{+0.34}_{-0.35}$ & $194.14^{+0.25}_{-0.25}$ & $0.64081^{+0.00063}_{-0.00061}$ & $330.31^{+0.14}_{-0.15}$ & $62.30^{+0.67}_{-0.67}$ & $276.54^{+0.92}_{-0.95}$ & $252.40^{+0.12}_{-0.12}$ & $11.14^{+0.28}_{-0.28}$ & $9.87^{+0.24}_{-0.25}$ & $24.75^{+0.68}_{-0.68}$ \\
HAT-P-11~c & $3414^{+41}_{-37}$ & $31.0^{+1.2}_{-1.1}$ & $0.568^{+0.032}_{-0.032}$ & $143.4^{+4.0}_{-4.1}$ & $123.8^{+3.9}_{-4.4}$ & $198.0^{+10.1}_{-9.7}$ & $256.0^{+3.3}_{-3.5}$ & $1.98^{+0.12}_{-0.11}$ & $1.644^{+0.065}_{-0.065}$ & $32.3^{+4.0}_{-4.5}$ \\
\hline
CoRoT-20~c & $1683^{+20}_{-17}$ & $317^{+18}_{-18}$ & $0.599^{+0.025}_{-0.027}$ & $64.6^{+5.2}_{-5.7}$ & $102^{+22}_{-26}$ & $346^{+50}_{-43}$ & $160.3^{+4.9}_{-5.5}$ & $17.6^{+2.8}_{-1.5}$ & $16.37^{+0.95}_{-0.99}$ & $15^{+17}_{-12}$ \\
HAT-P-2~c & $14645^{+7456}_{-4546}$ & $80.9^{+12.4}_{-8.1}$ & $0.552^{+0.099}_{-0.102}$ & $77^{+21}_{-27}$ & $93^{+32}_{-35}$ & $106^{+32}_{-31}$ & $156^{+21}_{-18}$ & $11.5^{+3.8}_{-2.6}$ & $9.6^{+2.8}_{-1.7}$ & $21^{+19}_{-17}$ \\
HAT-P-13~c & $446.130^{+0.046}_{-0.049}$ & $430.6^{+2.8}_{-2.6}$ & $0.6567^{+0.0029}_{-0.0027}$ & $175.50^{+0.30}_{-0.29}$ & $101^{+11}_{-13}$ & $301^{+12}_{-13}$ & $114.98^{+0.25}_{-0.26}$ & $15.22^{+0.82}_{-0.59}$ & $14.79^{+0.45}_{-0.46}$ & $6.0^{+8.0}_{-4.0}$ \\
HAT-P-17~c & $3899^{+23}_{-22}$ & $37.32^{+0.65}_{-0.63}$ & $0.323^{+0.013}_{-0.013}$ & $198.0^{+3.2}_{-3.2}$ & $85.3^{+7.6}_{-7.4}$ & $282^{+35}_{-32}$ & $108.2^{+1.6}_{-1.6}$ & $2.554^{+0.099}_{-0.093}$ & $2.527^{+0.086}_{-0.088}$ & $5.4^{+6.3}_{-4.2}$ \\
HATS-59~c & $1421^{+17}_{-18}$ & $181^{+26}_{-29}$ & $0.175^{+0.112}_{-0.084}$ & $266^{+31}_{-30}$ & $100^{+15}_{-17}$ & $282^{+22}_{-26}$ & $80.0^{+6.1}_{-7.0}$ & $10.7^{+1.7}_{-2.0}$ & $10.2^{+1.6}_{-1.9}$ & $11.5^{+12.8}_{-9.4}$ \\
HD 118203~c & $5096^{+65}_{-64}$ & $119.6^{+5.6}_{-5.3}$ & $0.249^{+0.025}_{-0.025}$ & $175.6^{+4.0}_{-4.3}$ & $91^{+16}_{-17}$ & $155^{+25}_{-25}$ & $196.9^{+2.1}_{-2.1}$ & $11.84^{+0.79}_{-0.68}$ & $11.44^{+0.57}_{-0.56}$ & $10.6^{+11.1}_{-8.1}$ \\
K2-232~c & $2198^{+568}_{-347}$ & $160^{+59}_{-43}$ & $0.61^{+0.11}_{-0.12}$ & $331.9^{+9.0}_{-10.1}$ & $89.5^{+7.0}_{-7.5}$ & $266.1^{+7.6}_{-7.7}$ & $234^{+21}_{-21}$ & $8.8^{+2.3}_{-1.9}$ & $8.7^{+2.3}_{-1.9}$ & $4.6^{+6.0}_{-3.3}$ \\
KELT-6~c & $1293^{+48}_{-44}$ & $67.5^{+2.3}_{-2.3}$ & $0.201^{+0.029}_{-0.026}$ & $270.2^{+7.3}_{-7.3}$ & $90^{+16}_{-16}$ & $52^{+16}_{-17}$ & $231^{+10}_{-11}$ & $3.96^{+0.28}_{-0.23}$ & $3.84^{+0.21}_{-0.19}$ & $8.3^{+10.4}_{-6.7}$ \\
WASP-8~c & $3059.4^{+9.9}_{-9.3}$ & $116.4^{+1.4}_{-1.4}$ & $0.1397^{+0.0095}_{-0.0098}$ & $126.5^{+4.3}_{-4.2}$ & $98.8^{+3.8}_{-4.1}$ & $343.7^{+5.2}_{-5.4}$ & $234.19^{+0.73}_{-0.75}$ & $7.93^{+0.30}_{-0.30}$ & $7.83^{+0.29}_{-0.30}$ & $7.3^{+3.8}_{-4.1}$ \\
WASP-22~c & $2553^{+27}_{-29}$ & $76.5^{+2.7}_{-2.7}$ & $0.484^{+0.023}_{-0.023}$ & $101.9^{+3.6}_{-3.7}$ & $97^{+19}_{-22}$ & $170^{+40}_{-41}$ & $250.9^{+2.6}_{-2.6}$ & $5.06^{+0.54}_{-0.28}$ & $4.83^{+0.19}_{-0.19}$ & $14^{+14}_{-10}$ \\
WASP-34~c & $2033.1^{+4.8}_{-4.5}$ & $79.60^{+0.78}_{-0.80}$ & $0.159^{+0.012}_{-0.012}$ & $295.3^{+3.6}_{-3.6}$ & $125.9^{+3.4}_{-3.7}$ & $326.8^{+3.7}_{-3.9}$ & $202.02^{+0.55}_{-0.58}$ & $6.09^{+0.40}_{-0.38}$ & $4.94^{+0.23}_{-0.23}$ & $31.1^{+3.4}_{-3.8}$ \\
WASP-53~c & $3086.8^{+4.1}_{-4.3}$ & $479.3^{+8.4}_{-8.3}$ & $0.8345^{+0.0047}_{-0.0044}$ & $202.92^{+0.92}_{-1.02}$ & $94.4^{+4.2}_{-4.5}$ & $176.1^{+6.3}_{-5.9}$ & $122.20^{+0.81}_{-0.90}$ & $16.6^{+1.3}_{-1.4}$ & $16.5^{+1.3}_{-1.4}$ & $2.3^{+3.4}_{-1.6}$ \\
WASP-67~c & $2258^{+48}_{-47}$ & $50.5^{+4.4}_{-3.9}$ & $0.145^{+0.066}_{-0.063}$ & $164^{+26}_{-24}$ & $58.1^{+13.2}_{-9.9}$ & $198^{+12}_{-11}$ & $48.1^{+4.2}_{-4.1}$ & $3.50^{+0.44}_{-0.41}$ & $2.94^{+0.30}_{-0.28}$ & $27.8^{+9.8}_{-13.2}$ \\
WASP-68~c & $6292^{+227}_{-208}$ & $246.5^{+9.3}_{-7.4}$ & $0.807^{+0.013}_{-0.013}$ & $114.5^{+1.1}_{-1.1}$ & $58.7^{+4.3}_{-3.5}$ & $0.3^{+6.1}_{-3.8}$ & $82.6^{+1.9}_{-1.9}$ & $18.05^{+0.77}_{-0.78}$ & $15.43^{+0.30}_{-0.30}$ & $29.4^{+3.5}_{-4.5}$ \\
WASP-81~c & $1297.1^{+5.5}_{-5.4}$ & $1170.6^{+6.6}_{-6.5}$ & $0.5568^{+0.0037}_{-0.0037}$ & $321.65^{+0.49}_{-0.51}$ & $67.8^{+1.5}_{-1.5}$ & $241.3^{+1.7}_{-1.8}$ & $302.9^{+1.5}_{-1.5}$ & $55.7^{+2.7}_{-2.9}$ & $51.6^{+2.4}_{-2.6}$ & $20.8^{+1.7}_{-1.8}$ \\
WASP-99~c & $5799^{+124}_{-103}$ & $189.3^{+2.9}_{-2.9}$ & $0.2025^{+0.0099}_{-0.0097}$ & $10.0^{+5.6}_{-5.3}$ & $92.7^{+3.4}_{-3.6}$ & $10^{+14}_{-13}$ & $82.36^{+0.80}_{-0.78}$ & $21.5^{+1.0}_{-1.0}$ & $21.46^{+0.99}_{-1.02}$ & $2.0^{+2.9}_{-1.5}$ \\
WASP-132~d & $1755^{+20}_{-19}$ & $99.9^{+4.9}_{-4.8}$ & $0.068^{+0.039}_{-0.039}$ & $81^{+32}_{-36}$ & $93.1^{+5.2}_{-5.4}$ & $254.8^{+4.2}_{-4.1}$ & $304.5^{+2.6}_{-2.5}$ & $5.08^{+0.29}_{-0.28}$ & $5.05^{+0.30}_{-0.28}$ & $3.7^{+4.3}_{-2.9}$ \\
\enddata
\tablecomments{
Values are posterior medians with central 68\% credible intervals
for the adopted model.}
\end{deluxetable*}
\end{rotatetable*}
\endgroup

\end{document}